\RequirePackage{fix-cm}
\documentclass[aps,prl,reprint,amsmath,amssymb]{revtex4-2}
\usepackage{graphicx,xcolor,tikz}
\definecolor{ink}{RGB}{19,75,118}
\usepackage[colorlinks,linkcolor=ink,citecolor=ink,urlcolor=ink,
 pdfauthor={Kazuaki Takasan},
 pdftitle={Microscopic Proof of Spin Transport and Crossover Exponents in the XXZ Chain at Infinite Temperature}]{hyperref}
\usepackage{bookmark}
\newcommand{\norm}[1]{\lVert #1\rVert}
\newcommand{\id}{\mathbf 1}
\newcommand{\ii}{\mathrm i}
\newcommand{\dd}{\mathrm d}
\newcommand{\av}[1]{\langle #1\rangle}
\newcommand{\ep}{\varepsilon}
\newcommand{\ra}{\rangle}
\newcommand{\ket}[1]{|#1\ra}
\newcommand{\sgn}{\operatorname{sgn}}
\newcommand{\headdash}{\leavevmode\unskip\textemdash\ignorespaces}
\newcommand{\topic}[1]{\par\allowbreak\pdfbookmark[1]{#1}{topic.#1}\paragraph*{#1}\headdash}
\begin{document}
\author{Kazuaki Takasan}
\email{takasan@ap.t.u-tokyo.ac.jp}
\affiliation{Department of Applied Physics, University of Tokyo, Hongo, Tokyo 113-0033, Japan}
\title{Microscopic Proof of Spin Transport and Crossover Exponents in the XXZ Chain at Infinite Temperature}
\begin{abstract}
We determine the spin transport exponents and the scaling of the crossover time directly from the microscopic dynamics of the spin-1/2 XXZ chain at infinite temperature. Exploiting magnetization conservation and integrability, we use auxiliary-spin transfer matrices to derive two-sided bounds on the second spatial moment of longitudinal spin correlations. At fixed anisotropy, these bounds establish ballistic transport in the easy-plane regime, superdiffusion at isotropy, and diffusion with at most logarithmic corrections in the easy-axis regime. Our uniform bounds show that the crossover time diverges with exponent 3/2 as the anisotropy approaches unity from either side.
\end{abstract}
\maketitle

\begin{figure}[t]
\centering
\resizebox{\columnwidth}{!}{%
\begin{tikzpicture}[x=34mm,y=23mm,line cap=round,line join=round,
 every node/.style={inner sep=0pt,font=\small},
 axis/.style={draw=black!86,line width=.55pt},
 guide/.style={draw=black!45,line width=.52pt,dash pattern=on 1.65pt off 2pt},
 regime/.style={anchor=base west,font=\sffamily\bfseries\fontsize{10.6pt}{12pt}\selectfont},
 chain/.style={anchor=base west}]
 \definecolor{ballistic}{HTML}{B00024}
 \definecolor{diffusive}{HTML}{1839A3}
 \coordinate (cross) at (1.5,.5);
 \draw[axis] (.45,1.56)--(.45,.045)--(2.55,.045);
 \draw[guide] (.45,.5)--(cross);
 \draw[guide] (cross)--(1.5,.045);
 \foreach \x/\power in {1/-1,1.5/{-3/2},2/-2}{
   \draw[axis] (\x,.045)--++(0,-.03)
     node[below=2pt,font=\footnotesize] {$\delta^{\power}$};
 }
 \foreach \y/\power in {.5/{-1/2},1/-1}{
   \draw[axis] (.45,\y)--++(-.025,0)
     node[left=3pt,font=\footnotesize] {$\delta^{\power}$};
 }
 \node[anchor=base east,font=\normalsize\sffamily] at (2.55,-.135) {Time $t$};
 \node[rotate=90,font=\normalsize] at (.065,.80) {$M_\infty(t)/t$};

 \draw[black,line width=1.55pt] (.45,.15)--(cross);
 \draw[black!60,line width=1.32pt,dash pattern=on 5pt off 3pt,line cap=butt]
    (cross)--(2.5,{2.5/3});
 \draw[draw=ballistic,line width=1.95pt] (cross)--(2.5,1.5)
    node[pos=.78,sloped,above=3pt] {$\delta t$};
 \draw[draw=diffusive,line width=1.95pt] (cross)--(2.5,.5);
 \filldraw[fill=black,draw=white,line width=.3pt] (cross) circle[radius=2.3pt];

 \node[regime] at (.575,.78) {Superdiffusive};
 \node[chain] at (.575,.565) {$\Delta=1,\,1\pm\delta$};
 \node at (1.07,.196) {$t^{1/3}$};
 \node[regime,text=ballistic] at (1.545,1.34) {Ballistic};
 \node[chain] at (1.545,1.135) {$\Delta=1-\delta$};
 \node[chain,black!75] at (2.235,.91) {$\Delta=1$};
 \node[regime,text=diffusive] at (1.665,.305) {Diffusive};
 \node[chain] at (1.665,.123) {$\Delta=1+\delta$};
\end{tikzpicture}%
%
}
\caption{\label{fig:cross}Spin transport near isotropy. For the two anisotropic chains, $\delta=|\Delta-1|$. The log--log plot shows the leading powers of $M_\infty(t)/t$ from the uniform bounds~\eqref{eq:main}. Here $M_\infty(t)$ is the second spatial moment of longitudinal spin correlations in the infinite chain [see Eq.~\eqref{eq:moment}].}
\end{figure}
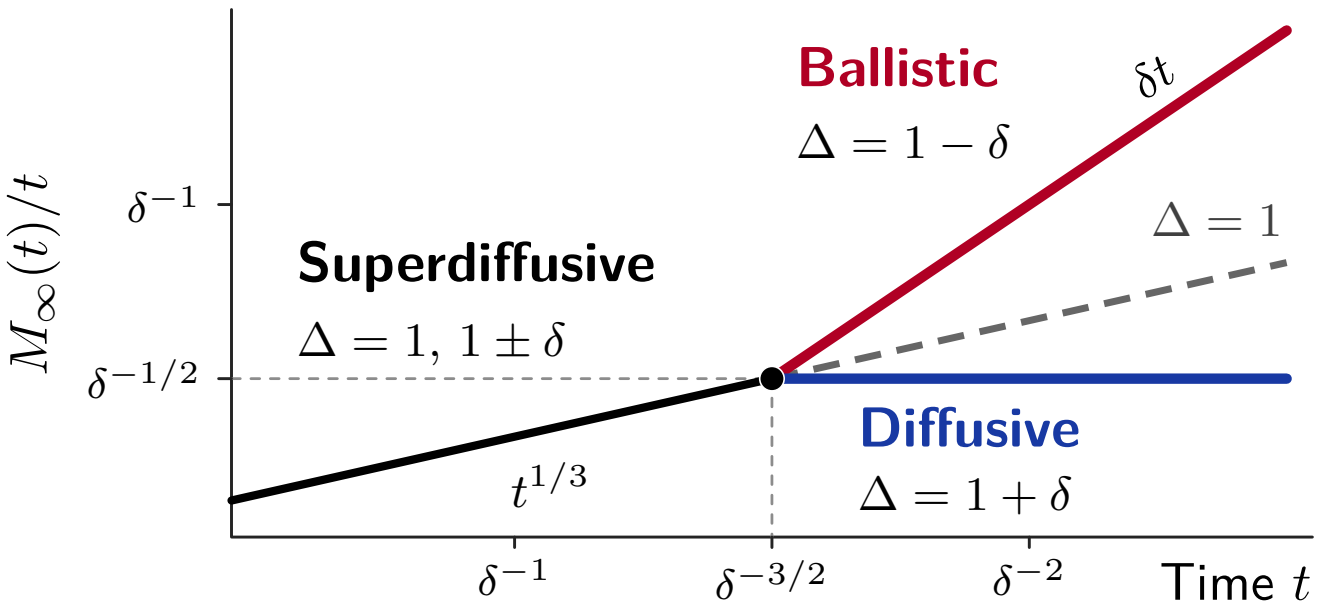

\topic{Introduction}
Deriving macroscopic transport laws from microscopic dynamics is a central problem in many-body physics.
The spin-$1/2$ XXZ chain has long served as a testing ground for theories of quantum transport.
It is integrable for any exchange anisotropy $\Delta$, yet its spin transport changes qualitatively with $\Delta$, even at infinite temperature.
Early studies asked whether integrability guarantees ballistic spin transport at zero mean magnetization~\cite{ZP,Zotos}.
At high temperatures, quasilocal charges were used to establish a nonzero spin Drude weight and hence ballistic transport for commensurate anisotropies in the easy-plane regime ($|\Delta|<1$)~\cite{Prosen11,PI}.
A vanishing Drude weight, however, need not imply diffusion.

Numerical studies at isotropy ($\Delta=1$) pointed instead to superdiffusion~\cite{FM,Zn}.
Real-time simulations found that magnetization spreads approximately as $t^{2/3}$ at isotropy and as $t^{1/2}$ in the easy-axis regime ($\Delta>1$)~\cite{LZP}.
Neutron scattering~\cite{Scheie} and cold-atom experiments~\cite{Wei} provided evidence for the isotropic exponent $z=3/2$.
In simulations, even the scaling function of spin correlations agrees closely with that of the Kardar--Parisi--Zhang (KPZ) universality class~\cite{KPZ,Partial}.
Higher cumulants of the transferred magnetization suggest that this correspondence is only partial~\cite{Partial,KIP,KSIP,Rosenberg,Valli,YM}.

All three regimes can arise from the ballistic motion of quasiparticles.
In the easy-plane regime, they can carry a net spin even at zero mean magnetization~\cite{IDN}.
With diffusive corrections~\cite{Diff}, generalized hydrodynamics predicts spin diffusion in the easy-axis regime at zero mean magnetization~\cite{GHD}.
In a kinetic picture, this diffusion arises from fluctuations in the spin carried by quasiparticles~\cite{GV,GVW}.
A lower bound on the diffusion constant~\cite{M} diverges as $\Delta\to1^+$ because of long Bethe strings, bound states of many overturned spins~\cite{Ilievski}.
The velocities of these \emph{giant~quasiparticles}~\cite{Giant} decrease exponentially with string length for $\Delta>1$ but only algebraically at isotropy~\cite{GV,GVW}.
Accounting for this difference, Gopalakrishnan and Vasseur~\cite{GV} predicted a diffusion constant $D\sim(\Delta-1)^{-1/2}$ as $\Delta\to1^+$ and an effective diffusivity $D_{\rm eff}(t)\sim t^{1/3}$ at isotropy.
Matching these laws gives a crossover time $t\sim(\Delta-1)^{-3/2}$.
Along a sequence of easy-plane anisotropies approaching isotropy, the predicted exponent was also $3/2$~\cite{Agrawal}.

A natural question is whether one can derive the transport and crossover exponents from microscopic dynamics without hydrodynamic assumptions. At isotropy, procrastinine~\cite{P} and TheorySwampland~\cite{T} recently reported microscopic derivations of the $t^{4/3}$ growth of the second moment of spin correlations, including its prefactor. As $\Delta\to1^+$, the scale $(\Delta-1)^{-3/2}$ appears in a lower bound on a weighted time integral of this moment~\cite{P}. Bai~\cite{Bai} obtained a linear lower bound and a subballistic upper bound on the moment itself for each fixed $\Delta>1$.

Here we derive upper and lower bounds on the second moment directly from the XXZ Hamiltonian. Magnetization conservation relates this moment to the integrated spin current.
We then use the same family of auxiliary-spin transfer matrices to decompose the spin current and to construct quasilocal charges.
The resulting bounds determine the transport exponent for each fixed $\Delta$. Near $\Delta=1$, we obtain uniform bounds for all sufficiently large times. They show that, to leading power, superdiffusion persists up to $t\sim|\Delta-1|^{-3/2}$ on both sides of isotropy.

\topic{Model and observable}
We consider an XXZ ring of even length $L\ge4$ with Hamiltonian
\begin{equation}
 \hat H=\sum_{j=1}^L\hat h_j,\qquad
 \hat h_j=\hat S_j^x\hat S_{j+1}^x+\hat S_j^y\hat S_{j+1}^y+
                   \Delta\hat S_j^z\hat S_{j+1}^z .
 \label{eq:model}
\end{equation}
Here $\hat{\boldsymbol S}_j$ is the spin-$1/2$ operator at site $j$ (indices modulo $L$).
We write $\hat O(t)=e^{\ii\hat Ht}\hat Oe^{-\ii\hat Ht}$. At infinite temperature, we use the normalized trace $\av{\hat O}=2^{-L}\operatorname{Tr}\hat O$.
The longitudinal spin correlation function and its second spatial moment are
\begin{equation}
 C_L(x,t)=\av{\hat S_x^z(t)\hat S_0^z},\quad
 M_L(t)=\sum_x x^2 C_L(x,t).
 \label{eq:moment}
\end{equation}
The sum runs over $-L/2<x\le L/2$.
Magnetization conservation gives $\sum_x C_L(x,t)=1/4$.
At fixed $t$, let $M_\infty(t)=\lim_{L\to\infty}M_L(t)$.

\topic{Main result}
For each fixed $\Delta$, we prove $M_\infty(t)=t^{2/z+o(1)}$ as $t\to\infty$, with dynamical exponent
\begin{equation}
 z=\begin{cases}
  1 & (|\Delta|<1),\\
  3/2 & (|\Delta|=1),\\
  2 & (|\Delta|>1).
 \end{cases}\label{eq:z}
\end{equation}
These exponents alone do not determine how long superdiffusion persists as $\Delta$ approaches unity.
To determine this time scale, we derive two-sided bounds on $M_\infty(t)$ near $\Delta=1$ with constants and a threshold time independent of $\Delta$.

Set $\Delta=\cos\theta$ in the easy-plane regime and $\Delta=\cosh\theta$ in the easy-axis regime, with $\theta=0$ at isotropy.
For every $\ep>0$, there exist positive constants $c_\ep,C_\ep,t_\ep,\theta_\ep$ such that, for all $t\ge t_\ep$ and $0\le\theta\le\theta_\ep$,
\begin{equation}
 \begin{gathered}
 c_\ep t^{-\ep} F_\Delta(t)\le M_\infty(t)
       \le C_\ep t^\ep F_\Delta(t),\\[2pt]
 F_\Delta(t)=
 \begin{cases}
 t^{4/3} & t\theta^3\le 1,\\
 t^2\theta^2 & t\theta^3>1,\quad\Delta<1,\\
 t/\theta & t\theta^3>1,\quad\Delta>1 .
 \end{cases}
 \end{gathered}
 \label{eq:main}
\end{equation}
For $\theta>0$, the three power laws in $F_\Delta(t)$ meet at $t_\times=\theta^{-3}$.
To leading power, superdiffusion gives way to ballistic transport for $\Delta<1$ and diffusion for $\Delta>1$ (Fig.~\ref{fig:cross}).
Since $\theta^2\sim2|\Delta-1|=2\delta$ near isotropy, the crossover exponent is $3/2$ on both sides.

\topic{Second moment and integrated spin current}
We integrate the magnetization continuity equation $\dot{\hat S}_j^z=\hat j_{j-1}-\hat j_j$ from $0$ to $t$, where $\dot{\hat O}=\ii[\hat H,\hat O]$.
Summation by parts on the ring gives
\begin{equation}
 M_L(t)=\frac{\norm{\hat Q(t)}^2}{L}
       -L\av{\hat q_0(t)\hat q_{L/2}(t)} ,
 \label{eq:ring}
\end{equation}
with bond spin current $\hat j_j=\hat S_j^x\hat S_{j+1}^y-\hat S_j^y\hat S_{j+1}^x$, $\hat q_j(t)=\int_0^t\hat j_j(v)\,\dd v$, and $\hat Q(t)=\sum_j\hat q_j(t)$.
We write $\hat J=\sum_j\hat j_j$ and $\norm{\hat O}^2=\av{\hat O^\dagger\hat O}$.
By the Lieb--Robinson bound~\cite{LR,NSY}, the second term vanishes uniformly for bounded $t$ as $L\to\infty$. Hence at fixed $t$,
\begin{equation}
 \sqrt{M_\infty(t)}=\lim_{L\to\infty}\frac{\norm{\hat Q(t)}}{\sqrt L}.
 \label{eq:limit}
\end{equation}
Section~S1 of the Supplemental Material (SM)~\cite{SM} derives both identities. Bounding $M_\infty(t)$ thus reduces to estimating the norm of the integrated spin current. For the upper bound, we decompose $\hat J$ into a total time derivative and a remainder. For the lower bound, we seek a conserved or nearly conserved operator that overlaps with $\hat J$.

\begin{figure}[t]
\centering
\begin{tikzpicture}[x=1mm,y=1mm,inner sep=0pt,outer sep=0pt,
                    font=\fontsize{9.5}{11}\selectfont]
 \draw[line width=.54pt] (0,0)--(71,0);
 \draw[line width=.43pt,dash pattern=on 2.3pt off 1.7pt]
     (71,0) arc[start angle=-90,end angle=90,radius=3.45]
     -- (0,6.9) arc[start angle=90,end angle=270,radius=3.45];
 \foreach \x/\l in {3/1,11/2,28/j,43/{j+1},60/{L-1},68/L}{
   \draw[line width=.54pt] (\x,-3.65)--(\x,3.65);
   \node[anchor=base] at (\x,-7.5) {$\l$};
 }
 \foreach \x in {19.5,51.5}{\node[anchor=base] at (\x,-7.5) {$\cdots$};}
 \node[circle,draw,minimum size=6.1mm,line width=.5pt,fill=white]
      at (35.5,0) {$\hat g_{\rm A}$};
\end{tikzpicture}%
\caption{\label{fig:circuit}Twisted transfer matrix $\hat T_{s,j}(\varphi)$. At each crossing $\hat L_k$, the auxiliary spin (horizontal line) can exchange magnetization with site $k$. The dashed line denotes $\operatorname{Tr}_{\rm A}$. Replacing $\hat g_{\rm A}$ by $\hat S_{\rm A}^z$ probes the auxiliary magnetization just after site $j$.}
\end{figure}
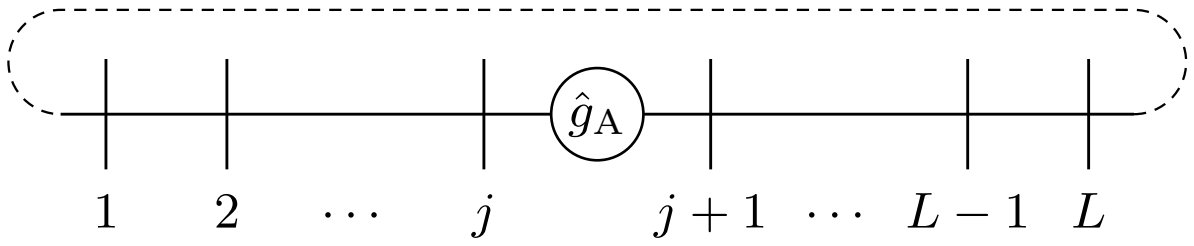

\topic{Auxiliary-spin transfer matrices}
Both arguments use auxiliary-spin transfer matrices~\cite{Q,ProsenReview}. The unitary Lax operator $\hat L_j(u)$ [Eq.~\eqref{eq:gates}], with real spectral parameter $u$, couples site $j$ to an auxiliary spin $\mathrm A$ of size $s$.
In the easy-plane regime, we use these gates only for $(2s+1)\theta<\pi$. We define
\begin{equation}
 \hat T_s(u)=\operatorname{Tr}_{\rm A}[\hat L_L(u)\cdots\hat L_1(u)],\quad
 \Phi_s[\hat O]=\hat T_s^\dagger\hat O\hat T_s ,
 \label{eq:row}
\end{equation}
with $\hat T_s=\hat T_s(0)$ and unnormalized $\operatorname{Tr}_{\rm A}$.

The gates $\hat L_j(u)$ conserve magnetization and satisfy the Sutherland relation~\cite[Eq.~\href{https://arxiv.org/pdf/1504.00783\#page=14}{(2.47)}]{ProsenReview},
\begin{align}
 [\hat L_j,\hat S_{\rm A}^z+\hat S_j^z]&=0,\label{eq:ice}\\
 [\hat h_j,\hat L_{j+1}\hat L_j]
 &=\ii a(\hat L_{j+1}\partial_u\hat L_j-
           (\partial_u\hat L_{j+1})\hat L_j).\label{eq:suth}
\end{align}
Here $a=\tfrac12\sin\theta$ ($\Delta=\cos\theta$) or $\tfrac12\sinh\theta$ ($\Delta=\cosh\theta$).
As $\theta\to0$ at fixed rapidity $\lambda=u/\theta$, $a\partial_u\to\tfrac12\partial_\lambda$.
By Eq.~\eqref{eq:suth}, the term containing $\partial_u\hat L_j$ has opposite signs in $[\hat h_{j-1},\hat T_s(u)]$ and $[\hat h_j,\hat T_s(u)]$.
Summing over bonds gives $[\hat H,\hat T_s(u)]=0$, so $\Phi_s$ commutes with time evolution.

\topic{Spin current decomposition}
Using $\Phi_s$, we now derive a decomposition of the spin current for the estimates below.
A twist $\varphi$ on bond $j$ introduces the linear~term~$-\varphi\hat j_j$,
\[
 \hat h_j(\varphi)=e^{-\ii\varphi\hat S_j^z}\hat h_je^{\ii\varphi\hat S_j^z}
 =\hat h_j-\varphi\hat j_j+O(\varphi^2).
\]
To implement this twist in $\hat T_s$, we insert the auxiliary rotation $\hat g_{\rm A}=e^{\ii\varphi\hat S_{\rm A}^z}$ between $\hat L_j$ and $\hat L_{j+1}$ (Fig.~\ref{fig:circuit}).
The resulting transfer matrix $\hat T_{s,j}(\varphi)$ commutes with the twisted Hamiltonian~\cite{Korff},
\begin{equation}
 [\hat H-\hat h_j+\hat h_j(\varphi),\hat T_{s,j}(\varphi)]=0.
 \label{eq:twist}
\end{equation}
Differentiating Eq.~\eqref{eq:twist} at $\varphi=0$ gives
$\ii[\hat H,\hat T_{s,j}^z]=[\hat j_j,\hat T_s]$,
where $\hat T_{s,j}^z$ is obtained by replacing $\hat g_{\rm A}$ with $\hat S_{\rm A}^z$.
We multiply on the left by the conserved $\hat T_s^\dagger$ and take the Hermitian part.
With stored magnetization $\hat m_j^{(s)}=(\hat T_s^\dagger\hat T_{s,j}^z+\mathrm{h.c.})/2$, this gives the exact finite-ring~identity
\begin{equation}
 \Phi_s[\hat j_j]=\hat j_j+\frac{\dd}{\dd t}\hat m_j^{(s)}+\hat e_j^{(s)},
 \label{eq:decomp}
\end{equation}
where $\hat e_j^{(s)}=\tfrac12\{\hat T_s^\dagger\hat T_s-\id,\hat j_j\}$.
For fixed parameters, $\norm{\hat T_s^\dagger\hat T_s-\id}$ and hence $\norm{\hat e_j^{(s)}}$ decay exponentially with $L$ [SM, Eq.~(S3)].

\topic{Upper bound on the integrated current}
The triangle inequality and unitarity give $\norm{\hat Q(t)}\le t\norm{\hat J}$, hence only a $t^2$ bound on $M_\infty(t)$ even at isotropy.
To improve it, suppose that for some operators $\hat j'_j$ and $\hat m_j$ we have $\hat j_j=\hat j'_j- \frac{\dd}{\dd t} \hat m_j$ up to errors exponentially small in $L$, uniformly in $j$, as in Eq.~\eqref{eq:decomp}.
Integrating $-\dot{\hat m}_j$ from $0$ to $t$ gives $\hat m_j(0)-\hat m_j(t)$.
Summing over bonds at fixed $t$ and parameters yields
\begin{equation}
 \frac{\norm{\hat Q(t)}}{\sqrt L}\le
 \frac{2}{\sqrt L}\Big\|\sum_j\hat m_j\Big\|+
 \frac{t}{\sqrt L}\Big\|\sum_j\hat j'_j\Big\|+o(1).
 \label{eq:tri}
\end{equation}
Section~S2 of the SM bounds this accumulated error.

To reduce the coefficient of $t$, we average over sequences of maps $\Phi_s$ before taking the norm. Each map preserves the norm of a bond current in the thermodynamic limit.
Averaging $M$ orthogonal images would then give $\norm{\hat j_j}/\sqrt M$. On each bond, start from $\hat j_j^{[0]}=\hat j_j$, $\hat m_j^{[0]}=0$.
At step $k+1$ with spin size $s=s^{[k+1]}$, set
\[
 \hat j_j^{[k+1]}=\Phi_s[\hat j_j^{[k]}],\quad
 \hat m_j^{[k+1]}=\Phi_s[\hat m_j^{[k]}]+\hat m_j^{(s)}.
\]
Since $\Phi_s$ commutes with time evolution, iterating Eq.~\eqref{eq:decomp} gives $\hat j_j^{[k]}=\hat j_j+\dot{\hat m}_j^{[k]}$ up to exponentially small errors.
Averaging the final pair over sequences gives $\hat j'_j,\hat m_j$.
For the infinite isotropic chain, Refs.~\cite{P,T} used a related decomposition into a time derivative and an average of transformed currents.

To bound the endpoint contribution from stored magnetization [first term in Eq.~\eqref{eq:tri}] by $O(m^2)$ in the thermodynamic limit, we require $\sum_{\ell=1}^k s^{[\ell]}\le m$ for each sequence.
For $0<\sigma<1/4$ and sufficiently large $m$ with $m\theta\le1$, we vary the repetition counts for several spin sizes to obtain $M\ge m^{2-2\sigma}$ nearly orthogonal images per bond while satisfying this constraint.
Controlling correlations between bonds as well, we find that the average $\overline\Phi$ in Eq.~\eqref{eq:emaverage} satisfies (SM, Secs.~S3--S5)
\begin{equation}
 \begin{aligned}
 \limsup_{L\to\infty}\frac{1}{\sqrt L}\Big\|\sum_j\hat m_j\Big\|
       &\le C_\sigma m^2,\\
 \limsup_{L\to\infty}\frac{1}{\sqrt L}\Big\|\sum_j\hat j'_j\Big\|
       &\le \frac{C_\sigma}{m^{1-\sigma}} .
 \end{aligned}\label{eq:mix}
\end{equation}
Positive constants $c_\sigma,C_\sigma$ may vary but are independent of $t,m,\theta$.
By Eqs.~\eqref{eq:limit}, \eqref{eq:tri}, and \eqref{eq:mix},
\begin{equation}
 \sqrt{M_\infty(t)}\le C_\sigma\biggl[m^2+\frac{t}{m^{1-\sigma}}\biggr]
 \le C_\sigma m^\sigma\biggl(m^2+\frac{t}{m}\biggr).
 \label{eq:budget}
\end{equation}
For $t\theta^3\le1$, choosing $m=t^{1/3}$ balances the two terms in parentheses.
For $t\theta^3>1$, this choice would violate $m\theta\le1$, so we take $m=1/\theta$. Then $m^2<t/m$.
Squaring gives
\begin{equation}
 M_\infty(t)\le
 \begin{cases}
 C_\sigma t^{4/3+2\sigma/3} & t\theta^3\le1,\\
 C_\sigma t^2\theta^{2-2\sigma} & t\theta^3>1 .
 \end{cases}\label{eq:first}
\end{equation}

\topic{Quasilocal charge densities}
For the bounds below, we construct quasilocal charge densities~\cite{IMPZ} from Eq.~\eqref{eq:row} with auxiliary spin $S$ independent of $s$ in Eq.~\eqref{eq:decomp}.
Set $n=2S+1$ and $\hat T=\hat T_S(u_1,\ldots,u_L)$.
We differentiate only the gate at site $j$~\cite{Pozsgay}, then set all $u_k=u=\theta\lambda$.
The finite-ring density and its continuity equation are
\begin{equation}
 \hat A_j(u)=\frac12(\ii a\hat T^\dagger\partial_{u_j}\hat T+\mathrm{h.c.}),\quad
 \dot{\hat A}_j=\hat U_{j-1}-\hat U_j,
 \label{eq:charge}
\end{equation}
where $\hat U_j$ is the charge current across bond $j$, chosen as in Sec.~S6 of the SM.
The continuity equation follows from Eq.~\eqref{eq:suth} (End Matter).
For fixed parameters, $\hat A_j$ is exponentially localized near $j$ in the normalized Hilbert--Schmidt norm (SM, Sec.~S6).
In the thermodynamic limit, its mean is $\mu=(2n)^{-1}\operatorname{Tr}_{{\rm A},j}(\ii a\hat L_j^\dagger\partial_u\hat L_j)$.

Summing Eq.~\eqref{eq:charge} over the ring cancels the currents, so the total charge and its symmetrized product with the total magnetization are conserved,
\[
 \frac12\Big\{\sum_i\hat A_i,\sum_j\hat S_j^z\Big\}
 =\frac12\sum_{i,d}\{\hat A_i,\hat S^z_{i+d}\}.
\]
The upper and lower bounds use different weights for the signed separation $-L/2<d\le L/2$.

\topic{Improved upper bound in the easy-axis regime}
For $t\theta^3>1$, no allowed $m$ improves on $t^{4/3}$ after squaring Eq.~\eqref{eq:budget}.
To bound $M_\infty(t)$ by $t/\theta$ to leading power [Eq.~\eqref{eq:main}], we set $m=1/\theta$ and decompose $\hat J$ differently.

As in Eq.~\eqref{eq:tri}, we seek a derivative that integrates to an endpoint difference.
Differentiating each symmetrized product introduces spin and charge currents $\hat j_j$ and $\hat U_j$ via the continuity equations.
Their contributions cancel separately in the uniform sum.

\begin{figure}[t]
\hypersetup{linkcolor=black}
\centering
\begin{tikzpicture}[x=2.36mm,y=8.8mm,font=\fontsize{8.5}{10}\selectfont,
  inner sep=0pt,outer sep=0pt,axis/.style={black,line width=.37pt},
  weight/.style={black,line width=.62pt}]
  \foreach \dy/\panel in {1.45/a,0/b}{
    \begin{scope}[shift={(0,\dy)}]
      \node at (-18.4,.5) {(\panel)};
      \draw[axis] (-16,1.16)--(-16,0)--(16,0);
      \foreach \h in {0,1}
        \draw[axis] (-16,\h)--++(-.3,0) node[left=.8mm] {$\h$};
    \end{scope}
  }
  \begin{scope}[shift={(0,1.45)},weight]
    \draw (-15,0)--(.5,0)--(.5,1)--(7,1)--(14,0)--(15,0);
    \node at (3.75,.5) {$v_R(d)$};
  \end{scope}
  \begin{scope}[weight]
    \draw (-15,0)--(-14,0)--(-7,1)--(7,1)--(14,0)--(15,0);
    \node at (0,.5) {$w_R(d)$};
    \foreach \d in {-15,...,15}{
      \pgfmathsetmacro{\w}{max(0,min(1,2-abs(\d)/7))}
      \fill (\d,\w) circle[radius=1.15pt];
      \fill (\d,{1.45+(\d>0)*\w}) circle[radius=1.15pt];
    }
  \end{scope}
  \foreach \pos/\lab in {-14/{-2R},-7/{-R},7/R,14/{2R}}
    \draw[axis] (\pos,0)--++(0,-.11) node[below=.9mm] {$\lab$};
  \draw[axis] (0,0)--++(0,-.11) node[below=.9mm,xshift=-.65pt] {$0$};
  \draw[axis] (1,0)--++(0,-.11) node[below=.9mm,xshift=.65pt] {$1$};
  \node[right=1mm] at (16,0) {$d$};
\end{tikzpicture}
\caption{\label{fig:weights}Weights for pairs of charge and magnetization densities in Eqs.~\eqref{eq:windows} and \eqref{eq:trial} ($R=7$ for illustration). (a) $v_R(d)$ is one for $1\le d\le R$, $2-d/R$ for $R<d<2R$, and zero otherwise. (b) $w_R(0)=1$ and $w_R(d)=v_R(|d|)$ for $d\ne0$.}
\end{figure}
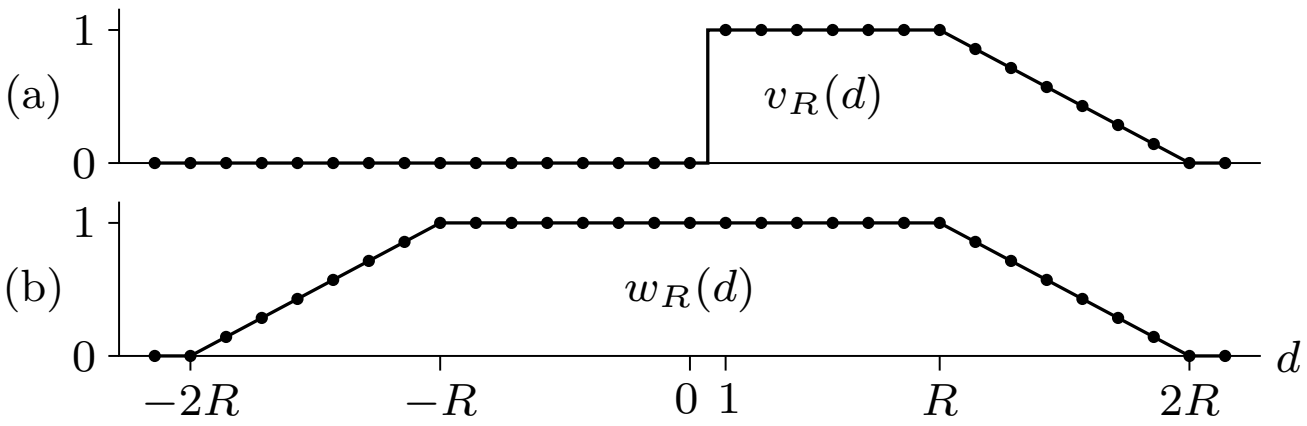

To isolate the total spin current $\hat J$, we weight each term $\tfrac12\{\hat A_i,\hat S^z_{i+d}\}$ by $v_R(d)$ [Fig.~\ref{fig:weights}(a)], where $R$ is a positive integer.
Differentiation and reindexing give the weight $v_R(d+1)-v_R(d)$.
The jump selects $d=0$, while the slope subtracts the average over $R\le d<2R$.
We separate out the mean charge density $\mu$ only in this average, so the slope contributes $-\mu\hat J-\hat{\mathcal D}_R$.
For $\lambda=0$ in Eq.~\eqref{eq:charge} and even $n$ with $n\theta\ge4$, we obtain (End Matter and SM, Sec.~S7)
\begin{equation}
 \begin{aligned}
 \mu\hat J &=-\frac{\dd}{\dd t}\hat B_R-\hat{\mathcal D}_R+\hat E+o(\sqrt L),\\
 \hat B_R&=\frac12\sum_{i,d}v_R(d)\{\delta\hat A_i,\hat S^z_{i+d}\}+\hat B_0,\\
 \hat{\mathcal D}_R&=\frac12\sum_j\bigl(\{\overline{\delta A}_j,\hat j_j\}
                 -\{\overline U_j,\hat S^z_{j+1}\}\bigr).
 \end{aligned}\label{eq:windows}
\end{equation}
Here $\delta\hat A_j=\hat A_j-\mu\id$ and $\overline O_j=R^{-1}\sum_{d=R}^{2R-1}\hat O_{j-d}$.
At the jump, we use $\hat A_j$ without subtracting its mean.
Local cancellations at $u=0$ reduce the two current terms to the $R$-independent sum $-\dot{\hat B}_0+\hat E$ up to the indicated error.
Since $v_R$ depends only on $d$, subtracting $\mu$ from $\hat A_i$ in $\hat B_R$ removes a multiple of the conserved total magnetization, which is orthogonal to $\hat J$.
This leaves $\dot{\hat B}_R$ unchanged.
For fixed parameters, the term following $\hat E$ has norm $o(\sqrt L)$ as $L\to\infty$.

To bound $\norm{\hat Q(t)}$, we integrate Eq.~\eqref{eq:windows}.
The derivative gives $\hat B_R(0)-\hat B_R(t)$, while $\norm{\hat{\mathcal D}_R}$ and $\norm{\hat E}$ enter the bound with a factor $t$.
By Eq.~\eqref{eq:limit},
\[
 \sqrt{M_\infty(t)}\le\limsup_{L\to\infty}
 \frac{2\norm{\hat B_R}+t\norm{\hat{\mathcal D}_R}+t\norm{\hat E}}{\mu\sqrt L}.
\]
For $R\ge n^2$, the weighted sum and $\hat B_0$ give $\limsup_{L\to\infty}\norm{\hat B_R}/\sqrt L\le Ca\sqrt R$.
The spatial average gives $\limsup_{L\to\infty}\norm{\hat{\mathcal D}_R}/\sqrt L\le Ca/\sqrt R$ (SM, Sec.~S8).

At $u=0$ in the easy-axis regime, the denominator in Eq.~\eqref{eq:gates} is $\rho=\sinh(n\theta/2)$.
By Eq.~\eqref{eq:axisordered}, $\limsup_{L\to\infty}\norm{\hat E}/\sqrt L\le Ca/\rho$.
In the easy-plane regime at $u=0$, $\rho=\sin(n\theta/2)\le1$ ($n\theta<\pi$). In the easy-axis regime, by contrast, $1/\rho$ decays exponentially with $n\theta$.
Since $\mu=(a/n)\coth(n\theta/2)\ge a/n$,
\[
 \sqrt{M_\infty(t)}\le Cn\left(\sqrt R+\frac{t}{\sqrt R}+\frac{t}{\rho}\right).
\]
For any $R$, $\sqrt R+t/\sqrt R\ge2\sqrt t$.
Since $n\ge4m$, the squared bound is at least $m$ times the target $tm$.
The factor $m$ leaves the exponent unchanged at fixed $\Delta>1$ [Eq.~\eqref{eq:fixed}] but diverges as $\theta\to0$.

For sufficiently large $m=1/\theta$, we again use $\overline\Phi$ [Eq.~\eqref{eq:emaverage}] to reduce the $t/\sqrt R$ term at fixed $R$.
Each product in $\hat{\mathcal D}_R$ contains one current, and this map average suppresses weighted sums of both currents (End Matter and SM, Sec.~S9).
Averaging each current and density separately preserves both continuity equations.
With a local approximation to the stored magnetization (SM, Sec.~S10.A), $\hat{\mathcal D}_R$ changes by a time derivative up to $o(\sqrt L)$.
We absorb this derivative into $-\dot{\hat B}_R$ (tildes denote the modified operators).
For $0<\sigma<1/4$ and $R\ge n^2+C_\sigma m^2\log^4(2t)$, spatial separation of the factors gives (End Matter and SM, Sec.~S10)
\begin{equation}
 \limsup_{L\to\infty}\!\frac{\norm{\widetilde B_R}}{\sqrt L}
  \!\le\! \frac{C_\sigma\sqrt R}{m},\;
 \limsup_{L\to\infty}\!\frac{\norm{\widetilde{\mathcal D}_R}}{\sqrt L}
  \!\le\! \frac{C_\sigma}{m^{2-\sigma}\sqrt R}.\label{eq:axisnorms}
\end{equation}
Integrating the modified Eq.~\eqref{eq:windows} with $\mu\ge a/n\ge1/(2mn)$ gives
\begin{equation}
 \sqrt{M_\infty(t)}\le C_\sigma n\left(\sqrt R+
              \frac{t}{m^{1-\sigma}\sqrt R}+\frac{t}{\rho}\right).
 \label{eq:axis}
\end{equation}
Map averaging reduces the second term by a factor of $m^{1-\sigma}$.
We balance the first two terms with $R=\lceil t/m^{1-\sigma}\rceil$ and take $n=2\lceil m\log(3t)\rceil$ to ensure $\rho\ge t$.
Since $m^3<t$, $R/m^2\ge t^{\sigma/3}$, so Eq.~\eqref{eq:axisnorms} applies for large $t$.
Squaring Eq.~\eqref{eq:axis} gives
\begin{equation}
 M_\infty(t)\le C_\sigma n^2R\le C'_\sigma \frac{t}{\theta}\,m^\sigma\log^2(3t)
  \quad (t\theta^3>1).
 \label{eq:axisupper}
\end{equation}

\topic{Lower bounds on the integrated current}
Projecting $\hat Q(t)$ onto a conserved operator $\hat B$ gives $\norm{\hat Q(t)}\ge t|\av{\hat J\hat B}|/\norm{\hat B}$.
In the easy-plane regime, Prosen's conserved charges~\cite{Prosen} and continuity in $\Delta$ at fixed $t$ give (SM, Sec.~S11)
\begin{equation}
 M_\infty(t)\ge \frac{t^2\sin^2\theta}{16}.
 \label{eq:plane}
\end{equation}
Near $\Delta=1$, this matches Eq.~\eqref{eq:first} to leading power for $t\theta^3>1$ but is far below $t^{4/3}$ for $t\theta^3\ll1$.

We relax the conservation requirement when $t\theta^3\le1$ or $\Delta>1$. Even if $\hat B$ is not conserved, $\av{\hat J(v)\hat B(v)}$ is constant under joint time evolution.
Integrating $\partial_v\av{\hat Q(v)\hat B(v)}$ over $[0,t]$ at fixed parameters gives (SM, Sec.~S12)
\begin{equation}
 \norm{\hat Q(t)}\norm{\hat B}\ge t|\av{\hat J\hat B}|-
 \norm{\dot{\hat B}}\int_0^t\norm{\hat Q(v)}\,\dd v .
 \label{eq:test}
\end{equation}
We control the integral by adapting the preceding upper bounds to intermediate times.

To obtain a large overlap with $\hat J$ while keeping $\norm{\hat B}$ and $\norm{\dot{\hat B}}$ small, we return to the symmetrized products $\tfrac12\{\hat A_i,\hat S^z_{i+d}\}$.
For the lower bound, we choose the charge parameters $n,\lambda$ and the width $R$ independently of their values in the easy-axis upper bound. At $\lambda=0$, as in that upper bound, the uniform sum of these products has vanishing overlap per site with $\hat J$ as $L\to\infty$.
At $\lambda=n/2$, this overlap is positive for $n\ge2$ and $n\theta\ll1$ [Eqs.~\eqref{eq:gammaeval} and \eqref{eq:collapse}].

With $\delta\hat A_j$ replacing $\hat A_j$, the uniform sum remains conserved.
For the charge parameters below, its norm grows linearly with $L$.
Thus at fixed $t$ the projection bound on $\norm{\hat Q(t)}/\sqrt L$ vanishes as $L\to\infty$ (SM, Sec.~S12).
By quasilocality, pairs of nearby densities dominate the overlap with $\hat J$.
We retain these pairs and taper the weight to keep $\norm{\dot{\hat B}}$ small.
We set
\begin{equation}
 \hat B=\frac12\sum_{j,d}w_R(d)\{\delta\hat A_j,\hat S^z_{j+d}\}.
 \label{eq:trial}
\end{equation}

Only the two slopes contribute to $\dot{\hat B}$ since $w_R$ has no jump at $d=0$ [Fig.~\ref{fig:weights}(b)].
To suppress both currents, we apply $\overline\Phi$ [Eq.~\eqref{eq:emaverage}] separately to each density, then subtract its mean.
Averaging changes each centered total by an amount exponentially small in $L$.
For sufficiently large $R$, quasilocality then ensures that the overlap per site with the original current $\hat J$ also changes little.
We again denote the resulting operator by $\hat B$.

Take $m=t^{1/3}$ for $t\theta^3\le1$, $m=1/\theta$ otherwise.
Set $n=\lfloor c_0m\rfloor$ ($c_0>0$ sufficiently small) and $\lambda=n/2$.
For sufficiently large $m$ and $C_\sigma m^2\log^4(2t)\le R\le t^3$ (End Matter and SM, Secs.~S13--S15),
\begin{subequations}\label{eq:three}
\begin{align}
 \lim_{L\to\infty}\frac{\av{\hat J\hat B}}{L}
 &\ge \frac{c}{m}, \label{eq:three-overlap}\\
 \limsup_{L\to\infty}\frac{\norm{\hat B}}{\sqrt L}
 &\le \frac{C_\sigma\sqrt R}{m}, \label{eq:three-norm}\\
 \limsup_{L\to\infty}\frac{\norm{\dot{\hat B}}}{\sqrt L}
 &\le \frac{C_\sigma}{m^{2-\sigma}\sqrt R}. \label{eq:three-dot}
\end{align}
\end{subequations}

We divide Eq.~\eqref{eq:test} by $L$ and apply Eqs.~\eqref{eq:limit} and \eqref{eq:three} as $L\to\infty$.
The $1/m$ factors in Eqs.~\eqref{eq:three-overlap} and \eqref{eq:three-norm} cancel.
For $F_\Delta(t)=tm$, stopping the integrations leading to Eqs.~\eqref{eq:first} and \eqref{eq:axisupper} at $v\le t$ with the parameters chosen for $t$ gives $M_\infty(v)\le C_\sigma t^{1+\sigma}m$.
This bounds the correction and yields (SM, Sec.~S16)
\begin{equation}
 \sqrt{M_\infty(t)}\ge\frac{t}{\sqrt R}
 \left(c_\sigma-C_\sigma m^\sigma\sqrt{\frac{t^{1+\sigma}}{mR}}\right).
 \label{eq:shrink}
\end{equation}
Matching $t/\sqrt R$ to $\sqrt{tm}$ suggests $R=t/m$.
Taking $R=\lceil t^{1+2\sigma}/m\rceil$ instead reduces the correction in parentheses to $O_\sigma((m/\sqrt t)^\sigma)=o(1)$ since $m\le t^{1/3}$.
For large $t$, squaring gives
\begin{equation}
 M_\infty(t)\ge c_\sigma t^{1-2\sigma}m.
 \label{eq:common}
\end{equation}

\topic{Combining the bounds}
For $t\theta^3\le1$, Eqs.~\eqref{eq:first} and \eqref{eq:common} give the leading power $tm=t^{4/3}$ for $M_\infty(t)$.
For $t\theta^3>1$, Eqs.~\eqref{eq:first} and \eqref{eq:plane} give $t^2\theta^2$ in the easy-plane regime, and Eqs.~\eqref{eq:axisupper} and \eqref{eq:common} give $tm=t/\theta$ in the easy-axis regime.
Since $m\le t^{1/3}$ and $\log^2(3t)\le t^{2\sigma/3}$ for large $t$, all three pairs of bounds yield
\[
 c_\sigma t^{-2\sigma}\le \frac{M_\infty(t)}{F_\Delta(t)}
                      \le C_\sigma t^\sigma .
\]
Taking $2\sigma<\ep$ proves the uniform bounds~\eqref{eq:main}.

At $\Delta=1$, Eq.~\eqref{eq:main} gives $z=3/2$.
Away from isotropy we need separate bounds because $\theta_\ep$ may shrink as $\ep\to0$.
For fixed $|\Delta|<1$, Eq.~\eqref{eq:plane} and $M_\infty(t)\le t^2/8$ give $z=1$.
For fixed $\Delta>1$, the total energy current~\cite{Bilocal} and total magnetization are conserved.
Their symmetrized product has overlap $\Delta/16$ per site with $\hat J(v)$.
For sufficiently large $C_\Delta$, restricting the pairs to $|d|\le R=\lceil C_\Delta t\rceil$ changes this overlap per site by $o(1)$ as $t\to\infty$, uniformly for $0\le v\le t$.
The restricted sum has squared norm $O_\Delta(LR)$, so projecting $\hat Q(t)$ onto it gives $M_\infty(t)\ge c'_\Delta t^2/R$ for large $t$.
For the upper bound, take $n=2\lceil\theta^{-1}\log(3t)\rceil$ and $R=\lceil t\rceil$ in Eq.~\eqref{eq:windows} without $\overline\Phi$.
For large $t$ this gives (SM, Sec.~S17)
\begin{equation}
 c_\Delta t\le M_\infty(t)\le C_\Delta t\log^2(2t) .
 \label{eq:fixed}
\end{equation}
Thus $z=2$ since $\log^2(2t)=t^{o(1)}$.
By symmetry under $\Delta\to-\Delta$, this proves Eq.~\eqref{eq:z}.

\topic{Discussion}
To leading power, superdiffusion persists up to $t_\times=\theta^{-3}\sim(2\delta)^{-3/2}$ on both sides of isotropy.
In our bounds, the isotropic choice $m=t^{1/3}$ saturates the constraint $m\theta\le1$ at $t=t_\times$.
The dashed line in Fig.~\ref{fig:cross} extends the isotropic $t^{1/3}$ law beyond $t_\times$.
When $t/t_\times$ grows as a positive power of $t$, the easy-plane lower bound~\eqref{eq:plane} forces $M_\infty(t)/t$ above this line, while the easy-axis upper bound~\eqref{eq:axisupper} forces it below.

At isotropy, the balance between $m^2$ and $t/m$ in Eq.~\eqref{eq:budget} has a simple counterpart in the kinetic theory of giant Bethe strings~\cite{GV,Screen}.
A string of length $\ell$ has a typical speed of order $1/\ell$.
Encounters with longer strings, whose mean spacing is of order $\ell^2$, screen its spin.
Matching the distance traveled to this spacing, $t/\ell\sim\ell^2$, gives $\ell\sim t^{1/3}$.

Our bounds determine the transport and crossover exponents without assuming a hydrodynamic equation.
They leave open whether $M_\infty(t)/t$ converges at fixed $\Delta>1$ and how spin correlations evolve through the crossover at $t\theta^3=O(1)$.
At isotropy, $z=3/2$ alone does not determine the scaling function of spin correlations.
Whether it coincides with the stationary KPZ scaling function remains an important open question.

\paragraph*{Note added.}\headdash
We recently became aware of independent work by Cao, Yu, and Li~\cite{Cao}, who report microscopic derivations of the spin transport exponents at fixed anisotropy. We further establish uniform bounds showing that the crossover time diverges with exponent $3/2$ as isotropy is approached from either side.

\paragraph*{Acknowledgments}\headdash
The author is grateful to Kazumasa A. Takeuchi and Masataka Watanabe for illuminating discussions on superdiffusion in integrable spin chains. The author was supported by JSPS KAKENHI Grant Numbers~JP23K17664, JP25K17312, and JP26H00385, by JST PRESTO, Japan (Grant Numbers~JPMJPR2256 and JPMJPR2596), and by JST CREST, Japan (Grant Number~JPMJCR26C1).

\paragraph*{Data availability}\headdash All results are derived analytically. The figures follow directly from the definitions and equations given here.

\paragraph*{AI Use Disclosure}\headdash
The author used ChatGPT and Codex (OpenAI, GPT-6 family, primarily GPT-6.3 Astra) to assist in developing and checking the proofs and preparing the manuscript, including figures and comparisons with prior work. The author reviewed the proofs and checked the figures and literature comparisons against the underlying equations and original sources.

\clearpage
\section*{End Matter}

\paragraph*{Local gates and the continuity equation for $\hat A_j$}\headdash
We first specify the gates in Eq.~\eqref{eq:row}.
Set $n=2s+1$ and take the basis with $\hat S_{\rm A}^z\ket{k}=(k-s)\ket{k}$, $k=0,\ldots,n-1$.
We use $(f,f_\perp)=(\sin,\sinh)$ in the easy-plane regime ($n\theta<\pi$) and $(\sinh,\sin)$ in the easy-axis regime.
By Eq.~\eqref{eq:ice}, each eigenvalue $r-n/2$ of $\hat S_{\rm A}^z+\hat S_j^z$ defines a block, $r=0,\ldots,n$.
Set $v_r=(r-n/2)\theta$ and $\rho=\sqrt{f(n\theta/2)^2+f_\perp(u)^2}$.
In the basis $\ket{r-1,\uparrow},\ket{r,\downarrow}$, the corresponding block is~\cite{ProsenReview,Faddeev}
\begin{equation}
 \begin{aligned}
 \hat L^{(r)}(u)&=\frac1\rho
 \begin{pmatrix} f(v_r-\ii u)& b_r\\ b_r&-f(v_r+\ii u)\end{pmatrix},\\
 b_r^2&=f(r\theta)f((n-r)\theta),\qquad b_r\ge0 .
 \end{aligned}
 \label{eq:gates}
\end{equation}
Only $\ket{0,\downarrow}$ remains at $r=0$ and only $\ket{n-1,\uparrow}$ at $r=n$.
At fixed $\lambda=u/\theta$, Eq.~\eqref{eq:gates} gives the isotropic limit~\cite{Q}
$\lim_{\theta\to0}\hat L_j(\theta\lambda)
=(\tfrac12+2\hat{\boldsymbol S}_{\rm A}\cdot\hat{\boldsymbol S}_j-\ii\lambda)
/\sqrt{n^2/4+\lambda^2}$.
At isotropy we use $\lambda_j$ for $u_j$ and $1/2$ for $a$ below.

To derive the continuity equation in Eq.~\eqref{eq:charge}, we use Eq.~\eqref{eq:gates} with auxiliary spin $S$ ($n=2S+1$).
Set $\partial_j=\partial_{u_j}$ and
$\hat F_j=[\hat h_j,\hat T]-\ii a(\partial_j-\partial_{j+1})\hat T$.
The derivative terms cancel around the ring, so
$\sum_k\hat F_k=[\hat H,\hat T]$ for arbitrary $u_k$.
By the Sutherland relation~\eqref{eq:suth}~\cite{Sutherland},
$\hat F_j=0$ whenever $u_j=u_{j+1}$.
At $u_1=\cdots=u_L=u$, varying $u_j$ alone can affect only $\hat F_{j-1}$ and $\hat F_j$.
Shifting $u_j$ and $u_{j+1}$ by the same amount keeps $\hat F_j=0$, so
$\hat Y_j\equiv\partial_j\hat F_j=-\partial_{j+1}\hat F_j$.
Differentiating the sum with respect to $u_j$ gives
$[\hat H,\partial_j\hat T]=\hat Y_j-\hat Y_{j-1}$.
Since $[\hat H,\hat T^\dagger]=0$ at the uniform point, the definition of $\hat A_j$ gives
$\dot{\hat A}_j=\tfrac a2[\hat T^\dagger(\hat Y_{j-1}-\hat Y_j)+\mathrm{h.c.}]$.
The continuity equation fixes $\hat U_j$ up to a term common to all bonds.
Section~S6 of the SM specifies our choice.

\paragraph*{Current suppression by averaging}\headdash
Under the assumptions of Eq.~\eqref{eq:mix}, we construct a map average satisfying
\[
 \limsup_{L\to\infty}\Big\|\sum_j c_j\hat X'_j\Big\|
 \le \frac{C_\sigma\norm c_2}{m^{1-\sigma}},
 \qquad \norm c_2^2=\sum_j|c_j|^2 ,
\]
for $\hat X'_j=\hat j'_j$ or $m\hat U'_j$ and any finitely supported weights $c$.
Here $\hat O'_j=\overline\Phi[\hat O_j]-\av{\overline\Phi[\hat O_j]}\id$.
Section~S8 of the SM gives the two choices of $n,\lambda$ for $\hat U_j$ used in Eqs.~\eqref{eq:axisnorms} and \eqref{eq:three}.
For local estimates we first take $L\to\infty$ at fixed auxiliary parameters and use open rows. Taking the normalized trace over each auxiliary spin after conjugation leaves the limiting inner products unchanged [SM, Eq.~(S6)].

On one bond ($c_k=\delta_{kj}$), we need $\norm{\hat X'_j}\le C_\sigma/m^{1-\sigma}$.
Each map preserves $\norm{\hat j_j}$ since the unitarity defect of $\hat T_s$ vanishes [SM, Eq.~(S3)].
We seek $M\ge m^{2-2\sigma}$ nearly orthogonal images
to gain a factor $1/\sqrt M$.

At isotropy, compare $k$ and $k+h$ iterations of $\Phi_s$.
The $k$ maps common to both sequences cancel in the inner product on the full chain.
To compute the overlap with $\hat j_j$, we can then trace out all but sites $j$ and $j+1$ after each of the remaining $h$ steps (SM, Sec.~S4).
As $s\to\infty$, $\hat{\boldsymbol S}_{\rm A}/(s+1/2)$ in Eq.~\eqref{eq:gates} acts as a uniformly distributed unit vector $\boldsymbol e$.
The gates share an auxiliary spin, so both physical spins rotate by $180^\circ$ about $\boldsymbol e$.
The current is the $z$ component of their cross product, which rotates with the spins.
The rotation matrix $2\boldsymbol e\boldsymbol e^{\mathsf T}-\id$ averages to $-\id/3$, giving $-\hat j_j/3$ for the current.
Thus for fixed $k,h$,
\[
 \lim_{L\to\infty}
 \frac{\av{\hat j_j^{[k]}\hat j_j^{[k+h]}}}{\norm{\hat j_j}^2}
 \xrightarrow{s\to\infty}(-1/3)^h .
\]
The overlap decreases in magnitude with $h$.

With one spin size $s$, $\sum_\ell s^{[\ell]}\le m$ allows only $1+\lfloor m/s\rfloor$ repetition counts.
We use $r$ sizes $s_1<\cdots<s_r$, each with $N$ repetition counts spaced by $d$.
Each tuple $\beta=(b_1,\ldots,b_r)$ with $0\le b_i<N$ specifies $db_i$ applications of $\Phi_{s_i}$.
We average equally over all $M=N^r$ combinations,
\begin{equation}
 \Phi_\beta=\Phi_{s_1}^{\,db_1}\circ\cdots\circ\Phi_{s_r}^{\,db_r},
 \qquad
 \overline\Phi=\frac1M\sum_\beta\Phi_\beta .
 \label{eq:emaverage}
\end{equation}
Each size multiplies $M$ by $N$ but adds at most $d(N-1)s_i$ to the spin sum.
With $d=\lceil\log^2m\rceil$, we can satisfy $M\ge m^{2-2\sigma}$ and $d(N-1)\sum_i s_i\le m$ (SM, Sec.~S3).

The maps commute after the auxiliary trace (SM, Sec.~S4.B). We can thus apply common maps last and cancel them in the limiting inner product.
At the largest size with unequal counts, at least $d$ repetitions remain on one side.
For well-separated sizes, these suppress the component on the interval where smaller spins contribute appreciably.
The overlap is uniformly $o(M^{-1})$ near isotropy (SM, Sec.~S4), so $\norm{\hat j'_j}^2=\norm{\hat j_j}^2/M+o(M^{-1})$.

The same norm estimate holds for all three bond operators $\hat I_j^\alpha=-\ii[\hat h_j,\hat S_j^\alpha]$, $\alpha=x,y,z$, with $\hat I_j^z=\hat j_j$ (SM, Sec.~S4.C).
We write $m\hat U_j$ as a linear combination of the $\hat I_j^\alpha$ with bounded operator coefficients plus a spectral derivative term.
Omitting this term and moving the coefficients outside the average costs $o(M^{-1/2})$ in norm (SM, Sec.~S9).
Thus $\norm{\hat X'_j}\le C_\sigma/\sqrt M$ for both currents.

Now take general $c$. Each $\hat X'_j$ acts only up to site $j+1$.
The components with zero partial trace over site $j+1$ are orthogonal across bonds. For $j<k$, tracing over $k+1$ gives zero since the term at $j$ acts trivially there.
Their weighted sum has squared norm at most $\sum_j|c_j|^2\norm{\hat X'_j}^2\le C_\sigma\norm c_2^2/M$.

We apply the maps in decreasing order of spin size, grouping the remaining terms by the step at which they first act trivially on $j+1$.
Later maps preserve this property and contract the norm.
At size $s_i$, averaging over larger spins has reduced the input norm to $O_\sigma(N^{-(r-i)/2})$.
We sum the $1/s_i$ bound [SM, Eq.~(S24)] over at most $dN$ steps.
The derivative term acts trivially on $j+1$ throughout and contributes $O(\norm c_2/m)$ [SM, Eqs.~(S41) and (S46)].
The total remainder is $o(M^{-1/2})\norm c_2$ (SM, Secs.~S5 and S9).
Hence
\[
 \limsup_{L\to\infty}\Big\|\sum_j c_j\hat X'_j\Big\|
 \le \frac{C_\sigma\norm c_2}{\sqrt M}
 \le \frac{C_\sigma\norm c_2}{m^{1-\sigma}} .
\]
For $\hat j'_j$, take $c_j=1/\sqrt R$ on $R$ consecutive bonds and zero elsewhere.
Summable covariances give the second bound in Eq.~\eqref{eq:mix} as $R\to\infty$.
For Eq.~\eqref{eq:axisnorms} we use the spatial average in Eq.~\eqref{eq:windows}, and for Eq.~\eqref{eq:three-dot} the weight differences on each slope in Eq.~\eqref{eq:trial}.
Both give $R$ weights of magnitude $1/R$, hence $\norm c_2=1/\sqrt R$.

\paragraph*{Spin current decomposition in the easy-axis regime}\headdash
To derive Eq.~\eqref{eq:windows} and bound both norms in Eq.~\eqref{eq:axisnorms}, set
\[
 \hat{\mathcal C}_d=\frac12\sum_j\bigl(\{\hat A_{j-d},\hat j_j\}
                   -\{\hat U_{j-d},\hat S^z_{j+1}\}\bigr).
\]
Restoring $\mu$ leaves $\dot{\hat B}_R$ unchanged. For $L>4R$, the continuity equations give, after shifting indices,
\begin{equation}\label{eq:axiscontact}
 \begin{aligned}
 \dot{\hat B}_R-\dot{\hat B}_0
 &=\sum_d [v_R(d+1)-v_R(d)]\hat{\mathcal C}_d\\
 &=\hat{\mathcal C}_0-\mu\hat J-\hat{\mathcal D}_R .
 \end{aligned}
\end{equation}
We separate $\mu$ only on the slope.

To absorb most of $\hat{\mathcal C}_0$ into $-\dot{\hat B}_0$ at $u=0$, we construct $\hat B_0$ from two terms (SM, Sec.~S7.A). In the first term, we pair the outgoing $a|\hat S_{\rm A}^z|$ at $j$ with $\hat S^z_{j+1}$ in a symmetrized product.
The time derivative of the auxiliary factor corrects the charge current.
After summation by parts, the time derivative of $\hat S^z_{j+1}$ corrects the charge density.
To leading order, the corrected current anticommutes with $\hat S^z_{j+1}$ and the density insertion is $2a\hat S_j^z\sgn(\hat S_{\rm A}^z+\hat S_j^z)$, with $\sgn(0)=0$.
Since $\hat j_j$ flips spin $j$, symmetrization averages the two diagonal entries at fixed incoming auxiliary magnetization.
The average vanishes except at $|\hat S_{\rm A}^z|=1/2$, where it equals $a/2$.
The time derivative of the second term in $\hat B_0$, built from the outgoing $a\sgn(\hat S_{\rm A}^z)/4$, cancels this contribution.
For the sum $\hat E$ of local reductions (SM, Sec.~S7), we obtain
\begin{equation}\label{eq:axisordered}
 \begin{gathered}
 \hat{\mathcal C}_0=-\dot{\hat B}_0+\hat E+o(\sqrt L),\\
 \limsup_{L\to\infty}\frac{\norm{\hat E}}{\sqrt L}\le Ca/\rho .
 \end{gathered}
\end{equation}
Equation~\eqref{eq:axiscontact} now gives Eq.~\eqref{eq:windows}.

For $R$ as specified before Eq.~\eqref{eq:axisnorms}, average each factor in $\hat{\mathcal D}_R$ using Eq.~\eqref{eq:emaverage}.
We truncate only the stored magnetization $\hat m_j$ (SM, Sec.~S10.A).
Using the same truncation in the spin density and current preserves the continuity equation.
Densities change by spatial differences and currents by time derivatives.
The continuity equations give $\widetilde{\mathcal D}_R-\hat{\mathcal D}_R=\dot{\hat X}_R+o(\sqrt L)$ upon summation [SM, Eq.~(S51)].
The bound $\norm{\hat B_R}/\sqrt L=O(a\sqrt R)$ includes an $O(an)$ contribution from $\hat B_0$ (SM, Sec.~S8). We also have $\norm{\hat X_R}/\sqrt L=O_\sigma(1+m/\sqrt R)$.
Since $a=O(1/m)$ and $\sqrt R\ge n\ge4m$, $\widetilde B_R=\hat B_R-\hat X_R$ satisfies the first bound.

In the thermodynamic limit, truncation separates the factors in $\widetilde{\mathcal D}_R$.
Equation~(S7) then extends the product bound (S58) to ring sums divided by $\sqrt L$.
On the left, spatial averages of $(\delta\hat A_j)'$ and $\hat U'_j$ give $O(1/(m\sqrt R))$ and $O_\sigma(m^{-2+\sigma}/\sqrt R)$.
On the right, weighted sums ($\norm c_2=1$) of spin current and density give $O_\sigma(m^{-1+\sigma})$ and $O(1)$ [SM, Eq.~(S57)], proving Eq.~\eqref{eq:axisnorms}.

\paragraph*{Overlap and norm bounds}\headdash
We derive Eq.~\eqref{eq:three} for $\hat B$ after averaging and centering both densities.

At $\lambda=n/2$, quasilocality ensures that setting $w_R(d)=1$ for all $d$ changes the overlap with $\hat J$ by only $O_\sigma(t^{-10})$ per site.
The two density sums then separate.
At fixed parameters, averaging changes each centered total by $O(Le^{-cL})$ in norm (SM, Sec.~S13).
We can therefore use the totals before averaging.
For any fixed $\lambda$, the unweighted overlap is
\begin{equation}
 \Gamma_n(\lambda)=\lim_{L\to\infty}
 \frac{\av{\hat J\{\hat A_{\rm tot},\hat S^z_{\rm tot}\}}}{2L},
 \label{eq:pairgamma}
\end{equation}
where $\hat A_{\rm tot}=\sum_j(\hat A_j-\av{\hat A_j}\id)$ and $\hat S^z_{\rm tot}=\sum_j\hat S_j^z$.

By translation invariance, fix the current on bond $(0,1)$.
Sites $i=0,1$ give zero since $\{\hat j_0,\hat S_i^z\}=0$.
For $k\ge1$, the sum over charge positions gives $\mu\nu(C_{k-1}-C_k)$ for each of the sites $-k$ and $1+k$ (SM, Sec.~S12).
Here $\mu=f(\theta)f(n\theta)/(4n\rho^2)$, $\nu=a f_\perp(2u)/\rho^2$, and $C_k$ is the covariance of the same auxiliary spin's magnetization before and after $k$ gates, with all spins at infinite temperature.
At isotropy we take the limit at fixed $\lambda$.
Since $C_k\to0$, the sum over $k$ on each side telescopes to $\mu\nu$ times the variance $C_0$, giving
\begin{equation}
 \Gamma_n(\lambda)=2\mu\nu C_0=\frac{n^2-1}{6}\mu\nu .
 \label{eq:gammaeval}
\end{equation}
At $\lambda=n/2$, both regimes give $2n^2\mu=1+O(x^2)$ and $n\nu=1+O(x^2)$ for $x=n\theta\le c_0$. Hence
\begin{equation}
 n\Gamma_n(n/2)=\frac{1-n^{-2}}{12}+O(x^2).
 \label{eq:collapse}
\end{equation}
For small $c_0$, $n=\lfloor c_0m\rfloor$ gives $c/m\le\Gamma_n(n/2)\le C/m$.
Restoring $w_R$ costs $O_\sigma(t^{-10})=o(1/m)$, proving Eq.~\eqref{eq:three-overlap}.

Center an $R$-site charge interval in a $3R$-site spin interval.
Translating both together counts each pair $Rw_R(d)$ times.
Thus each translate contributes $1/R$ times the symmetrized product of the interval sums to $\hat B$.
Each term has zero mean by spin reversal and norm $O(1/m)$ by H\"older's inequality and the fourth-moment bounds (S69).
After truncation only $O(R)$ translates overlap each term and contribute to $\norm{\hat B}^2$, giving Eq.~\eqref{eq:three-norm} (SM, Sec.~S14).

On each slope, truncation separates the factors in $\dot{\hat B}$.
Fix the position of the factor farther to the right and sum over the factors to its left using the differences $w_R(d+1)-w_R(d)$ as weights.
By Eqs.~(S58) and (S7), the bound on $\norm{\dot{\hat B}}/\sqrt L$ retains the factor $\norm c_2=1/\sqrt R$ after summation over the ring.
Thus $\hat U'(\hat S^z)'$ and $(\delta\hat A)'\hat j'$ each contribute $O_\sigma(m^{-2+\sigma}/\sqrt R)$ to this bound, giving Eq.~\eqref{eq:three-dot} (SM, Sec.~S15).
\end{document}


\title{Supplemental Material for Microscopic Proof of Spin Transport and Crossover Exponents in the XXZ Chain at Infinite Temperature}
\author{Kazuaki Takasan}
\affiliation{Department of Applied Physics, University of Tokyo, Hongo, Tokyo 113-0033, Japan}
\maketitle
\setcounter{secnumdepth}{2}

In this Supplemental Material, we establish the identities and estimates used in the Letter to bound the second moment of spin correlations from above and below.
For the first upper bound, Eq.~(15), we relate the second moment to the integrated spin current and prove the two estimates in Eq.~(13) (Secs.~\ref{sec:s1}--\ref{sec:s5}).
To improve this bound in the easy-axis regime, we introduce weighted sums of products of quasilocal charge and spin densities (Secs.~\ref{sec:s6}--\ref{sec:s10}).
The same construction, with a different spatial weight, also provides the trial operator for the lower bound in Secs.~\ref{sec:s12}--\ref{sec:s16}.
Both bounds make use of the map average introduced in Eq.~(29).
Section~\ref{sec:s11} derives the ballistic lower bound in the easy-plane regime, and Sec.~\ref{sec:s17} completes the proof at fixed anisotropy.

We use $\operatorname{Tr}$ for the ordinary trace and $\tr$ for the normalized trace, including partial traces over auxiliary spaces.
Our Hilbert--Schmidt inner product and norm are
\[
 (\hat X,\hat Y)=\tr(\hat X^\dagger\hat Y),\qquad
 \norm{\hat X}^2=(\hat X,\hat X).
\]
We denote the operator norm by $\nl{\cdot}$.

\section{Derivation of Eq.~(5) and its thermodynamic limit, Eq.~(6)}\label{sec:s1}

We express the second moment of spin correlations in terms of integrated currents on the ring and then take the thermodynamic limit.
Integrating the continuity equation from $0$ to $t$ gives
\[
 \hat S_j^z(t)-\hat S_j^z=\hat q_{j-1}(t)-\hat q_j(t).
\]
To relate spin correlations to integrated currents, we multiply these identities for $j=x$ and $j=0$ and take the normalized trace.
Both equal-time correlations are $C_L(x,0)$.
The reflection $j\mapsto x-j$ exchanges the two sites, so the two cross terms are equal by cyclicity of the trace.
Writing $K_x=\av{\hat q_x(t)\hat q_0(t)}$ and using translation invariance, we obtain
\[
 2[C_L(x,t)-C_L(x,0)]=K_{x+1}+K_{x-1}-2K_x .
\]

To compute $M_L(t)$, we multiply this identity by $x^2$ and sum over $-L/2<x\le L/2$ as in Eq.~(2).
Since $C_L(x,0)=\delta_{x,0}/4$, we obtain
\[
 2M_L(t)=\sum_x x^2(K_{x+1}+K_{x-1}-2K_x).
\]
For $x\ne L/2$, the coefficient of $K_x$ on the right-hand side is $(x+1)^2+(x-1)^2-2x^2=2$.
At $x=L/2$, both neighbors are at distance $L/2-1$ from the origin on the ring, so the coefficient is $2(L/2-1)^2-2(L/2)^2=2-2L$.
Thus
\[
 M_L(t)=\sum_x K_x-LK_{L/2}.
\]
Translation invariance gives $\sum_x K_x=\norm{\hat Q(t)}^2/L$, proving Eq.~(5).

To bound $K_x$ at large separations, we use time-translation invariance to write
\[
 K_x=\int_0^t \dd u\int_0^t \dd v\,
 \av{\hat j_x(u-v)\hat j_0}.
\]
The current $\hat j_x$ acts only on sites $x$ and $x+1$.
Let $\hat j_x^{(d)}(\tau)$ denote its time evolution under the Hamiltonian restricted to the $d$-neighborhood of this bond on the ring.
For $\Delta$ in a fixed compact interval, the nearest-neighbor interactions in Eq.~(1) are uniformly bounded.
The Lieb--Robinson bound~\cite{LR} in the form of \href{https://arxiv.org/pdf/1810.02428\#page=26}{Theorem~3.4(ii)} of Ref.~\cite{NSY} therefore gives
\begin{equation}
 \nl{\hat j_x(\tau)-\hat j_x^{(d)}(\tau)}
 \le Ce^{v_{\rm LR}|\tau|-d},
 \label{eq:s1-LR}
\end{equation}
where $C$ and $v_{\rm LR}$ are independent of $L$ and of $\Delta$ in the chosen interval.

For $|x|\ge2$, the distance between bonds $x$ and $0$ is $|x|-1$.
Choosing $d=|x|-2$ ensures that $\hat j_x^{(d)}(\tau)$ and $\hat j_0$ have disjoint supports.
Since $\av{\hat j_0}=0$, the normalized trace factorizes to give $\av{\hat j_x^{(d)}(\tau)\hat j_0}=0$.
Thus, by Eq.~\eqref{eq:s1-LR},
\[
\begin{aligned}
 |\av{\hat j_x(\tau)\hat j_0}|
 &=\big|\av{[\hat j_x(\tau)
 -\hat j_x^{(d)}(\tau)]\hat j_0}\big|\\
 &\le C'e^{v_{\rm LR}|\tau|-|x|}.
\end{aligned}
\]
Integrating over $u$ and $v$ with $\tau=u-v$ gives
\[
 |K_x|\le C_Te^{-|x|}
\]
for $|t|\le T$.
Increasing $C_T$ if necessary, this bound also holds for $|x|<2$.
In particular, $L|K_{L/2}|\le C_TLe^{-L/2}$, so the second term in Eq.~(5) vanishes as $L\to\infty$, uniformly in $t$ and $\Delta$ over the specified intervals.

To establish Eq.~(6), we now show that $\sum_x K_x$ converges as $L\to\infty$.
At fixed $x$, replacing $\hat j_x(\tau)$ by $\hat j_x^{(d)}(\tau)$ in the expression for $K_x$ incurs an error of at most $C'_T e^{-d}$ by Eq.~\eqref{eq:s1-LR}.
For fixed $d$, the resulting correlation is independent of $L$ on all sufficiently large rings.
Since $d$ can be taken arbitrarily large, $K_x$ converges uniformly in $t$ and $\Delta$ as $L\to\infty$.
The exponential bound on $|K_x|$ ensures uniform convergence of the sum over $x$.
We thus obtain
\[
 M_\infty(t)=\lim_{L\to\infty}
 \frac{\norm{\hat Q(t)}^2}{L}\ge0.
\]
Taking the square root then gives Eq.~(6).
The convergence remains uniform since $|\sqrt a-\sqrt b|\le\sqrt{|a-b|}$ for $a,b\ge0$.
Moreover, $M_\infty(t)$ is continuous in $\Delta$ at fixed $t$, as a uniform limit of continuous functions.

\section{Error in the spin current decomposition [Eqs.~(11) and (12)]}\label{sec:s2}

The product of gates in Eq.~(7) is unitary.
Taking the trace over the auxiliary spin closes the row and yields a transfer matrix that need not be unitary on a finite ring.
The error $\hat e_j^{(s)}$ in Eq.~(11) arises from this loss of unitarity.
For fixed auxiliary spin $s$, we show that
\begin{equation}\label{eq:s2-error}
 \norm{\hat e_j^{(s)}}
 \le \nl{\hat j_j}
 \norm{\hat T_s^\dagger\hat T_s-\id}
 \le C_*e^{-c_*L}
\end{equation}
uniformly in $j$.

In Subsection~\hyperref[guide:s2-A]{A}, we express $\hat T_s^\dagger\hat T_s-\id$ in terms of a remainder with zero partial trace over the auxiliary spin.
Its exponential decay along the row gives Eq.~\eqref{eq:s2-error} (Subsection~\hyperref[guide:s2-B]{B}).
In Subsection~\hyperref[guide:s2-C]{C}, we track the error through iteration, averaging, and time integration to obtain the $o(1)$ term in Eq.~(12).

\subsection{Deviation from unitarity}\label{guide:s2-A}

To see the first inequality in Eq.~\eqref{eq:s2-error}, set $\hat X=\hat T_s^\dagger\hat T_s-\id$.
By the definition of $\hat e_j^{(s)}$ in Eq.~(11),
\[
\begin{aligned}
 \norm{\hat e_j^{(s)}}
 &=\norm{\tfrac12\{\hat X,\hat j_j\}}\\
 &\le \tfrac12\big(\norm{\hat X\hat j_j}+\norm{\hat j_j\hat X}\big)\\
 &\le \nl{\hat j_j}\norm{\hat X}.
\end{aligned}
\]
To prove the second inequality, we bound the deviation of the transfer matrix from unitarity.
Since we also need this estimate for the quasilocal charge densities in Eq.~(16), we derive it for any fixed admissible auxiliary spin $S$ and any fixed real spectral parameter.
We write $n=2S+1$.
In the easy-plane regime, we assume $n\theta<\pi$, as in the End Matter.
We use a subscript $*$ for constants that may depend on the fixed auxiliary parameters.

Write $\hat W=\hat L_L\cdots\hat L_1$ and $\hat T=\operatorname{Tr}_{\rm A}\hat W$.
To see how closing the auxiliary row affects unitarity, we expand the two auxiliary traces in $\hat T^\dagger\hat T$.
With the auxiliary matrix units $\hat E_{ab}=|a\rangle\langle b|$, we obtain
\[
 \begin{aligned}
 \hat T^\dagger\hat T
 &=\sum_{a,b}
 \langle a|\hat W^\dagger|a\rangle
 \langle b|\hat W|b\rangle\\
 &=\sum_{a,b}
 \langle a|\hat W^\dagger
 \hat E_{ab}\hat W|b\rangle.
 \end{aligned}
\]
Each term thus involves the propagation of an auxiliary operator through the entire row.
For a row of $p$ gates, write
\[
 K_p(\hat Y)
 =(\hat L_p\cdots\hat L_1)^\dagger
 (\hat Y\otimes\id)
 (\hat L_p\cdots\hat L_1).
\]
To isolate the contribution that acts only on the physical sites, we decompose $K_p(\hat Y)$ as
\[
 K_p(\hat Y)
 =\id_{\rm A}\otimes
 \tr_{\rm A}[K_p(\hat Y)]
 +\hat r_p(\hat Y).
\]
By construction, $\tr_{\rm A}\hat r_p(\hat Y)=0$.
The first term contributes exactly the identity to $\hat T^\dagger\hat T$, since
\[
 \begin{aligned}
 \sum_a\tr_{\rm A}
 [K_L(\hat E_{aa})]
 &=\tr_{\rm A}
 [\hat W^\dagger\hat W]\\
 &=\id
 \end{aligned}
\]
by unitarity of $\hat W$.
We therefore have
\[
 \hat T^\dagger\hat T-\id
 =\sum_{a,b}
 \langle a|\hat r_L(\hat E_{ab})|b\rangle.
\]
For any operator $\hat D$ on the auxiliary spin and the physical sites, we have
\[
 \norm{\hat D}^2
 =\frac1n\sum_{a,b}
 \norm{\langle a|\hat D|b\rangle}^2.
\]
Hence each matrix element satisfies $\norm{\langle a|\hat D|b\rangle}\le\sqrt n\,\norm{\hat D}$.
Together with $\norm{\hat E_{ab}}=1/\sqrt n$, this shows that the second inequality in Eq.~\eqref{eq:s2-error} follows if we establish exponential decay of the component traceless on the auxiliary spin,
\[
 \norm{\hat r_p(\hat Y)}
 \le C_*e^{-c_*p}\norm{\hat Y}
\]
for every auxiliary operator $\hat Y$.

\subsection{Decay of the traceless auxiliary component}\label{guide:s2-B}

Write $F_p(\hat Y)=\tr_{\rm A}[K_p(\hat Y)]$.
Since $\tr_{\rm A}\hat r_p(\hat Y)=0$, the two terms in the decomposition of $K_p(\hat Y)$ are orthogonal.
Together with the unitarity of the gates, this gives
\[
 \norm{\hat Y}^2
 =\norm{F_p(\hat Y)}^2
 +\norm{\hat r_p(\hat Y)}^2.
\]
Thus, if a finite number $p_0$ of gates transfers at least a fixed fraction of the squared norm to the physical sites, i.e.,
\[
 \norm{F_{p_0}(\hat Y)}
 \ge\kappa\norm{\hat Y}
\]
for some $0<\kappa<1$ and every auxiliary operator $\hat Y$, then
\[
 \begin{aligned}
 \norm{\hat r_{p_0}(\hat Y)}^2
 &=\norm{\hat Y}^2-\norm{F_{p_0}(\hat Y)}^2\\
 &\le(1-\kappa^2)\norm{\hat Y}^2.
 \end{aligned}
\]
Such a lower bound holds whenever $F_{p_0}$ is injective, since its smallest singular value is then positive in finite dimensions.

To iterate this estimate, note that each subsequent gate acts only on the auxiliary spin and a new physical site.
It therefore leaves the component proportional to the auxiliary identity unchanged.
The residual $\hat r_p(\hat Y)$ may also act on the physical sites already visited.
Expanding it in an orthonormal operator basis on these sites and applying the same estimate to each auxiliary coefficient gives
\[
 \norm{\hat r_{p+p_0}(\hat Y)}^2
 \le(1-\kappa^2)\norm{\hat r_p(\hat Y)}^2.
\]
Since no individual gate can increase the residual norm, iterating this estimate over $\lfloor p/p_0\rfloor$ full blocks gives
\[
 \begin{aligned}
 \norm{\hat r_p(\hat Y)}
 &\le(1-\kappa^2)^{\lfloor p/p_0\rfloor/2}
 \norm{\hat Y}\\
 &\le C_*e^{-c_*p}\norm{\hat Y}.
 \end{aligned}
\]
It remains to show that $F_{p_0}$ is injective for some finite $p_0$.

Let $\mathcal U_p=\operatorname{ran}F_p^\dagger$, with $\mathcal U_0=\mathbb C\id$.
Since $\ker F_p=\mathcal U_p^\perp$, it suffices to show that $\mathcal U_p$ contains all auxiliary matrix units for some finite $p$.

For a single-site operator $\hat B$, define
\[
 \Psi_{\hat B}(\hat Z)
 =\operatorname{Tr}_{\rm site}
 \left[\hat L(\hat Z\otimes\hat B)\hat L^\dagger\right].
\]
By cyclicity of the trace and successive partial traces over the physical sites,
\[
 \begin{aligned}
 &F_p^\dagger(\hat B_1\otimes\cdots\otimes\hat B_p)\\
 &\qquad=\frac1{2^p}
 (\Psi_{\hat B_p}\circ\cdots\circ
 \Psi_{\hat B_1})(\id).
 \end{aligned}
\]
Since product operators span the physical operator space, these outputs span $\mathcal U_p$.

By unitarity, $\Psi_{\id/2}(\id)=\id$, so inserting this map as the first step gives $\mathcal U_p\subseteq\mathcal U_{p+1}$.
Since the auxiliary matrix space $M_n$ is finite dimensional, this sequence stabilizes at some finite $p_0$. Thus
\[
 \mathcal U:=\bigcup_{p\ge0}\mathcal U_p
 =\mathcal U_{p_0}
\]
is closed and invariant under every $\Psi_{\hat B}$.
It remains to show that $\mathcal U=M_n$.

We first generate the projector onto the highest auxiliary spin state.
Set $h=n-1$ and write the action of the gate in Eq.~(28) as
\[
 \begin{aligned}
 \hat L\ket{j,\uparrow}
 &=\alpha_j\ket{j,\uparrow}
 +\beta_{j+1}\ket{j+1,\downarrow},\\
 \hat L\ket{j,\downarrow}
 &=\delta_j\ket{j,\downarrow}
 +\beta_j\ket{j-1,\uparrow},
 \end{aligned}
\]
where $\beta_0=\beta_n=0$ and $\beta_j>0$ for $1\le j\le h$.
For brevity, write $\Psi_{\sigma\tau}=\Psi_{\ket{\sigma}\bra{\tau}}$. Then
\[
 \begin{aligned}
 \Psi_{\uparrow\uparrow}(\hat E_{jj})
 ={}&|\alpha_j|^2\hat E_{jj}\\
 &+|\beta_{j+1}|^2\hat E_{j+1,j+1}.
 \end{aligned}
\]
By unitarity, the two coefficients sum to one.
We can therefore compute the iterates of $\Psi_{\uparrow\uparrow}$ on diagonal matrices using a classical Markov chain on the auxiliary spin levels.
At each step, the chain either stays at the current level or moves up by one.
The upward transition probability is positive at every level below $h$, and $h$ is absorbing.
Hence
\[
 \Psi_{\uparrow\uparrow}^{\,p}(\id)
 \xrightarrow{p\to\infty}
 n\hat E_{hh}.
\]
Since $\mathcal U$ is closed, $\hat E_{hh}\in\mathcal U$.

We next lower one index at a time.
For $j>0$,
\[
 \Psi_{\uparrow\downarrow}(\hat E_{hj})
 =\alpha_h\overline{\beta_j}\hat E_{h,j-1}.
\]
Since $|\alpha_h|=1$ and $\beta_j>0$, this generates all $\hat E_{hj}$.
Taking adjoints gives all $\hat E_{jh}$, since
\[
 \Psi_{\hat B}(\hat Z)^\dagger
 =\Psi_{\hat B^\dagger}(\hat Z^\dagger).
\]
Finally, for $i,j>0$,
\[
 \begin{aligned}
 \Psi_{\downarrow\downarrow}(\hat E_{ij})
 ={}&\delta_i\overline{\delta_j}\hat E_{ij}\\
 &+\beta_i\overline{\beta_j}\hat E_{i-1,j-1}.
 \end{aligned}
\]
Subtracting the first term and dividing by the nonzero coefficient of the second lowers both indices by one.
Starting from $\hat E_{hj}$ and $\hat E_{ih}$, this generates all remaining matrix units. Thus $\mathcal U=M_n$, proving the injectivity of $F_{p_0}$ and hence the exponential decay of the residual norm.

Returning to the expansion of $\hat T^\dagger\hat T$ in auxiliary matrix units, we obtain
\begin{equation}\label{eq:s3-unit}
 \begin{aligned}
 \norm{\hat T^\dagger\hat T-\id}
 &\le\sum_{i,j}
 \norm{\langle i|\hat r_L(\hat E_{ij})|j\rangle}\\
 &\le C_*e^{-c_*L},
 \end{aligned}
\end{equation}
where we have absorbed the fixed factor $n^2$ into $C_*$.
Taking $S=s$ and setting the spectral parameter to zero completes the proof of Eq.~\eqref{eq:s2-error} for the error $\hat e_j^{(s)}$ in Eq.~(11).

\subsection{Error after iteration and time integration}\label{guide:s2-C}

To obtain the $o(1)$ term in Eq.~(12), we now track this error through the iteration of Eq.~(11).
On each bond, let
\[
 \hat e_j^{[k]}
 =\hat j_j^{[k]}-\hat j_j-\dot{\hat m}_j^{[k]}.
\]
Since $\Phi_s$ commutes with time evolution, Eq.~(11) gives
\[
 \begin{aligned}
 \hat e_j^{[0]}&=0,\\
 \hat e_j^{[k+1]}
 &=\Phi_s[\hat e_j^{[k]}]+\hat e_j^{(s)},
 \end{aligned}
\]
where $s=s^{[k+1]}$.

To bound the first term, recall that $\hat T$ is the sum of the $n$ diagonal blocks of the unitary operator $\hat W$.
Each block has operator norm at most one, so $\nl{\hat T}\le n$.
Hence
\[
 \begin{aligned}
 \norm{\Phi_s[\hat e_j^{[k]}]}
 &\le\nl{\hat T_s}^2
 \norm{\hat e_j^{[k]}}\\
 &\le(2s+1)^2\norm{\hat e_j^{[k]}}.
 \end{aligned}
\]
Iterating this bound together with Eq.~\eqref{eq:s2-error} controls the final error $\hat e_j^{[k]}$ for each fixed sequence of length $k$.
Let $\hat e_j$ denote the average of these errors over the same sequences used for $\hat j'_j$ and $\hat m_j$.
The triangle inequality then gives
\begin{equation}\label{eq:iterated-error}
 \norm{\hat j'_j-\hat j_j-\dot{\hat m}_j}
 =\norm{\hat e_j}\le C_*e^{-c_*L}
\end{equation}
uniformly in $j$.

Solving for the original spin current gives
\[
 \hat j_j=\hat j'_j-\dot{\hat m}_j-\hat e_j.
\]
By the triangle inequality and unitarity of time evolution, the contribution of the last term to the bound in Eq.~(12) satisfies
\[
 \begin{aligned}
 &\frac{1}{\sqrt L}
 \Big\|\int_0^t\sum_j\hat e_j(v)\,\dd v\Big\|\\
 &\quad\le\frac{|t|}{\sqrt L}
 \sum_j\norm{\hat e_j}\\
 &\quad\le C_*|t|\sqrt L\,e^{-c_*L}\\
 &\quad=o(1)
 \end{aligned}
\]
as $L\to\infty$ at fixed $t$ and auxiliary parameters.
This gives the $o(1)$ term in Eq.~(12).

\section{Bound on the stored magnetization in Eq.~(13)}\label{sec:s3}

For the average over sequences of maps in Eq.~(29), we prove the first bound in Eq.~(13),
\[
 \limsup_{L\to\infty}
 \frac{1}{\sqrt L}
 \Big\|\sum_{j=1}^L\hat m_j\Big\|
 \le C_\sigma m^2.
\]
We take the thermodynamic limit at fixed time and auxiliary parameters, keeping the physical chain periodic.

In Subsection \hyperref[guide:s3-A]{A}, we show that local inner products in the thermodynamic limit can be evaluated using open auxiliary rows.
In Subsection \hyperref[guide:s3-B]{B}, we relate the norms of extensive operators to sums of spatial correlations.
In Subsection \hyperref[guide:s3-C]{C}, we use the spatial correlations of the stored magnetization to show that each step with auxiliary spin $s$ contributes at most $Cs^2$ to the norm of the total stored magnetization divided by $\sqrt L$.
The desired bound then follows for each sequence before averaging, since
\[
 \sum_\ell (s^{[\ell]})^2
 \le\Big(\sum_\ell s^{[\ell]}\Big)^2
 \le m^2.
\]
Finally, in Subsection \hyperref[guide:s3-D]{D}, we choose the auxiliary spin sizes and repetition counts for the average used here and in Secs.~\ref{sec:s4} and~\ref{sec:s5}.

\subsection{Local inner products in the thermodynamic limit}\label{guide:s3-A}

By translation invariance on the ring,
\[
 \begin{aligned}
 \frac1L\Big\|\sum_{j=1}^L\hat m_j\Big\|^2
 &=\frac1L\sum_{j,k}(\hat m_j,\hat m_k)\\
 &=\sum_x(\hat m_0,\hat m_x),
 \end{aligned}
\]
where the sum over $x$ runs over the ring. We thus need to evaluate the inner products of the stored magnetizations at different bonds.

To see the advantage of leaving the auxiliary row open, consider first a single step with auxiliary spin $s$. Write
\[
 \hat W_{[a,b]}=\hat L_b\cdots\hat L_a.
\]
Omitting the two auxiliary traces in $\hat T_s^\dagger\hat T_{s,j}^z$ gives the open-row counterpart of $\hat m_j^{(s)}$ in Eq.~(11),
\[
 \begin{aligned}
 \hat m_j^{(s),[1]}
 &=\hat W^\dagger
 \bigl(\hat W_{[j+1,L]}
 \hat S_{\rm A}^z
 \hat W_{[1,j]}\bigr)\\
 &=\hat W_{[1,j]}^\dagger
 \hat S_{\rm A}^z
 \hat W_{[1,j]},
 \end{aligned}
\]
where the gates beyond the insertion cancel by unitarity.
Here the superscript $[1]$ indicates that the open auxiliary row starts at site $1$.
For $j<k$, we have
\[
 \hat W_{[1,k]}
 =\hat W_{[j+1,k]}\hat W_{[1,j]}.
\]
The common factor $\hat W_{[1,j]}$ then cancels in the inner product by cyclicity of the trace, giving
\[
 \begin{aligned}
 &(\hat m_j^{(s),[1]},\hat m_k^{(s),[1]})\\
 &\quad=
 \bigl(\hat S_{\rm A}^z,
 \hat W_{[j+1,k]}^\dagger
 \hat S_{\rm A}^z
 \hat W_{[j+1,k]}\bigr).
 \end{aligned}
\]
Thus only the gates between the two insertions enter the correlation.

\textit{Closing a row with an insertion.}---To use this identity for the periodic chain, we must show that the open and closed auxiliary rows give the same inner product in the thermodynamic limit, with the separation between the insertions fixed and both insertions far from the cut. We therefore first estimate the effect of closing a row with an operator insertion.

Since we also need this estimate for the quasilocal charge densities in Eq.~(16), we consider a general insertion $\hat B$ for any fixed admissible auxiliary spin $S$ and any fixed real spectral parameter.
Split the row as $\hat W=\hat W_+\hat W_-$, where
\[
 \hat W_-=\hat W_{[1,b-1]},\qquad
 \hat W_+=\hat W_{[b,L]},
\]
with empty products understood as identities.
Let $\hat B$ act on the auxiliary spin and sites $[b,L]$.
Inserting $\hat B$ between the two parts of the row gives
\[
 \begin{aligned}
 \hat W^\dagger(\hat W_+\hat B\hat W_-)
 &=\hat W_-^\dagger\hat W_+^\dagger
   \hat W_+\hat B\hat W_-\\
 &=\hat W_-^\dagger\hat B\hat W_-
 =:\hat Y.
 \end{aligned}
\]
We show that this cancellation persists up to an exponentially small error after closing the row. Define
\[
 \cC_{\hat W}[\hat O]
 =\hat T^\dagger\operatorname{Tr}_{\rm A}
 (\hat W\hat O).
\]
Since $\hat W\hat Y=\hat W_+\hat B\hat W_-$, the corresponding operator on the physical chain is
\[
 \cC_{\hat W}[\hat Y]
 =\hat T^\dagger\operatorname{Tr}_{\rm A}
 (\hat W_+\hat B\hat W_-).
\]
We claim that
\begin{equation}\label{eq:s3-cut}
\begin{aligned}
&\|\id_{\rm A}\otimes
\cC_{\hat W}[\hat Y]-\hat Y\|\\
&\qquad\le C_*e^{-c_*(b-1)}\|\hat B\|.
\end{aligned}
\end{equation}

To prove Eq.~\eqref{eq:s3-cut}, we again expand the two auxiliary traces in matrix units.
Setting $p=b-1$, we obtain
\[
\begin{aligned}
&\cC_{\hat W}[\hat Y]\\
&=\sum_{i,j}
\langle i|\hat W_-^\dagger
\underbrace{\hat W_+^\dagger\hat E_{ij}
\hat W_+\hat B}_{\displaystyle\hat B_{ij}}
\hat W_-|j\rangle\\
&=\sum_{i,j}
\langle i|K_p(\hat B_{ij})|j\rangle.
\end{aligned}
\]
Here $K_p$ acts trivially on sites $[b,L]$. As in Sec.~\ref{sec:s2}, expanding in an orthonormal operator basis on these sites extends the residual estimate to such inputs.
By unitarity of $\hat W_+$,
\[
\begin{aligned}
\sum_i\hat B_{ii}&=\hat B,\\
\|\hat B_{ij}\|
&\le\|\hat E_{ij}\|_{\rm op}\|\hat B\|
=\|\hat B\|.
\end{aligned}
\]
The components proportional to the auxiliary identity therefore give
\[
\sum_i\tr_{\rm A}
[K_p(\hat B_{ii})]
=\tr_{\rm A}\hat Y.
\]
Hence
\[
\begin{aligned}
\cC_{\hat W}[\hat Y]
={}&\tr_{\rm A}\hat Y\\
&+\sum_{i,j}
\langle i|\hat r_p(\hat B_{ij})|j\rangle.
\end{aligned}
\]
On the other hand,
\[
\hat Y
=\id_{\rm A}\otimes
\tr_{\rm A}\hat Y
+\hat r_p(\hat B).
\]
Subtracting the two expressions and using the matrix element bound derived in Sec.~\ref{sec:s2}, we obtain
\[
\begin{aligned}
&\|\id_{\rm A}\otimes
\cC_{\hat W}[\hat Y]-\hat Y\|\\
&\quad\le\|\hat r_p(\hat B)\|
+\sqrt n\sum_{i,j}\|\hat r_p(\hat B_{ij})\|\\
&\quad\le C_*e^{-c_*p}\|\hat B\|,
\end{aligned}
\]
where we used the exponential decay of the residual norm and the fact that $n$ is fixed.
This proves Eq.~\eqref{eq:s3-cut}.

For a row starting at site $a$, write, as in Ref.~\cite{Boos},
\[
\VV_j^{[a]}(\hat O)
=\hat W_{[a,j-1]}^\dagger
\hat O\hat W_{[a,j-1]}.
\]
For the stored magnetization in Eq.~(11), take $\hat B=\hat S_{\rm A}^z$ and $b=j+1$. Then
\[
\begin{aligned}
\hat Y&=\hat m_j^{(s),[1]}
=\VV_{j+1}^{[1]}(\hat S_{\rm A}^z),\\
\hat m_j^{(s)}
&=\operatorname{Herm}\cC_{\hat W}[\hat Y],
\end{aligned}
\]
where $\operatorname{Herm}X=(X+X^\dagger)/2$.
Since $\hat Y$ is Hermitian, taking the Hermitian part in Eq.~\eqref{eq:s3-cut} gives
\[
\|\id_{\rm A}\otimes\hat m_j^{(s)}
-\hat m_j^{(s),[1]}\|
\le C_*e^{-c_*j}.
\]

\textit{Local approximation.}---We next approximate both $\hat Y$ and $\cC_{\hat W}[\hat Y]$ by the same physical operator supported on a finite interval around the insertion. We may place the cut far from any fixed interval, since products of gates on disjoint sets of physical sites have commuting matrix elements in the auxiliary space and can therefore be cycled under the auxiliary trace.

Suppose that $\hat B$ acts on the auxiliary spin and a fixed interval $[b,e]$.
Retaining only the $p$ gates immediately preceding the insertion, define
\[
\hat Y_p
=\hat W_{[b-p,b-1]}^\dagger
\hat B\hat W_{[b-p,b-1]},
\qquad 0\le p\le b-1.
\]
We keep the approximation $\tr_{\rm A}\hat Y_p$ fixed as we conjugate by the remaining gates.
These gates act trivially on its support, so unitarity preserves the norm of the difference from this approximation. Thus, by Sec.~\ref{sec:s2},
\[
\begin{aligned}
&\|\hat Y-\id_{\rm A}\otimes
\tr_{\rm A}\hat Y_p\|\\
&\quad=\|\hat Y_p-\id_{\rm A}\otimes
\tr_{\rm A}\hat Y_p\|\\
&\quad\le C_*e^{-c_*p}\|\hat B\|.
\end{aligned}
\]
Combining this with Eq.~\eqref{eq:s3-cut}, we obtain
\[
\|\cC_{\hat W}[\hat Y]
-\tr_{\rm A}\hat Y_p\|
\le C_*e^{-c_*p}\|\hat B\|.
\]
Both operators are therefore approximated by the same physical operator $\tr_{\rm A}\hat Y_p$, supported on $[b-p,e]$.

For a physical operator $\hat O$ supported on $[b,e]$, take
\[
\hat B=\hat W_{[b,e]}^\dagger
\hat O\hat W_{[b,e]}.
\]
For auxiliary spin $s$ at zero rapidity, this gives
\[
\begin{aligned}
\cC_{\hat W}[\hat Y]&=\Phi_s[\hat O],\\
\tr_{\rm A}\hat Y_p
&=R_{s,[b-p,e]}[\hat O],
\end{aligned}
\]
where we define the reduced map on an interval $I$ by
\[
R_{s,I}[\hat O]
=\tr_{\rm A}
(\hat W_I^\dagger\hat O\hat W_I).
\]
Each application of this map uses a fresh auxiliary spin.

\textit{Finite sequences of rows.}---We now extend the local approximation to a fixed number $h$ of rows, including any initial insertion.
Choose a common cut at least $L/3$ sites from the fixed interval containing the inputs.
For $1\le w\le L/10$, allocate
\[
p=\left\lfloor\frac{w}{h+1}\right\rfloor
\]
additional sites to each row. At each step, apply the preceding construction to the local approximation obtained at the previous step.
Its support extends by at most $p$ sites to the left.

For a periodic row of auxiliary dimension $n_i$, the error from the preceding steps grows by at most a factor $n_i^2$, as shown in Sec.~\ref{sec:s2}.
The new error at each step is bounded by $C_*e^{-c_*p}$ times the norm of the input, which remains bounded at fixed parameters.
Since the number of rows is fixed, the total error is at most
\[
C_*e^{-c_*w}.
\]
The same local approximation applies to the open rows, since unitary conjugation preserves the norm and subsequent rows leave earlier auxiliary spins untouched.
Taking normalized partial traces over the auxiliary spins also gives the same approximation, since these traces contract the norm and leave physical operators unchanged.

Let $X_L,Y_L$ be two such periodic outputs, and denote the corresponding open and reduced outputs by superscripts.
For the reduced outputs, the auxiliary spin is traced out after each conjugation. At fixed $w$, the common local approximations are independent of $L$ for all sufficiently large rings. By the Cauchy--Schwarz inequality, each of the three inner products differs from the inner product of these approximations by at most $C_*e^{-c_*w}$.
Thus the three limits exist and agree as we take $L\to\infty$ and then $w\to\infty$,
\begin{equation}\label{eq:row-inner}
\begin{aligned}
\lim_{L\to\infty}(X_L,Y_L)
&=\lim_{L\to\infty}
(X_L^{\rm open},Y_L^{\rm open})\\
&=\lim_{L\to\infty}
(X_L^{\rm red},Y_L^{\rm red}),
\end{aligned}
\end{equation}
where unused factors carry identities.
Any common sequence of subsequent rows preserves this inner product in the thermodynamic limit, since the corresponding unitary conjugations on the open rows cancel in the inner product.

On local inputs, we also define
\[
\VV_\ell(\hat O)
=\lim_{a\to-\infty}
\VV_\ell^{[a]}(\hat O).
\]
This limit exists in the normalized Hilbert--Schmidt norm. Indeed, once the row extends beyond the support of $\hat O$, two continuations through at least $p$ additional sites differ by at most $C_*e^{-c_*p}\|\hat O\|$.
The limit acts only on the physical sites.

Uniform operator norm bounds also pass to the limit. Indeed, for any local operator $\hat D$, right multiplication by $\hat D$ is continuous in the normalized Hilbert--Schmidt norm. Thus
\[
\begin{aligned}
\|\VV_\ell(\hat O)\hat D\|
&=\lim_{a\to-\infty}
\|\VV_\ell^{[a]}(\hat O)\hat D\|\\
&\le\|\hat O\|_{\rm op}\|\hat D\|.
 \end{aligned}
\]
By density, left multiplication by $\VV_\ell(\hat O)$ extends to a bounded operator on the Hilbert--Schmidt completion of the local operators, with norm at most $\|\hat O\|_{\rm op}$.

Finally, simultaneous reversal of the physical and auxiliary spins preserves the gate in Eq.~(28).
Thus $\hat m_j^{(s)}$, $\hat j_j$, and $\hat S_j^z$, as well as their images under the maps $\Phi_s$, are odd under physical spin reversal and have zero trace.

\subsection{Norms of extensive operators}\label{guide:s3-B}

Let $\hat O_{j,L}$ be translates of a centered operator with uniformly bounded norm, admitting the local approximations constructed in Subsection A.
For each fixed separation $x$, Eq.~\eqref{eq:row-inner} gives the existence of the limit
\[
 \mathcal G(x)=\lim_{L\to\infty}
 (\hat O_{0,L},\hat O_{x,L}).
\]
To interchange the thermodynamic limit and the sum over $x$, we establish a summable bound on the correlations uniform in $L$.

Let $\hat O_{j,w}$ denote a local approximation supported within a distance $w+d_0$ of $j$, with $d_0$ fixed, satisfying
\[
 \|\hat O_{j,L}-\hat O_{j,w}\|
 \le C_*e^{-c_*w}.
\]
Since centering is an orthogonal projection, we can center the approximations without increasing the error.

For $-L/2<x\le L/2$ and sufficiently large $|x|$, take $w=\lfloor|x|/6\rfloor$.
Since the periodic operators are independent of the cut, we can choose the cut separately for each local approximation.
The two approximations then have disjoint supports, so factorization of the trace gives
\[
 (\hat O_{0,w},\hat O_{x,w})
 =\tr(\hat O_{0,w}^\dagger)
 \tr(\hat O_{x,w})=0.
\]
Thus, by the Cauchy--Schwarz inequality,
\[
 \begin{aligned}
 &|(\hat O_{0,L},\hat O_{x,L})|\\
 &\quad\le
 \|\hat O_{0,L}-\hat O_{0,w}\|\,\|\hat O_{x,L}\|\\
 &\qquad+
 \|\hat O_{0,w}\|\,\|\hat O_{x,L}-\hat O_{x,w}\|\\
 &\quad\le C_*e^{-c_*|x|}.
 \end{aligned}
\]
Increasing $C_*$ to cover short separations, we obtain the desired summable bound.
Translation invariance and dominated convergence then give
\begin{equation}\label{eq:s1-full}
\begin{aligned}
\lim_{L\to\infty}
\frac1L\Big\|\sum_{j=1}^L\hat O_{j,L}\Big\|^2
&=\sum_{x\in\mathbb Z}\mathcal G(x)\\
&\equiv\|\hat O\|_0^2.
 \end{aligned}
\end{equation}

We next show how bounds on finite weighted sums carry over to the sum over the entire ring.
For the limiting operators $\hat O_j$, define
\[
 \|\hat O\|_{\sup}
 =\sup_{\|c\|_{\ell^2}=1}
 \Big\|\sum_jc_j\hat O_j\Big\|,
\]
where the supremum is taken over finitely supported sequences $c$. We show that
\[
 \|\hat O\|_0^2
 \le\|\hat O\|_{\sup}^2
 \le\sum_{x\in\mathbb Z}|\mathcal G(x)|.
\]
Since $c$ has finite support, we can take the thermodynamic limit term by term in the squared norm. By translation invariance,
\[
 \begin{aligned}
 \Big\|\sum_jc_j\hat O_j\Big\|^2
 &=\lim_{L\to\infty}
 \Big\|\sum_jc_j\hat O_{j,L}\Big\|^2\\
 &=\sum_{j,k}\overline{c_j}c_k\mathcal G(k-j)\\
 &=\sum_x\mathcal G(x)\sum_j\overline{c_j}c_{j+x}.
 \end{aligned}
\]
The upper bound follows from the Cauchy--Schwarz inequality,
\[
 \Big|\sum_j\overline{c_j}c_{j+x}\Big|
 \le\|c\|_{\ell^2}^2=1.
\]

For the lower bound, take $c_j=1/\sqrt N$ for $1\le j\le N$ and zero otherwise.
For $|x|<N$, exactly $N-|x|$ values of $j$ satisfy $1\le j,j+x\le N$. Thus
\[
 \begin{aligned}
 \|\hat O\|_{\sup}^2
 &\ge\frac1N\Big\|\sum_{j=1}^N\hat O_j\Big\|^2\\
 &=\sum_{|x|<N}
 \left(1-\frac{|x|}{N}\right)\mathcal G(x).
 \end{aligned}
\]
By absolute summability of the correlations, the right-hand side tends to $\sum_x\mathcal G(x)=\|\hat O\|_0^2$ as $N\to\infty$, proving the lower bound.
Here the thermodynamic limit $L\to\infty$ is taken before $N\to\infty$.

\subsection{Spatial correlations of the stored magnetization}\label{guide:s3-C}

We first show that a single row with auxiliary spin $s$ at zero rapidity gives
\[
 \|\hat m^{(s)}\|_{\sup}\le Cs^2
\]
for $s\ge1$ and $(2s+1)\theta\le c_0$, with $c_0>0$ sufficiently small. By Subsection B, it suffices to bound the sum of the absolute values of the spatial correlations by $Cs^4$.

\textit{Action on diagonal operators.}---As shown in Subsection A, only the gates between the two insertions enter the correlation on an open row. We can therefore evaluate the correlation by tracing out the intervening physical spins one at a time.
Since we also need this calculation in Secs.~\ref{sec:s8}, \ref{sec:s9}, and \ref{sec:s12}, we consider a general diagonal operator $G$ on an auxiliary spin of size $S$, with $n=2S+1$.

Writing $K=K_1$ in the notation of Sec.~\ref{sec:s2}, define
\[
 \begin{aligned}
 P_{\rm d}G
 &=\tr_{\rm site}K(G)\\
 &=\tr_{\rm site}
 [\hat L^\dagger(G\otimes\id)\hat L].
 \end{aligned}
\]
Magnetization conservation ensures that $P_{\rm d}G$ is again diagonal. We identify $G$ with its diagonal entries $G_r$, $0\le r<n$, and use the inner product
\[
 (G,B)_{\rm aux}
 =\frac1n\sum_{r=0}^{n-1}G_r^*B_r.
\]

By Eq.~(28), the squared amplitude for exchanging one unit of magnetization in block $r$ is
\[
 g_r=\frac{f(r\theta)f((n-r)\theta)}{\rho^2},
 \qquad g_0=g_n=0.
\]
Averaging over the two states of the physical spin gives
\[
 \begin{aligned}
 (P_{\rm d}G)_r
 ={}&G_r+\frac{g_r}{2}(G_{r-1}-G_r)\\
 &+\frac{g_{r+1}}2(G_{r+1}-G_r),
 \end{aligned}
\]
where terms with indices outside the range are omitted.
Thus $P_{\rm d}$ is a real symmetric matrix that preserves constants.

At isotropy,
\[
 g_r=\frac{r(n-r)}{n^2/4+\lambda^2}.
\]
In particular, at zero rapidity, taking $G=\hat S_{\rm A}^z$, with $G_r=r-S$, gives
\[
 \begin{aligned}
 (P_{\rm d}G)_r
 &=G_r+\frac{g_{r+1}-g_r}{2}\\
 &=\left(1-\frac4{n^2}\right)G_r.
 \end{aligned}
\]

\textit{Uniform decay bound.}---We now establish a uniform decay bound for general centered diagonal operators. We consider two parameter regimes,
\[
 \begin{aligned}
 &n\theta\le c_0,\qquad |\lambda|\le n/2,\\
 &n\theta\ge4,\qquad u=0
 \quad\text{in the easy-axis regime}.
 \end{aligned}
\]
Writing $\delta_rG=G_r-G_{r-1}$, we show that
\begin{equation}\label{eq:s3-gap}
\begin{aligned}
(G,(I-P_{\rm d})G)_{\rm aux}
&=\frac1{2n}\sum_{r=1}^{n-1}
g_r|\delta_rG|^2,\\
\|P_{\rm d}^pG\|
&\le e^{-cp/n^2}\|G\|
\quad(\tr_{\rm A}G=0).
\end{aligned}
\end{equation}
The first line follows by summation by parts and holds for all admissible parameters. To prove the second line, we bound the eigenvalues of $P_{\rm d}$ away from both $1$ and $-1$ on the subspace of centered operators.

We first establish the lower bound
\[
g_r\ge c\frac{r(n-r)}{n^2}
\qquad(1\le r<n).
\]
For $n\theta\le c_0$ and $|\lambda|\le n/2$, this follows from $f(x)\ge cx$ for $0\le x\le c_0$ and $\rho^2\le C(n\theta)^2$, with the isotropic case following from the explicit expression above. In the easy-axis regime with $n\theta\ge4$ and $u=0$,
\[
\begin{aligned}
g_r
&=\frac{(1-e^{-2r\theta})
(1-e^{-2(n-r)\theta})}
{(1-e^{-n\theta})^2}\\
&\ge c\min\{1,r\theta,(n-r)\theta\},
\end{aligned}
\]
since $\max(r,n-r)\theta\ge2$.
This also gives the desired lower bound.

For centered $G$, we have
\[
\|G\|^2
=\frac1{n^2}\sum_{i<j}|G_j-G_i|^2.
\]
Writing $G_j-G_i=\sum_{r=i+1}^j\delta_rG$ and applying the Cauchy--Schwarz inequality gives
\[
|G_j-G_i|^2
\le n\sum_{r=i+1}^j|\delta_rG|^2.
\]
Since exactly $r(n-r)$ pairs satisfy $i<r\le j$, we obtain
\[
\begin{aligned}
\|G\|^2
&\le\frac1n\sum_{r=1}^{n-1}
r(n-r)|\delta_rG|^2\\
&\le Cn^2(G,(I-P_{\rm d})G)_{\rm aux}.
\end{aligned}
\]
This bounds the eigenvalues of $P_{\rm d}$ from above by $1-c/n^2$ on the centered subspace.

To bound the eigenvalues from below, set $H_r=(-1)^rG_r$.
Using $g_r\le1$ in the first line of Eq.~\eqref{eq:s3-gap}, we obtain
\[
\begin{aligned}
&2n(G,(I+P_{\rm d})G)_{\rm aux}\\
&\quad\ge4\sum_{r=0}^{n-1}|G_r|^2
-\sum_{r=1}^{n-1}|G_r-G_{r-1}|^2\\
&\quad=2|H_0|^2+2|H_{n-1}|^2
+\sum_{r=1}^{n-1}|\delta_rH|^2.
\end{aligned}
\]
Since $H_j=H_0+\sum_{r=1}^j\delta_rH$, another application of the Cauchy--Schwarz inequality gives
\[
|H_j|^2
\le n\left(|H_0|^2+
\sum_{r=1}^{n-1}|\delta_rH|^2\right).
\]
Averaging over $j$, we find
\[
\|G\|^2
\le 2n^2(G,(I+P_{\rm d})G)_{\rm aux}.
\]
Thus all eigenvalues on the centered subspace have absolute value at most $1-c/n^2$, proving the second line of Eq.~\eqref{eq:s3-gap}.

\textit{Sum of spatial correlations.}---For a centered diagonal operator $G$, write
\[
G[j]=\VV_{j+1}(G).
\]
For $x\ge0$, the common part of the two open rows cancels in the trace, as in Subsection A.
Tracing out sites $j+x,\ldots,j+1$ in this order applies $P_{\rm d}$ to $G$ exactly $x$ times.
Since $P_{\rm d}$ is self-adjoint, the correlation depends only on $|x|$. We obtain
\begin{equation}\label{eq:s3-cov}
\begin{aligned}
\langle G[j]^\dagger G[j+x]\rangle
&=(G,P_{\rm d}^{|x|}G)_{\rm aux},\\
\|G[\cdot]\|_{\sup}
&\le Cn\|G\|.
\end{aligned}
\end{equation}
The first line holds for all admissible parameters. In the two regimes of Eq.~\eqref{eq:s3-gap}, the second line follows from Subsection B and the decay bound,
\[
\begin{aligned}
\|G[\cdot]\|_{\sup}^2
&\le\sum_{x\in\mathbb Z}
|(G,P_{\rm d}^{|x|}G)_{\rm aux}|\\
&\le\|G\|^2\sum_{x\in\mathbb Z}
e^{-c|x|/n^2}\\
&\le Cn^2\|G\|^2.
\end{aligned}
\]

In particular, at isotropy and zero rapidity, the eigenvalue obtained above gives, for $G=\hat S_{\rm A}^z$ with $S>0$,
\[
\frac{\langle G[j]G[j+x]\rangle}
{\langle G[j]^2\rangle}
=\left(1-\frac4{n^2}\right)^{|x|}.
\]
For large $n$, these spatial correlations decay over a distance of order $n^2$.

More generally, for the stored magnetization with auxiliary spin $s$, we have
\[
\|\hat S_{\rm A}^z\|^2
=\frac1{2s+1}\sum_{r=0}^{2s}(r-s)^2
=\frac{s(s+1)}3.
\]
Hence Eq.~\eqref{eq:s3-cov} gives
\[
\|\hat m^{(s)}\|_{\sup}
\le C(2s+1)\sqrt{\frac{s(s+1)}3}
\le C's^2
\]
for $s\ge1$ and $(2s+1)\theta\le c_0$.

Finally, consider a sequence of $k$ maps. By the recursion after Eq.~(12), each step contributes its stored magnetization transformed by all subsequent rows. By Eq.~\eqref{eq:row-inner}, these rows preserve the norm of every finite weighted sum in the thermodynamic limit. Thus, if each spin satisfies the above conditions and $\sum_{\ell=1}^k s^{[\ell]}\le m$, the triangle inequality gives
\[
\begin{aligned}
\|\hat m^{[k]}\|_{\sup}
&\le C\sum_{\ell=1}^k(s^{[\ell]})^2\\
&\le C\left(\sum_{\ell=1}^ks^{[\ell]}\right)^2\\
&\le Cm^2.
\end{aligned}
\]
Taking the convex average over sequences preserves this bound, giving
\begin{equation}\label{eq:stored-bound}
 \|\hat m\|_{\sup}\le Cm^2.
\end{equation}

\subsection{Choice of parameters}\label{guide:s3-D}

Fix $0<\sigma<1/4$ and take $m$ sufficiently large for this $\sigma$, with $m\theta\le1$. We now choose the parameters of the average in Eq.~(29) so that the same average can be used for both bounds in Eq.~(13).

For the current estimate in Secs.~\ref{sec:s4} and \ref{sec:s5}, we seek
\[
 M=N^r\ge m^{2-2\sigma}
\]
sequences, so that $M^{-1/2}\le m^{-1+\sigma}$. At the same time, to apply Eq.~\eqref{eq:stored-bound}, we require
\[
 \sum_\ell s^{[\ell]}
 =\sum_{i=1}^r db_i s_i\le m
\]
for every sequence, with $s_i\ge1$ and $(2s_i+1)\theta\le c_0$ for all $i$.

We choose
\begin{equation}\label{eq:s4-params}
\begin{gathered}
r=\lceil8/\sigma\rceil,\qquad
q=m^{1/(r+8)},\\
N=\lfloor q^2\rfloor,\qquad
d=\lceil(\log m)^2\rceil,\\
s_i=\lceil q^{i+3+i/r}\rceil
\qquad(1\le i\le r).
\end{gathered}
\end{equation}
For each spin size $s_i$, the repetition count $db_i$ takes the $N$ values $0,d,\ldots,(N-1)d$. We average equally over all $N^r$ combinations.

The spacing $d$ ensures that any two distinct repetition counts differ by at least $d$.
The term $i/r$ in the exponent of $s_i$ gives, for $i>1$,
\[
\frac{s_{i-1}}{s_i}\le2q^{-1-1/r}.
\]
Both properties will be used in Sec.~\ref{sec:s4} to suppress the overlaps between distinct sequences.

We first verify that the number of sequences is sufficiently large.
Since $r$ is fixed and $8/(r+8)<\sigma$,
\[
\begin{aligned}
M^{-1/2}
&\sim q^{-r}\\
&=m^{-1+8/(r+8)}\\
&=o(m^{-1+\sigma}).
\end{aligned}
\]
Thus $M\ge m^{2-2\sigma}$ for sufficiently large $m$.

Next, the largest spin size satisfies
\[
s_r=\lceil q^{r+4}\rceil
=\lceil m/q^4\rceil
\le 2m/q^4.
\]
Since $N\le q^2$ and $d/q^2\to0$, we obtain
\begin{equation}\label{eq:s4-cost}
\begin{aligned}
\sum_{i=1}^r db_i s_i
&\le dN\sum_{i=1}^r s_i\\
&\le rdNs_r\\
&\le 2r\frac{dm}{q^2}
\le m
\end{aligned}
\end{equation}
for sufficiently large $m$. Moreover, $m\theta\le1$ gives
\[
(2s_i+1)\theta
\le\frac{2s_r+1}{m}
\le\frac{2}{q^4}+\frac3m
\to0
\]
uniformly in $i$.

Thus all the conditions for Eq.~\eqref{eq:stored-bound} are satisfied.
Combining this bound with Eq.~\eqref{eq:s1-full} and the inequality in Subsection B, we obtain
\[
\begin{aligned}
\lim_{L\to\infty}
\frac1{\sqrt L}
\Big\|\sum_{j=1}^L\hat m_j\Big\|
&=\|\hat m\|_0\\
&\le\|\hat m\|_{\sup}\\
&\le C_\sigma m^2.
 \end{aligned}
\]
This proves the first bound in Eq.~(13).

\section{Averaged spin current on one bond in Eq.~(13)}\label{sec:s4}

To prove the second bound in Eq.~(13), we first estimate the norm of the averaged spin current $\hat j'_j$ on a single bond.
Recall that each sequence $\beta$ in Eq.~(29) defines a composition $\Phi_\beta$ of the maps $\Phi_s$.
Averaging the resulting currents over the $M=N^r$ sequences chosen in Sec.~\ref{sec:s3} gives
\[
 \hat j'_j=\overline\Phi[\hat j_j]
 =\frac1M\sum_\beta\Phi_\beta[\hat j_j].
\]
The parameter $m$ bounds the sum of the auxiliary spin sizes in each sequence, counting repetitions.
We will show that
\begin{equation}\label{eq:s4-target}
 \lim_{L\to\infty}\norm{\hat j'_j}^2
 =\frac{\norm{\hat j_j}^2}{M}+o(M^{-1})
\end{equation}
as $m\to\infty$ with $m\theta\le1$.

In Subsection \hyperref[guide:s4-A]{A}, we reduce the proof to estimating the overlap between the currents $\Phi_\beta[\hat j_j]$ and $\Phi_{\beta'}[\hat j_j]$ for distinct sequences $\beta,\beta'$.
In Subsection \hyperref[guide:s4-B]{B}, we show how to simplify this overlap by canceling the repetitions common to both sequences.
In Subsection \hyperref[guide:s4-C]{C}, we use two estimates to bound the resulting overlaps and sum over all pairs to obtain Eq.~\eqref{eq:s4-target}.
We conclude that subsection with the bound on partial averages in Eq.~\eqref{eq:s4-group}, which we use in Secs.~\ref{sec:s5} and~\ref{sec:s9}.
In Subsection~\hyperref[guide:s4-D]{D}, we bound the error in approximating one of the two operators on a finite interval. In Subsection~\hyperref[guide:s4-E]{E}, we bound the norm of the projection of the other operator onto the same interval.
Subsection~\hyperref[guide:s4-F]{F} proves the row exchange relation used in Subsection~\hyperref[guide:s4-B]{B}.

\subsection{Reduction to pairwise overlaps}\label{guide:s4-A}

Expanding the squared norm using Eq.~(29) gives
\[
 \norm{\hat j'_j}^2
 =\frac{1}{M^2}\sum_{\beta,\beta'}
 \bigl(\Phi_{\beta'}[\hat j_j],\Phi_\beta[\hat j_j]\bigr).
\]
We thus need to evaluate the overlaps between the images of $\hat j_j$ under different sequences of maps.

Recall that in Eq.~(7) we trace over the auxiliary spin in the product of gates $\hat W=\hat L_L\cdots\hat L_1$ before conjugation. In the reduced map $R_s=R_{s,[1,L]}$ of Sec.~\ref{sec:s3}.A, we take the normalized partial trace after conjugation,
\[
\begin{aligned}
 \Phi_s[\hat O]
 &=(\operatorname{Tr}_{\rm A}\hat W)^\dagger
 \hat O(\operatorname{Tr}_{\rm A}\hat W),\\
 R_s[\hat O]
 &=\tr_{\rm A}
 (\hat W^\dagger\hat O\hat W).
\end{aligned}
\]
Each application of $R_s$ uses a fresh auxiliary spin of size $s$ at zero rapidity.
Let $R_\beta$ denote the composition in Eq.~(29) with each $\Phi_s$ replaced by $R_s$.
Although $\Phi_s$ and $R_s$ generally differ on a finite ring, Eq.~\eqref{eq:row-inner} gives
\[
\begin{aligned}
 &\lim_{L\to\infty}
 \bigl(\Phi_{\beta'}[\hat j_j],\Phi_\beta[\hat j_j]\bigr)\\
 &\quad=\lim_{L\to\infty}
 \bigl(R_{\beta'}[\hat j_j],R_\beta[\hat j_j]\bigr)
\end{aligned}
\]
for any fixed pair of sequences, with both ends of the rows taken far from bond $j$.

Let $\hat X_\beta=R_\beta[\hat j_j]$.
By Eq.~\eqref{eq:row-inner}, each sequence preserves the norm of the current in the thermodynamic limit,
\[
 \lim_{L\to\infty}\norm{\hat X_\beta}
 =\norm{\hat j_j}.
\]
To see how the overlaps between different images determine the suppression of the current, we separate the diagonal and off-diagonal terms in the expansion of the squared norm,
\[
\begin{aligned}
 \lim_{L\to\infty}\norm{\hat j'_j}^2
 &=\lim_{L\to\infty}
 \left\|\frac1M\sum_\beta\hat X_\beta\right\|^2\\
 &=\frac1{M^2}\sum_\beta
 \lim_{L\to\infty}\norm{\hat X_\beta}^2\\
 &\quad+\frac1{M^2}\sum_{\beta'\ne\beta}
 \lim_{L\to\infty}(\hat X_{\beta'},\hat X_\beta).
\end{aligned}
\]
Each of the $M$ diagonal terms gives the same squared norm, so their total contribution is
\[
 \frac{M}{M^2}\norm{\hat j_j}^2
 =\frac{\norm{\hat j_j}^2}{M}.
\]
This is precisely the leading term in Eq.~\eqref{eq:s4-target}.
If the images were mutually orthogonal, the off-diagonal terms would vanish and the norm of the average would be $\norm{\hat j_j}/\sqrt M$.

To prove Eq.~\eqref{eq:s4-target}, it therefore suffices to show that
\[
 \lim_{L\to\infty}
 \bigl|(\hat X_{\beta'},\hat X_\beta)\bigr|
 =o(M^{-1})
\]
uniformly over distinct pairs of sequences as $m\to\infty$.
Indeed, there are $M(M-1)$ off-diagonal terms, each weighted by $1/M^2$, so their total contribution is then $o(M^{-1})$.

\subsection{Cancellation of common maps}\label{guide:s4-B}

To simplify each off-diagonal overlap, we first cancel the maps that act last in both sequences. By Eq.~\eqref{eq:row-inner}, we can evaluate the limiting inner product with all auxiliary spins retained.
The common maps then act by the same unitary conjugation on both operators, leaving their inner product unchanged.

Consider first the case of a single spin size discussed in the End Matter.
For $k$ and $k+h$ applications of $R_s$, the $k$ common repetitions cancel,
\[
 \begin{aligned}
  &\lim_{L\to\infty}
  \bigl(R_s^k[\hat j_j],R_s^{k+h}[\hat j_j]\bigr)\\
  &\quad=\lim_{L\to\infty}
  \bigl(\hat j_j,R_s^h[\hat j_j]\bigr).
 \end{aligned}
\]
Since $\hat j_j$ acts only on sites $j$ and $j+1$, we only need to estimate the component of $R_s^h[\hat j_j]$ remaining on these two sites.

With several spin sizes, the common maps need not act last.
For example, consider two spin sizes $s_1<s_2$ and the two sequences
\[
  R_{s_1}^d\circ R_{s_2}^d,
  \qquad R_{s_2}^{2d}.
\]
The two sequences have $d$ applications of $R_{s_2}$ in common, but in the first sequence these precede the applications of $R_{s_1}$.
Since the reduced maps commute, as shown below, we can rearrange the first sequence so that $R_{s_2}^d$ acts last in both. Thus
\[
 \begin{aligned}
  &\lim_{L\to\infty}
  \bigl(R_{s_1}^d R_{s_2}^d[\hat j_j],
  R_{s_2}^{2d}[\hat j_j]\bigr)\\
  &\quad=\lim_{L\to\infty}
  \bigl(R_{s_2}^d R_{s_1}^d[\hat j_j],
  R_{s_2}^{2d}[\hat j_j]\bigr)\\
  &\quad=\lim_{L\to\infty}
  \bigl(R_{s_1}^d[\hat j_j],
  R_{s_2}^d[\hat j_j]\bigr),
 \end{aligned}
\]
where the second equality follows from Eq.~\eqref{eq:row-inner}.

To see why the reduced maps commute, consider two rows of gates $\hat W_S$ and $\hat W_s$ on a common interval $I$, with auxiliary spin sizes $S$ and $s$ chosen from those in Sec.~\ref{sec:s3}. As we show in Subsection F, there exists a unitary operator $\hat G$ acting only on the two auxiliary spins such that
\[
  \hat G\hat W_S\hat W_s
  =\hat W_s\hat W_S\hat G.
\]
Since each row uses a fresh auxiliary spin, we can take both partial traces after applying the two conjugations.
Writing $\tr_{12}$ for the normalized trace over both auxiliary spins, we obtain
\[
 \begin{aligned}
  &(R_{s,I}\circ R_{S,I})[\hat O]\\
  &\quad=\tr_{12}
  \bigl[(\hat W_S\hat W_s)^\dagger
  \hat O(\hat W_S\hat W_s)\bigr]\\
  &\quad=\tr_{12}
  \bigl[(\hat W_s\hat W_S)^\dagger
  \hat O(\hat W_s\hat W_S)\bigr]\\
  &\quad=(R_{S,I}\circ R_{s,I})[\hat O].
 \end{aligned}
\]
In the second equality, we used the fact that $\hat G$ commutes with the physical operator $\hat O$ and that the partial trace is invariant under unitary conjugation on the auxiliary spins.
Thus the reduced maps commute even on a finite interval.

We can now extend the comparison in the two-spin example to any two distinct sequences $\beta$ and $\beta'$. By commutativity, we can arrange for all common repetitions to act last in both sequences and cancel them in the limiting inner product by Eq.~\eqref{eq:row-inner}.

After this cancellation, each remaining spin size occurs in only one of the two sequences.
The largest of these is $s_i$ with
\[
  i=\max\{a:b_a\ne b_a'\}.
\]
Interchanging the sequences if necessary, take $b_i>b_i'$. Then
\[
  v=d(b_i-b_i')\ge d
\]
applications of $R_{s_i}$ remain in sequence $\beta$.

Let $V_{\beta'}$ and $V_\beta$ denote the remaining compositions of maps with spin sizes smaller than $s_i$. To separate the smaller spins from the largest one as in the two-spin example, we move $V_\beta$ to the first argument of the inner product by taking its adjoint. By cyclicity of the trace, the adjoint of a reduced map with respect to the normalized Hilbert--Schmidt inner product reverses the conjugation,
\[
  R_s^\dagger[\hat O]
  =\tr_{\rm A}
  \bigl(\hat W\hat O\hat W^\dagger\bigr).
\]
We thus obtain
\[
 \begin{aligned}
  &\lim_{L\to\infty}
  (\hat X_{\beta'},\hat X_\beta)\\
  &\quad=\lim_{L\to\infty}
  \bigl(V_{\beta'}[\hat j_j],
  V_\beta R_{s_i}^{v}[\hat j_j]\bigr)\\
  &\quad=\lim_{L\to\infty}
  \bigl(V_\beta^\dagger V_{\beta'}[\hat j_j],
  R_{s_i}^{v}[\hat j_j]\bigr).
 \end{aligned}
\]
We have thus reduced the problem to comparing two operators.
The first involves only auxiliary spins smaller than $s_i$, while the second is obtained by applying $R_{s_i}$ at least $d$ times.

\subsection{Suppression of the overlap}\label{guide:s4-C}

We now estimate the overlap between the two operators obtained in Subsection B,
\[
 \hat X=V_\beta^\dagger V_{\beta'}[\hat j_j],
 \qquad
 \hat Y=R_{s_i}^v[\hat j_j].
\]

For any interval $J$, let $\mathcal P_J$ denote the normalized partial trace over the sites outside $J$, with identity factors restored on these sites.
This is the orthogonal projection onto operators supported on $J$ in the Hilbert--Schmidt inner product.
We can therefore write
\[
\begin{aligned}
 (\hat X,\hat Y)
 &=((1-\mathcal P_J)\hat X,\hat Y)\\
 &\quad+(\hat X,\mathcal P_J\hat Y).
\end{aligned}
\]
Since both the reduced maps and their adjoints contract the norm, we have $\norm{\hat X},\norm{\hat Y}\le\norm{\hat j_j}$.
The Cauchy--Schwarz inequality then gives
\[
\begin{aligned}
 |(\hat X,\hat Y)|
 \le\norm{\hat j_j}\bigl(
 &\norm{(1-\mathcal P_J)\hat X}\\
 &+\norm{\mathcal P_J\hat Y}
 \bigr).
\end{aligned}
\]

We thus seek an interval $J$ large enough to contain almost all of $\hat X$, yet short enough that only a small component of $\hat Y$ remains on it.

The physical intuition comes from the isotropic point.
As shown in Sec.~\ref{sec:s3}.C, at zero rapidity the auxiliary magnetization has a spatial correlation length of order $s^2$.
By rotational symmetry, the same holds for all three components of the auxiliary spin.
This suggests that, for larger $s$, the spins in a wider interval rotate about a common axis within each row.
As discussed in the End Matter, averaging over a fresh axis at each step should then suppress the component of the current supported on that interval.

\textit{Local approximation of $\hat X$.}---We first choose $J$ so that
\[
 \norm{(1-\mathcal P_J)\hat X}=o(M^{-1}).
\]
For each fixed $m$, we take both ends of the rows sufficiently far from bond $j$ to accommodate the intervals constructed below.
We take the thermodynamic limit before sending $m\to\infty$.

To control how far an operator spreads, we use the following estimate proved in Subsection D.
Let $\hat Z$ be the result of applying a sequence of reduced maps and their adjoints to a local operator $\hat O$.
At each step $\ell$, let $n_\ell$ and $\lambda_\ell$ be the auxiliary dimension and rapidity, with
\[
 n_\ell\theta\le c_0,\qquad
 |\lambda_\ell|\le n_\ell/2
\]
for a sufficiently small absolute constant $c_0>0$.

Starting from the support of $\hat O$, extend the interval at each step by $p_\ell\ge0$ sites to the left for a reduced map and to the right for its adjoint.
For any interval $I$ containing the resulting interval,
\begin{equation}\label{eq:row-truncation}
 \norm{(1-\mathcal P_I)\hat Z}
 \le C\norm{\hat O}
 \sum_\ell\sqrt{n_\ell}\,e^{-cp_\ell/n_\ell^2}.
\end{equation}
The approximation constructed in Subsection D satisfies this error bound.
Orthogonal projection onto the operators supported on $I$ can only reduce the error.
Both $\hat Z$ and $\mathcal P_I\hat Z$ have Hilbert--Schmidt and operator norms at most those of $\hat O$.

We apply Eq.~\eqref{eq:row-truncation} to $\hat X$.
All rows have zero rapidity, and $(2s_r+1)\theta\to0$ by Eq.~\eqref{eq:s4-params}.
For each spin size $s_a<s_i$, the total number of applications of $R_{s_a}$ and its adjoint is
\[
 d|b_a-b_a'|\le dN.
\]
The decay length in the bound~\eqref{eq:row-truncation} is of order $s_a^2$.
To make the error at each step polynomially small in $m$, we therefore allocate
\[
 p_\ell=\lceil C_1s_a^2\log m\rceil
\]
additional sites to each such application.
The resulting interval is contained in
\[
 J=[j-D_i,j+1+D_i],
\]
where
\[
 D_i=dN\sum_{a=1}^{i-1}
 \lceil C_1s_a^2\log m\rceil .
\]

Since $n_\ell=2s_a+1\le3s_a$, we have
\[
 e^{-cp_\ell/n_\ell^2}\le m^{-c'C_1}.
\]
Moreover, Eq.~\eqref{eq:s4-cost} gives
\[
 \sum_\ell\sqrt{n_\ell}
 \le\sqrt3\,dN\sum_{a=1}^{i-1}s_a
 \le\sqrt3\,m.
\]
Thus, by Eq.~\eqref{eq:row-truncation},
\[
 \norm{(1-\mathcal P_J)\hat X}
 \le C m^{1-c'C_1}
 =o(M^{-1})
\]
for sufficiently large $C_1$, since $M\le m^2$.

\textit{Projection of $\hat Y$ onto a finite interval.}---We next estimate $\norm{\mathcal P_J\hat Y}$ for the same interval $J$.

A reduced map $R_s$ cannot extend the support of an operator to the right, since all gates to the right of its support cancel in the conjugation.
Thus $\hat Y$ acts trivially to the right of site $j+1$.
Taking
\[
 B=[j-D_i,j+1],
 \qquad w=2+D_i,
\]
we therefore have
\[
 \mathcal P_J\hat Y=\mathcal P_B\hat Y.
\]
For $i=1$, we have $D_1=0$, recovering the projection onto the original bond in the example with a single spin size.

We can evaluate $\mathcal P_B\hat Y$ by restricting each row to $B$.
To see this, let
\[
 F=[1,j-D_i-1]
\]
be the interval to the left of $B$, and consider any operator $\hat O$ supported on $[1,j+1]$.
The gates to the right of $B$ cancel.
Leaving identity factors implicit, we obtain
\[
\begin{aligned}
 &\mathcal P_B R_{s,[1,L]}[\hat O]\\
 &\quad=\tr_{\mathrm A,F}
 \bigl(
 \hat W_F^\dagger\hat W_B^\dagger
 \hat O\hat W_B\hat W_F
 \bigr)\\
 &\quad=\tr_{\mathrm A,F}
 \bigl(\hat W_B^\dagger\hat O\hat W_B\bigr)\\
 &\quad=\tr_{\rm A}
 \bigl[
 \hat W_B^\dagger
 (\tr_F\hat O)
 \hat W_B
 \bigr]\\
 &\quad=R_{s,B}[\mathcal P_B\hat O].
\end{aligned}
\]
The second equality follows from invariance of the joint trace over $\mathrm A$ and $F$ under conjugation by $\hat W_F$.
In the third equality, we used the fact that $\hat W_B$ acts trivially on $F$.

Since the right endpoint of the support cannot increase, the same identity applies at every step.
Denoting the zero-rapidity reduced map on $B$ by $C_{s,w}$, we thus obtain
\[
 \mathcal P_B\hat Y
 =C_{s_i,w}^{v}[\hat j_j].
\]

We now use the estimate proved in Subsection E for the current remaining on an interval of $w$ sites with bond $j$ at its right end.
For any fixed integer $p\ge1$,
\begin{equation}\label{eq:s4-short}
 \norm{C_{s,w}^h[\hat j_j]}^2
 \le C_p\left[
 w^{p-1}\rho_p^{2h}
 +\left(\frac{wh^2}{s^2}\right)^p
 \right],
\end{equation}
where $0<\rho_p<1$.
This bound holds uniformly for $w\ge2$ and $h\ge1$, provided $s$ is sufficiently large and $s\theta$ sufficiently small, depending on $p$.

Although the first term decreases exponentially with $h$, the second grows with $h$.
We therefore use contractivity to discard the last $v-d$ repetitions before applying Eq.~\eqref{eq:s4-short},
\[
\begin{aligned}
 \norm{\mathcal P_J\hat Y}
 &=\norm{C_{s_i,w}^{v}[\hat j_j]}\\
 &\le\norm{C_{s_i,w}^{d}[\hat j_j]}.
\end{aligned}
\]

\textit{Sum over pairs.}---We now show that the interval needed to approximate $\hat X$ is sufficiently short for
\[
 \norm{C_{s_i,w}^{d}[\hat j_j]}=o(M^{-1}).
\]
This is where the separation between successive spin sizes in Eq.~\eqref{eq:s4-params} enters.

For $i>1$, the geometric growth of the spin sizes gives
\[
 \begin{gathered}
 D_i\le C_\sigma dN s_{i-1}^2\log m,\\
 \frac{s_{i-1}}{s_i}\le 2q^{-1-1/r}.
 \end{gathered}
\]
Thus
\[
\begin{aligned}
 \frac{wd^2}{s_i^2}
 &\le\frac{2d^2}{s_i^2}
 +C_\sigma d^3N\log m
 \left(\frac{s_{i-1}}{s_i}\right)^2\\
 &\le C'_\sigma q^{-2/r}(\log m)^7.
\end{aligned}
\]
The extra factor $q^{-1/r}$ in the bound on $s_{i-1}/s_i$ is crucial here.
Without it, the factor $q^{-2}$ from the squared ratio would only compensate for the growth of $N$.

The same bound on $wd^2/s_i^2$ holds for $i=1$, where $w=2$.
This also gives $w\le m^2$ for sufficiently large $m$, since $s_i\le m$ and $d\ge1$.

Since $s_1\to\infty$ and $s_r\theta\to0$, we can apply Eq.~\eqref{eq:s4-short} with $s=s_i$ and $h=d$ for any fixed $p$ and sufficiently large $m$.
It suffices to show that both terms on its right-hand side vanish after multiplication by $M^2$.

For any fixed $p$, we have
\[
 M^2w^{p-1}\rho_p^{2d}\to0,
\]
since $M$ and $w$ grow at most polynomially in $m$, whereas $d\ge(\log m)^2$.

For the second term, using $M=N^r\le q^{2r}$, we obtain
\[
 M^2\left(\frac{wd^2}{s_i^2}\right)^p
 \le C_{\sigma,p}\,
 q^{4r-2p/r}(\log m)^{7p}.
\]
Since $r$ is fixed, we can choose a fixed integer $p$ large enough that $4r-2p/r<0$.
The right-hand side then tends to zero as $m\to\infty$.

We have thus shown that
\[
 \begin{gathered}
 \norm{(1-\mathcal P_J)\hat X}=o(M^{-1}),\\
 \norm{\mathcal P_J\hat Y}=o(M^{-1}).
 \end{gathered}
\]
Returning to the overlap bound at the beginning of this subsection gives
\[
 \lim_{L\to\infty}
 \bigl|(\hat X_{\beta'},\hat X_\beta)\bigr|
 =o(M^{-1})
\]
uniformly over all distinct pairs of sequences.
Summing over these pairs with weight $1/M^2$ and adding the diagonal contribution calculated in Subsection A gives
\[
 \lim_{L\to\infty}\norm{\hat j'_j}^2
 =\frac{\norm{\hat j_j}^2}{M}
 +o(M^{-1}),
\]
which proves Eq.~\eqref{eq:s4-target}.

\textit{Partial averages.}---For use in Secs.~\ref{sec:s5} and~\ref{sec:s9}, we extend the result to averages over a subset of the spin sizes and to all three bond operators
\[
 \hat I_j^\alpha=-\ii[\hat h_j,\hat S_j^\alpha],
 \qquad \alpha=x,y,z,
\]
with $\hat I_j^z=\hat j_j$.
As shown in Subsection E, Eq.~\eqref{eq:s4-short} holds for each $\hat I_j^\alpha$.

Since the repetition counts in Eq.~(29) are chosen independently for each spin size, the average of the reduced maps factors as
\[
 \begin{gathered}
 \frac1M\sum_\beta R_\beta
 =\mathcal A_1\circ\cdots\circ\mathcal A_r,\\
 \mathcal A_i=\frac1N\sum_{b=0}^{N-1}R_{s_i}^{db}.
 \end{gathered}
\]
For $1\le k\le l\le r$, consider the average $\mathcal A_k\circ\cdots\circ\mathcal A_l$.
The preceding bound on distinct pairs applies unchanged by setting the repetition counts outside this range to zero.
The fraction of identical pairs is now $N^{-(l-k+1)}$, and by Eq.~\eqref{eq:row-inner} the overlap for each such pair tends to $\norm{\hat I_j^\alpha}^2$ in the thermodynamic limit.
Thus
\[
\begin{aligned}
 &\lim_{L\to\infty}
 \norm{\mathcal A_k\cdots\mathcal A_l[\hat I_j^\alpha]}^2\\
 &\quad=\frac{\norm{\hat I_j^\alpha}^2}{N^{l-k+1}}
 +o(M^{-1}).
\end{aligned}
\]
As $m\to\infty$, the error is $o(N^{-(l-k+1)})$ since $N^{l-k+1}\le M$.
For sufficiently large $m$, its absolute value is therefore at most $N^{-(l-k+1)}$.
Taking the square root and using $N=\lfloor q^2\rfloor$ with fixed $r$ gives a bound of $C_\sigma q^{-(l-k+1)}$ on the limiting norm.
Returning to finite rows at fixed $m$, we obtain
\begin{equation}\label{eq:s4-group}
 \norm{\mathcal A_k\cdots\mathcal A_l[\hat I_j^\alpha]}
 \le C_\sigma q^{-(l-k+1)}+o(1),
\end{equation}
where $o(1)$ vanishes as both ends of the rows recede from bond $j$ at fixed auxiliary parameters.

\subsection{Local approximation of transformed operators}\label{guide:s4-D}

To prove Eq.~\eqref{eq:row-truncation}, we need to know how many sites a row must traverse before we can trace out its auxiliary spin with a prescribed error.
The decay rate in Sec.~\ref{sec:s2} was obtained at fixed auxiliary dimension $n=2S+1$.
Here we show that the decay length is at most of order $n^2$ for sufficiently small $n\theta$ and $|\lambda|\le n/2$.

Recall the effect of adding a fresh site to a row,
\[
 K\hat Y=\hat L^\dagger(\hat Y\otimes\id)\hat L .
\]
After $p$ such steps let $\hat r_p(\hat Y)$ denote the part of $K_p(\hat Y)$ traceless on the auxiliary spin, as in Sec.~\ref{sec:s2}.
Only this part can be changed by subsequent gates.
Its norm need not decrease at every step.
Indeed, for $n>2$ the map $\hat Y\mapsto\tr_{\rm A}(K\hat Y)$ from traceless auxiliary operators to traceless single-site operators has a nontrivial kernel, since $n^2-1>3$.
For an input in this kernel the entire norm remains in $\hat r_1(\hat Y)$.

We therefore resolve the auxiliary operator into components that transform as irreducible tensors under spin rotations.
We use the ordinary spin-$S$ generators $\bB$, with $\hat B_z=\hat S_{\rm A}^z$, even away from isotropy.
Rotations act by conjugation, so their generators on operators are $\adc\hat B_i:\hat Y\mapsto[\hat B_i,\hat Y]$.
The corresponding Casimir is
\[
 \cC\hat Y=\sum_{i=x,y,z}[\hat B_i,[\hat B_i,\hat Y]] .
\]
For $l=0,\ldots,n-1$, the operator $(\hat B_x+\ii\hat B_y)^l$ is a highest weight vector of weight $l$.
It generates a multiplet of dimension $2l+1$ with Casimir eigenvalue $d_l=l(l+1)$.
Since $\sum_l(2l+1)=n^2$, each rank occurs once.
Let $\mathsf P_l$ project onto rank $l$.
The rank-zero space is spanned by the auxiliary identity.

A single step can transfer weight between ranks even when the residual norm is unchanged.
We give higher ranks greater weight.
As we show below, weighting by $d_l$ gives a decrease of only order $n^{-4}$ at isotropy for a normalized input of fixed rank $l\ge1$.
Taking the square root gives an additional negative term in the estimate for the change in weight.
It counts transitions to both higher and lower ranks and gives the required decrease of order $n^{-2}$ at low ranks.
We thus use $\cD=\sqrt{\cC}$ and estimate
\[
 (\hat Y,\cD\hat Y)=\sum_l\sqrt{d_l}\,\norm{\mathsf P_l\hat Y}^2 .
\]
For $n\theta\le c_0$ and $|\lambda|\le n/2$, with $c_0$ sufficiently small, we claim that
\begin{equation}\label{eq:s3-absorb}
 K^\dagger\cD K\le(1-c_1/n^2)\cD
\end{equation}
with an absolute constant $c_1>0$.
Here the adjoint uses the normalized Hilbert--Schmidt inner product.
On the output, $\cD$ still acts only on the auxiliary spin.
All bounds extend to inputs with additional factors on which the gate acts trivially, by expansion in an orthonormal operator basis on those factors.

Since $\cD$ vanishes at rank zero and $\sqrt2\le\cD\le n$ on the other ranks, iteration gives
\begin{equation}\label{eq:s3-tail}
 \begin{aligned}
 \norm{\hat r_p(\hat Y)}^2
 &\le C e^{-cp/n^2}(\hat Y,\cD\hat Y)\\
 &\le C n e^{-cp/n^2}\norm{\hat Y}^2 .
 \end{aligned}
\end{equation}
Indeed, $\sqrt2\,\norm{\hat r_p(\hat Y)}^2\le(K_p(\hat Y),\cD K_p(\hat Y))$.
Both bounds also hold for the reverse conjugation, since $\hat L(u)^\dagger=\hat L(-u)$ and the range of $\lambda$ is symmetric.
We will use the first bound for this conjugation in Sec.~\ref{sec:s5}.

\textit{Decay of the auxiliary component.}---We now prove Eq.~\eqref{eq:s3-absorb}.
Since the Casimir $\cC$ is a sum of double commutators, its change under $K$ is easier to evaluate than that of its square root $\cD$.
To relate the two changes, we take the anticommutator of $F=K^\dagger\cD K-\cD$ with $\cD$.
Writing $[\cD,K]=(\cD\otimes\id)K-K\cD$ and using $K^\dagger K=\id$, we obtain
\begin{equation}\label{eq:s3-anti}
 \begin{aligned}
 \{\cD,F\}
 &=K^\dagger\cC K-\cC\\
 &\quad-[\cD,K]^\dagger[\cD,K].
 \end{aligned}
\end{equation}
We will show that
\[
 \{\cD,F\}\le-\frac{c}{n^2}\cC
 =\left\{\cD,-\frac{c}{2n^2}\cD\right\}.
\]
To see why this suffices, note that $F$ and $\cD$ are self-adjoint and both annihilate the auxiliary identity.
We can therefore restrict ourselves to the traceless subspace.
On this subspace, $\cD$ is strictly positive, and the map $X\mapsto\{\cD,X\}$ has the order-preserving inverse
\[
 X\mapsto\int_0^\infty e^{-v\cD}Xe^{-v\cD}\,\dd v.
\]
Applying this inverse to both sides of the inequality would give
\[
 K^\dagger\cD K-\cD
 =F\le-\frac{c}{2n^2}\cD,
\]
which is Eq.~\eqref{eq:s3-absorb} with $c_1=c/2$.

\textit{Isotropic gate.}---For a given rotation, let $\mathcal R_{\rm A}$ and $\mathcal R_{\rm tot}$ denote conjugation by the rotation of the auxiliary spin alone and of both spins together, respectively.
The identity inserted on the new site is invariant under its rotation, and the isotropic gate commutes with the simultaneous rotation of both spins.
Thus
\[
 K_{\rm iso}\mathcal R_{\rm A}=\mathcal R_{\rm tot}K_{\rm iso}.
\]
Since $\cD$ is rotation invariant, the same relation holds for $A=\cD K_{\rm iso}$ and $A=[\cD,K_{\rm iso}]$.
For either map,
\[
 \mathcal R_{\rm A}^\dagger A^\dagger A\mathcal R_{\rm A}
 =A^\dagger\mathcal R_{\rm tot}^\dagger\mathcal R_{\rm tot}A
 =A^\dagger A .
\]
Thus each term on the right of Eq.~\eqref{eq:s3-anti} commutes with auxiliary rotations.
Since each rank occurs once, Schur's lemma implies that each term is a scalar multiple of the identity on each rank.
It suffices to evaluate its quadratic form on one normalized auxiliary operator $\hat Y$ of each rank $l$.

We first compute how much of $K_{\rm iso}\hat Y$ leaves rank $l$.
With $W=n^2/4+\lambda^2$ and $\hat\sigma^i=2\hat S^i$ on the new site, the isotropic limit in the End Matter gives
\[
 \hat L_{\rm iso}
 =\frac{\tfrac12-\ii\lambda+\sum_i\hat B_i\hat\sigma^i}{\sqrt W}.
\]
Write $K_{\rm iso}\hat Y=\hat Y_0+\sum_i\hat Y_i\hat\sigma^i$.
Expanding $\cC\hat Y=d_l\hat Y$ gives
$\sum_i\hat B_i\hat Y\hat B_i=[S(S+1)-d_l/2]\hat Y$.
Using the Pauli multiplication rule, we find
\begin{align*}
 \hat Y_0&=\left(1-\frac{d_l}{2W}\right)\hat Y,\\
 W\hat Y_i&=\ii\lambda[\hat Y,\hat B_i]+\tfrac12\{\hat B_i,\hat Y\}\\
 &\quad+\ii\sum_{a,b}\epsilon_{abi}\hat B_a\hat Y\hat B_b .
\end{align*}

In $\hat Y_i$ only the commutator retains rank $l$.
To see this, transpose in the $\hat B_z$ basis and define
\[
 \mathcal T\hat Y=e^{-\ii\pi\hat B_y}\hat Y^{\mathsf T}e^{\ii\pi\hat B_y}.
\]
This map reverses products and sends each $\hat B_i$ to $-\hat B_i$.
It therefore commutes with $\adc\hat B_i$ and acts on the whole rank-$l$ multiplet with the sign $(-1)^l$ of its highest weight vector.
The other two terms in $W\hat Y_i$ have sign $(-1)^{l+1}$ under $\mathcal T$ (interchange $a,b$ in the last term).
Each of these two expressions transforms with one vector index $i$, so coupling rank $l$ to spin one allows only ranks $l,l\pm1$ within the available range.
The sign excludes $l$.

The Pauli basis is orthonormal and $K_{\rm iso}$ is isometric.
Subtracting the weights of $\hat Y_0$ and the commutators, using $\sum_i\norm{[\hat B_i,\hat Y]}^2=d_l$, leaves
\begin{align*}
  &\sum_{l'\ne l}\norm{\mathsf P_{l'}K_{\rm iso}\hat Y}^2\\
 &\quad=1-\left(1-\frac{d_l}{2W}\right)^2
   -\frac{\lambda^2d_l}{W^2}\\
 &\quad=\frac{d_l(n^2-d_l)}{4W^2}.
\end{align*}
In $[\cD,K_{\rm iso}]\hat Y$, each output of rank $l'$ is multiplied by $\sqrt{d_{l'}}-\sqrt{d_l}$.
The magnitude of this difference is at least one for $l'\ne l$, so the last expression is a lower bound on $\norm{[\cD,K_{\rm iso}]\hat Y}^2$.

We next evaluate the change in the auxiliary Casimir.
Put $\hat P_i=[\hat B_i,K_{\rm iso}\hat Y]$ and $\hat Q_i=[\hat S^i,K_{\rm iso}\hat Y]$.
Differentiating the rotation covariance relation gives
\[
 \hat P_i+\hat Q_i=K_{\rm iso}[\hat B_i,\hat Y],
 \qquad \sum_i\norm{\hat P_i+\hat Q_i}^2=d_l.
\]
To evaluate the cross term, undo the gate conjugation and trace over the new site.
The Pauli expansion above gives
\begin{align*}
 \tr_{\rm site}(\hat L_{\rm iso}\hat S^i\hat L_{\rm iso}^\dagger)
 &=\frac{\hat B_i+\ii\sum_{a,b}\epsilon_{aib}\hat B_a\hat B_b}{2W}\\
 &=\frac{\hat B_i}{W},
\end{align*}
where the second equality uses the spin commutators.
It follows that
\[
 \sum_i(\hat P_i+\hat Q_i,\hat Q_i)
 =\frac1W\sum_i\norm{[\hat B_i,\hat Y]}^2=\frac{d_l}{W}.
\]
The single-site Casimir is zero on the identity and two on the Pauli matrices.
Hence $\sum_i\norm{\hat Q_i}^2=2(1-\norm{\hat Y_0}^2)$, and
\begin{align*}
 \norm{\cD K_{\rm iso}\hat Y}^2-d_l
 &=\sum_i\norm{\hat P_i}^2-d_l\\
 &=2(1-\norm{\hat Y_0}^2)-2d_l/W\\
 &=-d_l^2/(2W^2).
\end{align*}
Combining the two estimates, the right-hand side of Eq.~\eqref{eq:s3-anti} on this input is at most
\[
 -\frac{d_l^2}{2W^2}-\frac{d_l(n^2-d_l)}{4W^2}
 \le -\frac{d_l}{n^2},
\]
since $W\le n^2/2$.
The commutator supplies the missing decrease at low ranks.
Summing over the orthogonal rank spaces gives the bound $-\cC/n^2$ at isotropy.

\textit{Stability near isotropy.}---Set $\delta_n=(n\theta)^2$ and compare the two gates at the same $n,\lambda$.
A bound of order $\delta_n$ on the gate difference alone would lose the factor $n^{-2}$.
We show that for any $\hat Y$ the changes in
\[
 \norm{\cD K\hat Y}^2-\norm{\cD\hat Y}^2
 \quad\text{and}\quad
 \norm{[\cD,K]\hat Y}^2
\]
are each at most $C\delta_n\norm{\cD\hat Y}^2/n^2$ in absolute value.

We expand the gate given in the End Matter in products of the normalized spins $\hat J_i=2\hat B_i/n$, which have operator norm at most one.
For a word $w$ of length $|w|$ in $x,y,z$, let $\hat J_w$ denote the ordered product of its spin matrices.
For a chosen expansion $\hat A=\sum_w\hat J_w\otimes\hat a_w$ with single-site coefficients, write
\[
 \mathcal W(\hat A)=\sum_w2^{|w|}\nl{\hat a_w}.
\]
Concatenation gives $\mathcal W(\hat A\hat B)\le \mathcal W(\hat A)\mathcal W(\hat B)$ for the product expansion.
The exponential weight bounds any fixed power of the length in the unweighted sum.
We will use expansions with
\[
 \mathcal W(\hat L)\le C,\qquad
 \mathcal W(\hat L-\hat L_{\rm iso})\le C\delta_n.
\]

Indeed, put $x=n\theta/2$, $y=2\lambda/n$, $\phi(z)=f(z)/z$ with $\phi(0)=1$, and $\hat P=\hat J_z+\id/n$.
In the physical spin basis the gate entry that raises the auxiliary spin is
\[
 \frac{x}{\rho}(\hat J_x+\ii\hat J_y)
 \sqrt{\phi(x(1+\hat P))\phi(x(1-\hat P))}.
\]
This follows by acting on $\ket{r-1}$, where the arguments of $\phi$ are $r\theta$ and $(n-r)\theta$.
The lowering entry is its adjoint.
Since $\mathcal W(\hat P)\le3$, the Taylor series of both factors under the root differ from one by $O(x^2)$ in the weighted sum.
The binomial series for the square root thus converges for small $x$.
The diagonal entries are $f(x(1/n\pm\hat J_z-\ii y))/\rho$.
Using $x/\rho=(1+y^2)^{-1/2}+O(x^2)$ uniformly for $|y|\le1$ gives the stated bounds for all entries.
The same estimates apply to adjoints by reversing words.

First consider the Casimir change.
Set $\hat T_i=\hat L[\hat B_i,\hat L^\dagger]$ and $\hat t_i=\tr_{\rm site}\hat T_i$.
Undoing the conjugation gives
\[
 \hat L[\hat B_i,K\hat Y]\hat L^\dagger
 =[\hat B_i,\hat Y]+[\hat T_i,\hat Y],
\]
where $\hat Y$ acts trivially on the new site.
Thus
\begin{align*}
 &\norm{\cD K\hat Y}^2-\norm{\cD\hat Y}^2\\
 &=\sum_i\bigl[2\operatorname{Re}([\hat B_i,\hat Y],[\hat t_i,\hat Y])
           +\norm{[\hat T_i,\hat Y]}^2\bigr].
\end{align*}
The term linear in $\hat T_i$ gains an extra factor $1/n$ from the site trace.
To see this, expand $\hat L=\sum_{\mu=0}^3\hat L_\mu\hat\sigma^\mu$, with $\hat\sigma^0=\id$ and $1,2,3$ denoting $x,y,z$.
Each coefficient is Hermitian up to a phase.
The transverse coefficients are Hermitian, and $\hat L_0,\hat L_z$ are scalar multiples of $f'(\theta\hat B_z),f(\theta\hat B_z)$, respectively.
Commuting $\hat B_i$ with $\sum_\mu\hat L_\mu\hat L_\mu^\dagger=\id$ and using $[\hat B_i,\hat L_\mu]\hat L_\mu^\dagger=[\hat B_i,\hat L_\mu^\dagger]\hat L_\mu$ gives
\begin{align*}
 \hat t_i
 &=\sum_\mu\hat L_\mu[\hat B_i,\hat L_\mu^\dagger]\\
 &=\frac12\sum_\mu[\hat L_\mu,[\hat B_i,\hat L_\mu^\dagger]] .
\end{align*}

Commuting $\hat B_i$ through a word gives at most one term per letter.
Commuting two words gives at most one term per pair of letters, each with a factor $2/n$ from $[\hat J_i,\hat J_j]=(2\ii/n)\sum_k\epsilon_{ijk}\hat J_k$.
For the final commutator with the input we use
\[
 \norm{[\hat J_w,\hat Y]}
 \le \frac{2|w|}{n}\norm{\cD\hat Y},
\]
by the product rule and $\sum_i\norm{[\hat B_i,\hat Y]}^2=\norm{\cD\hat Y}^2$.
For example, if $|w|=a$ and $|v|=b$, then $[\hat B_i,\hat J_v]$ contains at most $b$ terms of length $b$.
Commuting $\hat J_w$ with these terms produces at most $ab^2$ terms in all, each with a factor $2/n$ and length at most $a+b$.
Applying the preceding bound to each term gives
\[
 \norm{[[\hat J_w,[\hat B_i,\hat J_v]],\hat Y]}
 \le \frac{4ab^2(a+b)}{n^2}\norm{\cD\hat Y}.
\]
Summing the resulting polynomials in the lengths against the absolute coefficients yields
\[
 \norm{[\hat T_i,\hat Y]}+n\norm{[\hat t_i,\hat Y]}
 \le\frac Cn\norm{\cD\hat Y}.
\]
For the differences from isotropy the bound gains a factor $\delta_n$, since telescoping each product difference replaces one gate factor at a time by its difference from the isotropic limit.
Inserting these bounds in the expanded square proves the claimed stability of the Casimir change.

To bound the change in $\norm{[\cD,K]\hat Y}^2$, write
$K\hat Y-\hat Y\otimes\id=\hat L^\dagger[\hat Y\otimes\id,\hat L]$.
The identity embedding commutes with $\cD$.
For words $w,w'$ of total length $k$, the map multiplying $\hat a_w^\dagger\hat a_{w'}$ in this expansion is
\[
 A\hat Y=\hat J_w^\dagger[\hat Y,\hat J_{w'}],
 \qquad
 \norm{A\hat Y}\le\frac{2k}{n}\norm{\cD\hat Y}.
\]
Left or right multiplication by a spin component changes rank by at most one by the spin-one coupling rule.
Hence $\mathsf P_{l+r}A\mathsf P_l$ vanishes for $|r|>k$.
At fixed $r$ the output ranks are orthogonal, so
\begin{align*}
 \Big\|\sum_l\mathsf P_{l+r}A\mathsf P_l\hat Y\Big\|^2
 &\le\frac{4k^2}{n^2}\sum_l\norm{\cD\mathsf P_l\hat Y}^2\\
 &=\frac{4k^2}{n^2}\norm{\cD\hat Y}^2 .
\end{align*}
Commuting with $\cD$ multiplies each block by $\sqrt{d_{l+r}}-\sqrt{d_l}$, of magnitude at most $2|r|$.
Summation over $|r|\le k$ thus costs at most a cubic polynomial in $k$ including the factor from the word bound.
Summing over the two words gives
\begin{align*}
 \norm{[\cD,K]\hat Y}&\le C\norm{\cD\hat Y}/n,\\
 \norm{[\cD,K-K_{\rm iso}]\hat Y}
 &\le C\delta_n\norm{\cD\hat Y}/n .
\end{align*}
The squared norm therefore changes by at most $C'\delta_n\norm{\cD\hat Y}^2/n^2$.
Combining the two perturbation bounds with the isotropic estimate in Eq.~\eqref{eq:s3-anti} and taking $c_0$ small enough gives
$\{\cD,F\}\le-\cC/(2n^2)$.
This proves Eq.~\eqref{eq:s3-absorb}.

\textit{Truncating the rows.}---We now use Eq.~\eqref{eq:s3-tail} to prove Eq.~\eqref{eq:row-truncation}.
For a reduced map acting on a physical operator supported on $[b,e]$, the gates to the right of $e$ cancel.
After conjugating by the gates on $[b,e]$, apply $p$ more gates to the left and project onto the component proportional to the auxiliary identity.
The remaining gates leave this component unchanged.
The discarded component has norm at most $C\sqrt n\,e^{-cp/n^2}$ times the input norm by Eq.~\eqref{eq:s3-tail}.
The same construction for the adjoint extends the interval to the right, using reverse conjugation.

Starting with $\hat O$ in Subsection C, apply this construction at each step $\ell$ to the previous local approximation, with $p=p_\ell$.
The local operations and the full maps contract both the Hilbert--Schmidt and operator norms.
Thus each previous error propagates without amplification, and the new error is bounded by $C\sqrt{n_\ell}\,e^{-cp_\ell/n_\ell^2}\norm{\hat O}$.
The resulting approximation is supported within the interval $I$ of Eq.~\eqref{eq:row-truncation}.
Its distance from the full output $\hat Z$ is at most the sum of these errors.
The orthogonal projection $\PP_I\hat Z$ minimizes this distance among operators supported on $I$, proving Eq.~\eqref{eq:row-truncation}.

For Eq.~\eqref{eq:s3-uniform} in Sec.~\ref{sec:s10}, the first input may also act on the first auxiliary spin.
As in Sec.~\ref{sec:s3}.A, conjugate such an insertion on $[b,e]$ by the prefix of the row ending at $b-1$.
Equation~\eqref{eq:s3-tail} applies directly to the insertion after $p_1$ fresh sites.
Projecting onto the auxiliary identity at this stage gives a local approximation, as before.
The same error bound holds whether we retain the auxiliary spin or take its normalized trace, since this trace is contractive.
If retained, the auxiliary spin is left untouched by all later rows and by the projection on the physical sites.

\subsection{Current remaining on a finite interval}\label{guide:s4-E}

We prove Eq.~\eqref{eq:s4-short} with $\hat j_j$ replaced by $\hat I=\hat I_j^\alpha$ for each $\alpha=x,y,z$.
The bond $(j,j+1)$ is at the right end of the interval, and each application of $C_{s,w}$ uses a fresh spin $s$ at zero rapidity.
We first show that repeated applications suppress the current on intervals of fixed width.
To allow $w$ to grow, we then estimate how the squared norm changes when we add sites on the left.

\textit{Fixed widths.}---Fix the integer $p\ge1$ in Eq.~\eqref{eq:s4-short} and consider $2\le w\le p+1$.
As $s\to\infty$ and $s\theta\to0$, $C_{s,w}$ tends to the average of conjugations by
$(\boldsymbol e\cdot\hat{\boldsymbol\sigma})^{\otimes w}$, where $\boldsymbol e$ is uniform on the unit sphere.
The same axis occurs at all $w$ sites because the row uses the same auxiliary spin throughout.

To verify this limit, the gate expansion in Subsection D bounds the operator norm of the difference from the isotropic gate by $C(s\theta)^2$.
At fixed $w$ it therefore suffices to consider isotropy.
Put $\kappa=s+1/2$.
The scalar part of the isotropic gate is $1/(2\kappa)$, and the other terms contain $\hat B_i/\kappa$.
In the normalized trace of a fixed product of $\hat B_z/\kappa$ and $\hat B_\pm/\kappa$, with $\hat B_\pm=\hat B_x\pm\ii\hat B_y$, the raising and lowering counts must agree, just as in the azimuthal average.
At height $z$ (an eigenvalue of $\hat B_z/\kappa$), their amplitudes are
$\sqrt{1-(z\pm1/(2\kappa))^2}$.
The shifts of $z$ along the product are $O(w/s)$, and the fraction of endpoints affected is also $O(w/s)$.
The remaining trace is a Riemann sum converging to the integral with measure $\dd z/2$ on $[-1,1]$.
This proves convergence of every matrix element of the reduced map, hence convergence in norm at fixed width.

Under a half turn about a coordinate axis perpendicular to $\alpha$, $\hat h_j$ is invariant and $\hat S_j^\alpha$ changes sign.
Thus $\hat I$ is odd under this rotation.
At zero rapidity the gate is invariant under simultaneous half turns of the two spins about the $z$ and $x$ axes, by magnetization conservation and spin reversal, and hence also about $y$.
The reduced map therefore preserves the entire odd subspace, even away from isotropy.

On this subspace the limiting average strictly decreases the norm of every nonzero input.
Indeed, equality for a unit input would require all its conjugates to coincide, by strict convexity and continuity in the axis.
Their common value would be minus the input by oddness.
But composing the conjugations about $x$ and $y$ gives the conjugation about $z$, contradicting this common sign.
By compactness of the unit spheres for these finitely many widths and norm convergence, the norm of the restriction of $C_{s,w}$ is at most $\rho_p<1$ for sufficiently large $s$ and sufficiently small $s\theta$, uniformly in the three choices of $\alpha$.
Since $\norm{\hat I}$ is bounded, this gives
\[
 \norm{C_{s,w}^h[\hat I]}^2\le C\rho_p^{2h}
 \qquad (2\le w\le p+1).
\]

\textit{Differences in the width.}---Let $x=w-2$ be the number of sites to the left of the bond and put
\[
 a_x=\norm{C_{s,x+2}^h[\hat I]}^2,\qquad
 \nabla a_x=a_{x+1}-a_x .
\]
We keep $s,\theta,h$ fixed as $x$ varies.
The discrete Taylor formula expresses $a_x$ in terms of the first $p$ values just bounded and a remainder involving $\nabla^p a_x$.
We show that each difference supplies a factor $(h/s)^2$ uniformly in $x$.

Number the rows in the order $h,h-1,\ldots,1$ in which their reduced maps act on $\hat I$.
Keep all $h$ auxiliary spins until the final trace over their joint space $\HH_h$.
Write $\hat X_x$ for the conjugate of $\hat I$ before this trace, so $\tr_{\HH_h}\hat X_x=C_{s,x+2}^h[\hat I]$.
When one site is added on the left, each row acquires a gate at its rightmost position in the ordered product of gates.
Each such gate commutes with all gates of the other rows on the old sites.
We can thus collect the new gates into a single product, leaving the identity on the new site implicit,
\[
 \hat X_{x+1}=\hat V^\dagger\hat X_x\hat V,
 \qquad \hat V=\hat L_h\cdots\hat L_1,
\]
where $\hat L_i$ acts on the new site and auxiliary spin $i$.

To track the auxiliary operators generated by successive differences, we allow insertions $\hat Y,\hat Z$ on $\HH_h$ and define
\begin{align*}
 F_x(\hat Y)&=\tr_{\HH_h}(\hat Y\hat X_x),\\
 a_x(\hat Y,\hat Z)&=(F_x(\hat Y),F_x(\hat Z)),\\
 N_b\hat Y&=\tr_{\rm site}
 \bigl(\hat V(\hat Y\otimes\hat\sigma^b)\hat V^\dagger\bigr)
 \quad (0\le b\le3).
\end{align*}
Here $a_x=a_x(\id,\id)$, and $|a_x(\hat Y,\hat Z)|\le C\nl{\hat Y}\nl{\hat Z}$ since $\norm{\hat X_x}=\norm{\hat I}$.
Taking the joint trace over the new site and the auxiliaries and cycling $\hat V$ shows that the coefficient of $\hat\sigma^b$ in $F_{x+1}(\hat Y)$ is $F_x(N_b\hat Y)$.
Orthogonality of the Pauli basis therefore gives
\[
 a_{x+1}(\hat Y,\hat Z)=\sum_{b=0}^3 a_x(N_b\hat Y,N_b\hat Z).
\]
Since $N_0\id=\id$, the first difference of the original squared norm is
\[
 \nabla a_x=\sum_{b=1}^3\norm{F_x(N_b\id)}^2 .
\]
This is the total squared norm of the components acting nontrivially on the added site.
The next difference acts on $a_x(N_b\id,N_b\id)$, so we need the difference formula for general insertions.
Putting $D_0=N_0-1$ and subtracting $a_x(\hat Y,\hat Z)$ from the recursion gives
\begin{equation}\label{eq:s4-diff}
 \begin{aligned}
 \nabla a_x(\hat Y,\hat Z)
 &=a_x(D_0\hat Y,N_0\hat Z)\\
 &\quad+a_x(\hat Y,D_0\hat Z)\\
 &\quad+\sum_{b=1}^3a_x(N_b\hat Y,N_b\hat Z).
 \end{aligned}
\end{equation}
Each term contains either one $D_0$ or two maps $N_b$ with $b\ne0$.
We will obtain a factor $(h/s)^2$ from $D_0$ and a factor $h/s$ from each of the latter maps.

\textit{Commutators with the gates.}---We use the expansion in ordinary spins from Subsection D to keep these factors through repeated differences.
For an operator $\hat Y$ on the auxiliaries, possibly including the new site, let $M_k(\hat Y)$ be the maximum operator norm of its iterated commutators of orders zero through $k$ with the unscaled auxiliary spins.
Each commutator uses one component $\hat B_a$ on one specified auxiliary spin, with independent choices at each order.
In particular $M_0(\hat Y)=\nl{\hat Y}$.
The product rule gives $M_k(\hat X\hat Y)\le C_k M_k(\hat X)M_k(\hat Y)$.

For a physical matrix entry $\hat g$ of a single gate we have
\[
 M_k([\hat g,\hat Y])\le \frac{C_k}{s}M_{k+1}(\hat Y).
\]
Indeed, in the expansion of $\hat g$ each letter is $\hat B_a/\kappa$.
Commuting a word with $\hat Y$ replaces one letter by $[\hat B_a,\hat Y]/\kappa$.
The next $k$ commutators distribute over the factors, turning each remaining letter into a bounded linear combination of normalized spins.
The number of terms grows at most as a fixed polynomial in the length, absorbed by the exponential weight in Subsection D.

We also need uniform bounds for products containing many gates.
For any contiguous product $\hat L_j\cdots\hat L_i$ or its adjoint, $M_k$ is bounded by $C_k$ independently of $h$.
Each specified auxiliary spin commutes with every gate except the one on that spin.
Thus the commutators act on at most $k$ gates, each bounded at every fixed order by the same expansion, while the intervening products remain unitary.

Let $E$ denote the normalized trace over the new site, $E^\dagger$ insertion of its identity, and $\Delta_i\hat X=\hat L_i\hat X\hat L_i-\hat X$.
At zero rapidity $\hat L_i^\dagger=\hat L_i$ and $\hat L_i^2=\id$.
Writing $a,b$ for physical matrix indices, we have
\begin{align*}
 \Delta_i E^\dagger\hat Y
 &=[\hat L_i,E^\dagger\hat Y]\hat L_i,\\
 E\Delta_i\hat X
 &=\frac12\sum_{a,b}[(\hat L_i)_{ab},(\hat X\hat L_i)_{ba}],\\
 E\Delta_i E^\dagger\hat Y
 &=-\frac14\sum_{a,b}
 [(\hat L_i)_{ab},[(\hat L_i)_{ba},\hat Y]] .
\end{align*}
For the second identity, write $\hat X=(\hat X\hat L_i)\hat L_i$ in the subtracted term and interchange the dummy indices $a,b$ in its site trace.
The last identity follows from $\Delta_i\hat X=-[\hat L_i,[\hat L_i,\hat X]]/2$.
Thus the first two maps bound the output $M_k$ by $C_k/s$ times the input $M_{k+1}$, and the last by $C_k/s^2$ times the input $M_{k+2}$.

Write $\cK_{j:i}$ for conjugation with $\hat L_j\cdots\hat L_i$ on the left and its adjoint on the right.
Telescoping from the two ends gives
\begin{align*}
 \cK_{h:1}-1
 &=\sum_{j=1}^h\Delta_j\cK_{j-1:1}\\
 &=\sum_{j=1}^h\Delta_j
   +\sum_{i<j}\Delta_j\cK_{j-1:i+1}\Delta_i ,
\end{align*}
where an empty product acts as the identity.
For $b\ne0$, the site trace of $\hat\sigma^b$ vanishes, so we can replace $\cK_{h:1}$ by $\cK_{h:1}-1$ in $N_b$.
Each of the $h$ terms in the first line then contains $E\Delta_j$.
For $D_0=E(\cK_{h:1}-1)E^\dagger$ use the second line.
The $h$ single terms each contain a double commutator, while each pair contributes one commutator at either end of the intervening product.
For $N_0$ keep the full product unexpanded.
We obtain
\begin{align*}
 M_k(N_0\hat Y)&\le C_k M_k(\hat Y),\\
 M_k(N_b\hat Y)&\le C_k(h/s) M_{k+1}(\hat Y)
 \quad (b\ne0),\\
 M_k(D_0\hat Y)&\le C_k(h/s)^2 M_{k+2}(\hat Y).
\end{align*}
Iterating Eq.~\eqref{eq:s4-diff} $p$ times starting with both arguments equal to $\id$ requires at most $2p$ commutators in total, since each difference raises the sum of the two required orders by two.
Since $M_k(\id)=1$, the bound on $a_x(\hat Y,\hat Z)$ gives
\[
 |\nabla^p a_x|\le C_p(h/s)^{2p}\qquad(x\ge0).
\]

Finally, repeated summation of the differences yields
\[
 \begin{aligned}
 a_x={}&\sum_{k=0}^{p-1}\binom{x}{k}\nabla^k a_0\\
 &+\sum_{j=0}^{x-p}\binom{x-1-j}{p-1}\nabla^p a_j ,
 \end{aligned}
\]
with empty sums zero and $\binom{x}{k}=0$ for $k>x$.
For $k<p$, the initial difference involves only widths up to $k+2\le p+1$, so $|\nabla^k a_0|\le C2^k\rho_p^{2h}$.
The first sum is therefore bounded by $C_p w^{p-1}\rho_p^{2h}$.
The weights in the second sum add up to $\binom{x}{p}$, giving a bound $C'_p(wh^2/s^2)^p$.
This proves Eq.~\eqref{eq:s4-short} for all three bond operators.

\subsection{Exchange of auxiliary spins}\label{guide:s4-F}

We now prove the row exchange relation used in Subsection B.
It suffices to interchange two gates at a single physical site by acting on their auxiliary spins.
We keep the difference of the spectral parameters arbitrary, since Secs.~\ref{sec:s9}, \ref{sec:s10}, and~\ref{sec:s13} also use rows with different rapidities.

Let $\mathrm{A1}$ and $\mathrm{A2}$ be the auxiliary spins of sizes $S$ and $s$, respectively, with $0<s\le S$ and $2s,2S$ integers.
In the easy-plane regime we take $(2S+1)\theta$ sufficiently small.
We first work at $\theta>0$ and take the isotropic limit below.
To put Eq.~(28) in the form used in the Yang--Baxter equation, write the numerator of the gate as a matrix in the physical basis $(\uparrow,\downarrow)$.
For the spin of size $S$, take $n=2S+1$ in Eq.~(28) and define
\[
 \begin{aligned}
 f(\theta)\hat E_{\rm A}^+
 &=\sum_{r=1}^{2S}b_r\ket r\bra{r-1},
 &\hat E_{\rm A}^-&=(\hat E_{\rm A}^+)^\dagger .
 \end{aligned}
\]
With $d_\pm(z)=f(z+(\tfrac12\pm\hat S_{\rm A}^z)\theta)$, this gives
\[
 \mathsf L_S(z)=
 \begin{pmatrix}
 d_+(z)&f(\theta)\hat E_{\rm A}^-\\
 f(\theta)\hat E_{\rm A}^+&d_-(z)
 \end{pmatrix}.
\]
At $z=-\ii u$, dividing by $\rho$ in Eq.~(28) recovers the gate.
Define $\mathsf L_s$ in the same way on the other auxiliary spin.

We seek an operator $\hat G(\zeta)$ on the two auxiliary spins such that
\begin{equation}\label{eq:s3-exchange}
 \begin{aligned}
 &\hat G(\zeta)\mathsf L_S(z+\zeta)\mathsf L_s(z)\\
 &\quad=\mathsf L_s(z)\mathsf L_S(z+\zeta)\hat G(\zeta).
 \end{aligned}
\end{equation}
We need the same $\hat G(\zeta)$ for every $z$ and require it to be unitary for imaginary $\zeta$.

We use the symmetric gauge of Bytsko and Doikou~\cite{BD}.
Take $\gamma=\theta$ in the easy-plane regime and $\gamma=\ii\theta$ in the easy-axis regime.
Writing their deformation parameter as $q_{\rm def}=e^{\ii\gamma}$, we have
\[
 [x]_{q_{\rm def}}=\frac{f(x\theta)}{f(\theta)}.
\]
In their Eq.~(3), the basis index $2S+1-r$ corresponds to our $\ket r$, so the raising and lowering matrices are precisely $\hat E_{\rm A}^\pm$.
By their Eqs.~(4), \href{https://arxiv.org/pdf/hep-th/0312012\#page=4}{(18), and (20)--(22)}, the symmetric $R$-matrix with a spin-$1/2$ first factor satisfies
\[
 \widehat R^{1/2,S}(\ii z/\theta)
 =\frac{\mathsf L_S(z)}{f((S+1/2)\theta-z)}.
\]
Here the argument of their $L$-operator in Eq.~(20) is $\ii z/\theta+\ii/2$.
The shift by $\ii/2$ gives the $1/2$ in $d_\pm$, while the denominator comes from the normalization in Eq.~(18).

Order the three spaces as (physical site, $\mathrm{A2}$, $\mathrm{A1}$).
In their Yang--Baxter equation~\href{https://arxiv.org/pdf/hep-th/0312012\#page=3}{(6)}, take $\lambda=\ii z/\theta$ and $\mu=\ii\zeta/\theta$.
To implement the gauge change in their Eq.~(22) on all three factors, conjugate both sides by
\[
 \exp\bigl[\gamma\lambda\hat S_{\mathrm{A2}}^z
       +\gamma(\lambda+\mu)\hat S_{\mathrm{A1}}^z\bigr].
\]
For the factor $R_{23}(\mu)$, conservation of total auxiliary magnetization [their Eq.~(21)] reduces this to conjugation by $\exp(\gamma\mu\hat S_{\mathrm{A1}}^z)$.
We obtain
\[
 \begin{aligned}
 &\widehat R_{12}(\lambda)
  \widehat R_{13}(\lambda+\mu)\widehat R_{23}(\mu)\\
 &\quad=\widehat R_{23}(\mu)
  \widehat R_{13}(\lambda+\mu)\widehat R_{12}(\lambda).
 \end{aligned}
\]
The first two factors on the left are proportional to $\mathsf L_s(z)$ and $\mathsf L_S(z+\zeta)$, respectively.
With
\[
 \hat G(\zeta)=\widehat R^{s,S}(\ii\zeta/\theta)
 \quad\text{on }(\mathrm{A2},\mathrm{A1}),
\]
canceling the scalar factors gives Eq.~\eqref{eq:s3-exchange}, with the two sides interchanged.
This identity holds wherever $\hat G(\zeta)$ is regular.

By their Eqs.~(21) and (22), $\hat G(\zeta)$ commutes with $\hat S_{\mathrm{A1}}^z+\hat S_{\mathrm{A2}}^z$.
For imaginary $\zeta$, the argument $\mu$ is real, so their \href{https://arxiv.org/pdf/hep-th/0312012\#page=7}{Eq.~(39)} gives $\hat G(\zeta)^\dagger=\hat G(\zeta)^{-1}$.

In the easy-plane regime we must also allow $q_{\rm def}$ to be a root of unity.
Our smallness condition gives $2(S+s)\theta<\pi$.
In their Eq.~(15), the denominators of the spin projections involve $[j-l]_{q_{\rm def}}$ and $[j+l+1]_{q_{\rm def}}$ for distinct $j,l$ in $S-s,\ldots,S+s$.
Both arguments have absolute value between $1$ and $2(S+s)$.
The series in their Eq.~(10) terminates at order $2s$, so its denominators involve only $[k]_{q_{\rm def}}$ with $1\le k\le 2s$.
Their Eq.~(9) reduces the ratios of $\Gamma_{q_{\rm def}}$ in Eq.~(8) to finite products with denominators $f(k\theta-\zeta)$ for $k=S-s+1,\ldots,S+s$.
All these denominators are nonzero for imaginary $\zeta$, so the identities extend to roots of unity by continuity.

For the isotropic limit, keep $z/\theta$ and $\zeta/\theta$ fixed and divide each gate numerator by $\theta$.
In the resulting algebraic formulas we denote the rescaled variables again by $z,\zeta$ and use $f(x)=x$ and unit spacing in place of $\theta$.
In particular, the physical argument is now $z=-\ii\lambda$ for rapidity $\lambda=u/\theta$.
The $q_{\rm def}$-numbers tend to their arguments, the spin projections tend to the ordinary total-spin projections, and the finite products have regular limits for imaginary rescaled $\zeta$.

Finally, let $\hat W_S$ and $\hat W_s$ be rows of normalized gates with imaginary arguments $z+\zeta$ and $z$, respectively.
The scalar normalization of each gate cancels in Eq.~\eqref{eq:s3-exchange}.
Gates on distinct sites with different auxiliary spins commute, so we can group the two rows into pairs of gates at each site.
Applying Eq.~\eqref{eq:s3-exchange} successively moves $\hat G(\zeta)$ through all the pairs on any common interval and gives
\[
 \hat G(\zeta)\hat W_S\hat W_s
 =\hat W_s\hat W_S\hat G(\zeta).
\]
Taking $z=\zeta=0$ gives the relation used in Subsection B.

\section{Sum of the averaged spin currents in Eq.~(13)}\label{sec:s5}

Equation~\eqref{eq:s4-target} gives the squared norm of the averaged spin current on a single bond to leading order.
To bound a weighted sum of these currents, we also need to control correlations between different bonds.
For any finitely supported weights $c_j$, we will show that
\[
 \limsup_{L\to\infty}
 \left\|\sum_j c_j\hat j'_j\right\|
 \le \frac{C_\sigma}{m^{1-\sigma}}
 \left(\sum_j|c_j|^2\right)^{1/2}.
\]

Taking $c_j=1/\sqrt{\ell}$ on $\ell$ consecutive bonds and zero elsewhere gives the second bound in Eq.~(13) upon sending $L\to\infty$ and then $\ell\to\infty$, as shown just after Eq.~\eqref{eq:s1-full}.

In Subsection~\hyperref[guide:s5-A]{A}, we identify the component of the current on bond $j$ that can correlate with currents on bonds to its left.
We determine how a single map generates this component (Subsection~\hyperref[guide:s5-B]{B}) and bound its weighted sum (Subsection~\hyperref[guide:s5-C]{C}).
In Subsection~\hyperref[guide:s5-D]{D}, we combine this estimate with Eq.~\eqref{eq:s4-group} to control the sum over all steps.

\subsection{Correlations between bonds}\label{guide:s5-A}

Since the weights have finite support, $\hat J_c=\sum_j c_j\hat j_j$ is itself a local operator.
By linearity,
\[
 \sum_j c_j\hat j'_j
 =\overline\Phi[\hat J_c].
\]

We can therefore apply Eq.~\eqref{eq:row-inner} to $\hat J_c$ just as we did to a single bond current in Sec.~\ref{sec:s4}.A.
In evaluating the limiting norm, we replace each $\Phi_s$ by the reduced map $R_s=R_{s,I}$ defined in Sec.~\ref{sec:s3}, using a common interval $I$ whose ends recede from the support of $\hat J_c$.
In this representation, $\hat j'_j$ acts only on sites up to $j+1$ since the gates to the right cancel at each step.

Consider the inner product $(\hat j'_k,\hat j'_j)$ for $k<j$.
Since $\hat j'_k$ acts trivially on site $j+1$, only the component of $\hat j'_j$ proportional to the identity on this site contributes to the inner product.
Let $Q_j$ project onto this component and set $P_j=1-Q_j$.

The $P_j$ components are therefore orthogonal across bonds, and
\[
 \begin{aligned}
 \left\|\sum_j c_j P_j\hat j'_j\right\|^2
 &=\sum_j |c_j|^2\|P_j\hat j'_j\|^2\\
 &\le \sum_j |c_j|^2\|\hat j'_j\|^2.
 \end{aligned}
\]

We can now apply Eq.~\eqref{eq:s4-group} with $k=1$, $l=r$, and $\alpha=z$ to the right-hand side.

It remains to bound the weighted sum of the $Q_j$ components, which need not be orthogonal.

\subsection{Action of a single reduced map}\label{guide:s5-B}

Suppose that $\hat O$ acts only on sites up to $j+1$.
Then $Q_j\hat O$ acts only on sites up to $j$, and so does $R_s[Q_j\hat O]$.
Thus $P_jR_s Q_j\hat O=0$, and
\[
 Q_jR_s[\hat O]
 =R_s[Q_j\hat O]+Q_jR_s[P_j\hat O].
\]

The second term is the contribution to the identity component at site $j+1$ generated in this step.
For the inputs generated by repeated applications of the reduced maps to the spin current, we will show that this contribution is suppressed by a factor of $1/s$ even after summing over bonds.

Consider a common open auxiliary row on $[1,L]$ with a fresh spin of size $s\ge1$ at zero rapidity, where $n=2s+1$ and $n\theta\le c_0$.
We take the weights $c_j$ to be supported on the interior bonds $1\le j<L$.
At bond $j$, write
\[
 \mathcal T_s=P_jR_s,\qquad
 \mathcal E_s=Q_jR_s.
\]

We first determine how these maps act on the three operators introduced in Sec.~\ref{sec:s4},
\[
 \hat I_j^\alpha=-\ii[\hat h_j,\hat S_j^\alpha],
 \qquad \alpha=x,y,z,
\]
which include the spin current $\hat I_j^z=\hat j_j$.

To evaluate the transformed commutator, we derive an identity for the Hamiltonian on an interval.
For a gate as in Eq.~(28) at arbitrary real rapidity, set
\[
 \hat Z=\ii a\hat L^\dagger\partial_u\hat L,
 \qquad
 \hat Z^R=\ii a(\partial_u\hat L)\hat L^\dagger,
\]
with $a\partial_u=\tfrac12\partial_\lambda$ at isotropy.
Write
\[
 \hat W_k=\hat W_{[b,k]}=\hat L_k\cdots\hat L_b,
 \qquad
 \hat H_{[b,k]}=\sum_{i=b}^{k-1}\hat h_i.
\]

Summing Eq.~(9) over these bonds cancels the interior derivatives, leaving
\[
 [\hat H_{[b,k]},\hat W_k]
 =\hat W_k\hat Z_b-\hat Z_k^R\hat W_k.
\]

Multiplying on the left by $\hat W_k^\dagger$ gives
\begin{equation}\label{eq:s2-endpoints}
 \hat W_k^\dagger
 (\hat H_{[b,k]}+\hat Z_k^R)\hat W_k
 =\hat H_{[b,k]}+\hat Z_b.
\end{equation}

We now apply Eq.~\eqref{eq:s2-endpoints} to the two sites $j,j+1$ at zero rapidity, where $\hat L^\dagger=\hat L$.
Put $\hat W=\hat L_{j+1}\hat L_j$ and expand
\[
 \hat L_j\hat S_j^\alpha\hat L_j
 =\hat H^\alpha+
 \sum_\beta\hat M_{\alpha\beta}\hat S_j^\beta,
\]
where the coefficients act on the auxiliary spin.
Since $\hat Z_{j+1}^R$ commutes with $\hat S_j^\alpha$, we can replace $\hat h_j$ by $\hat h_j+\hat Z_{j+1}^R$ in the definition of $\hat I_j^\alpha$.
Equation~\eqref{eq:s2-endpoints} then gives
\[
 \begin{aligned}
 \hat W^\dagger\hat I_j^\alpha\hat W
 &=-\ii
 [\hat h_j+\hat Z_j,
   \hat L_j\hat S_j^\alpha\hat L_j]\\
 &=\sum_\beta\hat M_{\alpha\beta}\hat I_j^\beta
 +\hat K_j^\alpha,\\
 \hat K_j^\alpha
 &=-\ii[\hat Z_j,
   \hat L_j\hat S_j^\alpha\hat L_j].
 \end{aligned}
\]

The first term is traceless on site $j+1$, while $\hat K_j^\alpha$ acts trivially on this site.
In the first term, the remaining gates on $[1,j-1]$ act only on the coefficients $\hat M_{\alpha\beta}$, leaving the $\hat I_j^\beta$ unchanged.
After tracing out the auxiliary spin, these coefficients become operators supported on sites to the left of $j$.

Thus, starting with $\hat j_j=\hat I_j^z$, a single application of $\mathcal T_s$ already gives an operator of the form
\[
 \hat F_j=\sum_\alpha\hat F_j^\alpha\hat I_j^\alpha,
\]
where $\hat F_j^\alpha$ acts only on sites to the left of $j$.
We consider general inputs of this form to iterate the transformation.
For the application to the charge current in Sec.~\ref{sec:s9}, we also allow the coefficients to act on an additional auxiliary spin that is left untouched by $R_s$.

Since $\hat F_j^\alpha$ commutes with $\hat W$, the above calculation gives
\[
 \begin{aligned}
 \mathcal T_s[\hat F_j]
 &=\sum_{\alpha,\beta}
 \tr_{\rm A}
 \bigl[\VV_j^{[1]}
 (\hat F_j^\alpha\hat M_{\alpha\beta})\bigr]
 \hat I_j^\beta,\\
 \mathcal E_s[\hat F_j]
 &=\sum_\alpha
 \tr_{\rm A}
 \bigl[\VV_j^{[1]}
 (\hat F_j^\alpha\hat K_j^\alpha)\bigr],
 \end{aligned}
\]
where $\VV_j^{[1]}$ denotes conjugation by $\hat W_{[1,j-1]}$ as in Sec.~\ref{sec:s3}.
The first line shows that $\mathcal T_s$ preserves the form of the input.

\subsection{Single-step bound on the identity component}\label{guide:s5-C}

It remains to estimate the contribution from $\mathcal E_s$.
The inputs $\hat F_j$ are traceless on site $j+1$ and act trivially on all sites to its right, so they are orthogonal across bonds.
We will show that
\[
 \left\|\sum_j c_j\mathcal E_s[\hat F_j]\right\|
 \le \frac Cs
 \left\|\sum_j c_j\hat F_j\right\|.
\]

To estimate $\hat K_j^\alpha$, we use the following bounds on $\hat Z$.
We include the derivative bound for later use.
For $n\theta\le c_0$ and $|\lambda|\le n/2$,
\begin{equation}\label{eq:gate-derivatives}
 \nl{\hat Z}\le C/n,
 \qquad
 \nl{a\partial_u\hat Z}\le C/n^2.
\end{equation}

These bounds also hold for the weighted sums of word coefficients introduced in the proof of Eq.~\eqref{eq:s3-absorb}.
Put $x=n\theta/2$ and $y=2\lambda/n$.
Since $1+y^2$ vanishes only at $\pm\ii$,
\[
 (\rho/x)^2=1+y^2+O(x^2)
\]
stays bounded away from zero in a fixed complex neighborhood of $[-1,1]$ for small $x$, including the limit at $x=0$.
The word expansion of $\hat L$ is therefore analytic in $y$ with uniformly bounded weighted sum there.
Applying Cauchy's integral formula to each coefficient and summing the bounds under the integral gives weighted sums of order $O(n^{-p})$ for $a^p\partial_u^p\hat L$, $p=1,2$, since $a\partial_u y=O(n^{-1})$.
Using $\hat L(u)^\dagger=\hat L(-u)$ for real $u$, the product rule and submultiplicativity of the weighted sum give Eq.~\eqref{eq:gate-derivatives}.

Returning to zero rapidity, we estimate the sum over bonds with weights $c_j$ before tracing out the new auxiliary spin.
The normalized two-site trace gives the Gram matrix
\[
 \bigl((\hat I_j^\alpha,\hat I_j^\beta)\bigr)_{\alpha,\beta}
 =\frac1{16}
 \operatorname{diag}(1+\Delta^2,1+\Delta^2,2).
\]

Since the coefficients $\hat F_j^\alpha$ act trivially on both sites,
\[
 \sum_\alpha\|\hat F_j^\alpha\|^2
 \le 16\|\hat F_j\|^2.
\]

It therefore suffices to estimate each $\alpha$ separately.

Decompose $\hat K_j^\alpha$ into its traceless and identity components on site $j$,
\[
 \hat K_j^\alpha
 =(\hat K_j^\alpha-\hat K_0^\alpha)+\hat K_0^\alpha,
 \qquad
 \hat K_0^\alpha=\tr_j\hat K_j^\alpha.
\]

The first component gives orthogonal contributions at different bonds.
For the second, the commutator gives an additional factor of $1/s$ in the norm.
In the squared norm, this compensates for the factor of $O(s^2)$ from summing the correlation bound over bond separations.

By Eq.~\eqref{eq:gate-derivatives},
\[
 \nl{\hat K_j^\alpha-\hat K_0^\alpha}
 \le C/s.
\]

Multiplication by $\hat F_j^\alpha$ and conjugation by $\hat W_{[1,j-1]}$ preserve the zero partial trace on site $j$.
Orthogonality then gives
\[
 \begin{aligned}
 &\left\|\sum_j c_j\VV_j^{[1]}
 \bigl(\hat F_j^\alpha
 (\hat K_j^\alpha-\hat K_0^\alpha)\bigr)\right\|^2\\
 &\qquad\le\frac C{s^2}
 \sum_j|c_j|^2\|\hat F_j^\alpha\|^2.
 \end{aligned}
\]

For the second component, expand
\[
 \hat Z_j=\hat z+\sum_\beta\hat Z^\beta\hat S_j^\beta.
\]

Using
$\tr_j(\hat S_j^\beta\hat S_j^\gamma)
=\delta_{\beta\gamma}/4$, we obtain
\[
 \hat K_0^\alpha
 =-\ii[\hat z,\hat H^\alpha]
 -\frac{\ii}{4}
 \sum_\beta[\hat Z^\beta,\hat M_{\alpha\beta}].
\]

In particular, $\hat K_0^\alpha$ acts only on the new auxiliary spin and is traceless there.
We bound both $\|\hat K_0^\alpha\|$ and $\|\cD\hat K_0^\alpha\|$ so that we can use the first line of Eq.~\eqref{eq:s3-tail} and avoid the extra factor $n$ in the second.
The weighted coefficient sums for $\hat Z_j$ and $\hat L_j\hat S_j^\alpha\hat L_j$ are bounded by $C/s$ and $C$, respectively.
For two words of lengths $p,q$ in the normalized spin generators $2\hat B_a/n$, their commutator gives at most $pq$ terms, each with a factor $2/n$.
Commuting once more with an unscaled spin $\hat B_a$ costs at most another factor $C(p+q)$.
The weights $2^{p+q}$ absorb these polynomial factors.
Since
$\|\cD X\|^2=\sum_a\|[\hat B_a,X]\|^2$, we obtain
\[
 \|\hat K_0^\alpha\|
 +\|\cD\hat K_0^\alpha\|
 \le Cs^{-2}.
\]

We now estimate the correlations between
\[
 \hat X_j^\alpha
 =\VV_j^{[1]}
 (\hat F_j^\alpha\hat K_0^\alpha)
\]
at different bonds.
For $j<k$, undo the conjugation by $\hat W_{[1,k-1]}$ in both factors of the inner product.
Since
\[
 \hat W_{[1,k-1]}
 =\hat W_{[j,k-1]}\hat W_{[1,j-1]},
\]
this gives
\[
 \begin{aligned}
 (\hat X_j^\alpha,\hat X_k^\alpha)
 &=(\hat F_j^\alpha\hat Y_{jk},
    \hat F_k^\alpha\hat K_0^\alpha),\\
 \hat Y_{jk}
 &=\hat W_{[j,k-1]}\hat K_0^\alpha
   \hat W_{[j,k-1]}^\dagger.
 \end{aligned}
\]

Since $\tr_{\rm A}\hat K_0^\alpha=0$, only the auxiliary-traceless component
\[
 \hat r_{jk}
 =\hat Y_{jk}
 -\id_{\rm A}\otimes
 \tr_{\rm A}\hat Y_{jk}
\]
contributes to this inner product.
Applying the first inequality in Eq.~\eqref{eq:s3-tail} to the reverse conjugation through $k-j$ sites gives
\[
 \begin{aligned}
 \|\hat r_{jk}\|^2
 &\le Ce^{-c(k-j)/s^2}
 (\hat K_0^\alpha,\cD\hat K_0^\alpha)\\
 &\le C's^{-4}e^{-c(k-j)/s^2}.
 \end{aligned}
\]

The two factors in each of the products
$\hat F_j^\alpha\hat r_{jk}$ and
$\hat F_k^\alpha\hat K_0^\alpha$
have disjoint supports.
Their norms therefore factorize, and Cauchy--Schwarz gives, after adjusting $c$,
\[
 \begin{aligned}
 |(\hat X_j^\alpha,\hat X_k^\alpha)|
 &\le Cs^{-4}e^{-c|j-k|/s^2}\\
 &\quad\times
 \|\hat F_j^\alpha\|\|\hat F_k^\alpha\|.
 \end{aligned}
\]

The same bound holds for $j=k$ by the norm estimate on $\hat K_0^\alpha$.
Setting $a_j=|c_j|\|\hat F_j^\alpha\|$ and extending $a_j$ by zero outside the interior bonds, we obtain by Cauchy--Schwarz at each separation
\[
 \begin{aligned}
 \left\|\sum_j c_j\hat X_j^\alpha\right\|^2
 &\le \frac C{s^4}
 \sum_{x\in\mathbb Z} e^{-c|x|/s^2}
 \sum_j a_j a_{j+x}\\
 &\le \frac C{s^4}
 \sum_{x\in\mathbb Z} e^{-c|x|/s^2}
 \sum_j a_j^2\\
 &\le \frac{C'}{s^2}\sum_j a_j^2.
 \end{aligned}
\]

Combining the two components, summing over $\alpha$, and using contractivity of the normalized partial trace over the new auxiliary spin, we conclude that
\begin{equation}\label{eq:s4-loss}
 \left\|\sum_j c_j\mathcal E_s[\hat F_j]\right\|
 \le \frac Cs
 \left(\sum_j|c_j|^2\|\hat F_j\|^2\right)^{1/2}.
\end{equation}

\subsection{Iteration of the single-step bound}\label{guide:s5-D}

We now combine the single-step bound in Eq.~\eqref{eq:s4-loss} with the single-bond bound in Eq.~\eqref{eq:s4-group}.
Since the factor $1/s$ in Eq.~\eqref{eq:s4-loss} gives weaker suppression for smaller spins, we apply the averages in decreasing order of spin size.
By the time we reach a smaller spin, averaging over the larger spins has already reduced the input norm.

We use the parameters in Eq.~\eqref{eq:s4-params} for fixed $0<\sigma<1/4$ and sufficiently large $m$ with $m\theta\le1$.
Recall from Sec.~\ref{sec:s4} that
\[
 \mathcal A_i
 =\frac1N\sum_{b=0}^{N-1}R_{s_i}^{\,db},
 \qquad s_1<\cdots<s_r.
\]

Starting with the spin current $\hat F_j=\hat j_j$, define the intermediate operators by
\[
 \begin{aligned}
 \hat F_{r+1,j}&=\hat F_j,\\
 \hat F_{k,j}&=\mathcal A_k[\hat F_{k+1,j}]
 \qquad(k=r,\ldots,1).
 \end{aligned}
\]

Thus $\hat F_{1,j}=\hat j'_j$ in the reduced representation.
For $1\le k\le r$, $\hat F_{k,j}$ includes the averages over the repetition counts for $s_r,\ldots,s_k$.
Equation~\eqref{eq:s4-group} with $l=r$ and $\alpha=z$ gives
\begin{equation}\label{eq:weighted-input}
 \|\hat F_{k,j}\|
 \le C_\sigma q^{-(r-k+1)}+o(1)
 \quad(1\le k\le r+1),
\end{equation}
where the case $k=r+1$ follows from the bounded norm of $\hat j_j$.
Here $o(1)$ vanishes as both ends of the rows recede from the bond at fixed parameters.

For the application to the charge current in Sec.~\ref{sec:s9}, we now allow any input $\hat F_j$ of the form considered in Subsection~B.
We assume that the resulting operators $\hat F_{k,j}$ satisfy Eq.~\eqref{eq:weighted-input} with $C_\sigma$ independent of $j$.
For any finitely supported weights $c_j$, we will show that in the same limit
\begin{equation}\label{eq:weighted-parts}
 \begin{aligned}
 \limsup\Big\|\sum_j c_jP_j\hat F_{1,j}\Big\|
 &\le C_\sigma q^{-r}\|c\|_{\ell^2},\\
 \limsup\Big\|\sum_j c_jQ_j\hat F_{1,j}\Big\|
 &\le C_\sigma\frac{d}{q}q^{-r}\|c\|_{\ell^2}.
 \end{aligned}
\end{equation}

The first bound follows by the same orthogonality argument as at the beginning of this section, together with Eq.~\eqref{eq:weighted-input} for $k=1$.

To prove the second bound, consider the repeated applications of $R_{s_i}$ in $\mathcal A_i$.
After $h$ applications, write
\[
 \hat Y_{h,j}=R_{s_i}^{\,h}[\hat F_{i+1,j}].
\]

At every step the physical support of $\hat Y_{h,j}$ lies in $[1,j+1]$, since no reduced map extends the support to the right.
Thus $P_jR_{s_i}Q_j\hat Y_{h,j}=0$ as in Subsection~B, and
\[
 \begin{aligned}
 P_j\hat Y_{h+1,j}
 &=\mathcal T_{s_i}[P_j\hat Y_{h,j}],\\
 Q_j\hat Y_{h+1,j}
 &=R_{s_i}[Q_j\hat Y_{h,j}]\\
 &\quad+\mathcal E_{s_i}[P_j\hat Y_{h,j}].
 \end{aligned}
\]

Initially $P_j\hat F_{r+1,j}=\hat F_j$.
By the first line and Subsection~B, each step preserves the form $\sum_\alpha\hat F_j^\alpha\hat I_j^\alpha$ of the $P_j$ component, with new coefficients acting only to the left of $j$ and possibly on the additional auxiliary spin of Sec.~\ref{sec:s9}.
Averaging over the repetition count preserves this form as well.
Thus Eq.~\eqref{eq:s4-loss} applies to $P_j\hat Y_{h,j}$ at every step.
Moreover, since both $P_j$ and $R_{s_i}$ are contractions,
\[
 \|P_j\hat Y_{h,j}\|
 \le\|\hat F_{i+1,j}\|.
\]

In the recursion for $Q_j\hat Y_{h+1,j}$, the first term evolves the existing $Q_j$ component.
The second collects the contributions that first become proportional to the identity on site $j+1$ at this step.

We estimate the weighted sum of the $Q_j$ components directly.
Put
\[
 \hat G_h=\sum_j c_jQ_j\hat Y_{h,j}.
\]

Since we use the same row for all bonds,
\[
 \hat G_{h+1}
 =R_{s_i}[\hat G_h]
 +\sum_j c_j\mathcal E_{s_i}[P_j\hat Y_{h,j}].
\]

We can therefore use contractivity of $R_{s_i}$ after summing over bonds.
Applying Eq.~\eqref{eq:s4-loss} to the second term gives
\[
 \begin{aligned}
 \|\hat G_{h+1}\|
 &\le\|\hat G_h\|
 +\frac C{s_i}
 \left(\sum_j|c_j|^2
 \|P_j\hat Y_{h,j}\|^2\right)^{1/2}\\
 &\le\|\hat G_h\|
 +\frac C{s_i}
 \left(\sum_j|c_j|^2
 \|\hat F_{i+1,j}\|^2\right)^{1/2}.
 \end{aligned}
\]

We iterate this inequality for $db$ steps, starting from $\hat G_0=\sum_j c_jQ_j\hat F_{i+1,j}$.
Averaging over $b=0,\ldots,N-1$ gives
\[
 \begin{aligned}
 &\left\|\sum_j c_jQ_j\hat F_{i,j}\right\|\\
 &\quad=\left\|\frac1N\sum_{b=0}^{N-1}\hat G_{db}\right\|\\
 &\quad\le\frac1N\sum_{b=0}^{N-1}\|\hat G_{db}\|\\
 &\quad\le\left\|\sum_j c_jQ_j\hat F_{i+1,j}\right\|\\
 &\qquad+\frac{CdN}{s_i}
 \left(\sum_j|c_j|^2
 \|\hat F_{i+1,j}\|^2\right)^{1/2},
 \end{aligned}
\]
where we used $db\le dN$.

Summing over $i$ cancels the intermediate norms, and $Q_j\hat F_{r+1,j}=0$.
At size $s_i$, the input $\hat F_{i+1,j}$ already includes the averages over all larger spins.
Since $c$ has finite support, we can apply Eq.~\eqref{eq:weighted-input} with $k=i+1$ at each bond as the row ends recede.
This gives
\[
 \begin{aligned}
 &\limsup\left\|\sum_j c_jQ_j\hat F_{1,j}\right\|\\
 &\qquad\le C_\sigma\|c\|_{\ell^2}
 \sum_{i=1}^r\frac{dN}{s_i}q^{-(r-i)}.
 \end{aligned}
\]

By our choice of spin sizes in Eq.~\eqref{eq:s4-params},
\[
 \begin{aligned}
 \frac{dN}{s_i}q^{-(r-i)}
 &\le\frac{dq^2}{q^{i+3+i/r}}q^{-(r-i)}\\
 &=d q^{-r-1-i/r}\\
 &\le\frac{d}{q}q^{-r}.
 \end{aligned}
\]

Since $r$ depends only on $\sigma$, this proves the second bound in Eq.~\eqref{eq:weighted-parts}.

Returning to the spin current, we combine the two bounds in Eq.~\eqref{eq:weighted-parts} by the triangle inequality.
Since $d/q\to0$ as $m\to\infty$, we can absorb the factor $1+d/q$ into $C_\sigma$ for sufficiently large $m$.
Using Eq.~\eqref{eq:row-inner} for the fixed local input $\hat J_c$, we obtain on the periodic chain
\[
 \begin{aligned}
 \limsup_{L\to\infty}
 \left\|\sum_j c_j\hat j'_j\right\|
 &\le C_\sigma q^{-r}\|c\|_{\ell^2}\\
 &\le\frac{C_\sigma}{m^{1-\sigma}}\|c\|_{\ell^2},
 \end{aligned}
\]
where we used $q^{-r}\le m^{-1+\sigma}$ from Sec.~\ref{sec:s3}.
Taking the supremum over finitely supported weights with $\|c\|_{\ell^2}=1$ and using the inequality following Eq.~\eqref{eq:s1-full}, we conclude that
\[
 \begin{aligned}
 \lim_{L\to\infty}
 \frac1{\sqrt L}
 \left\|\sum_{j=1}^L\hat j'_j\right\|
 &=\|\hat j'\|_0\\
 &\le\|\hat j'\|_{\sup}\\
 &\le\frac{C_\sigma}{m^{1-\sigma}}.
 \end{aligned}
\]

This proves the second bound in Eq.~(13).

\section{Charge density and choice of current in Eq.~(16)}\label{sec:s6}

For fixed $\Delta>1$ sufficiently close to unity, the upper bound on $M_\infty(t)$ obtained from Eq.~(13) still grows quadratically in $t$ for $t\theta^3>1$ [Eq.~(15)].
To obtain the $t/\theta$ scaling in Eq.~(4) to leading power, we use weighted sums of symmetrized products of the charge and spin densities [Eq.~(17)].
The lower bound uses the same products with a different weight [Eq.~(23)].
The time derivative of either sum involves both the spin current and the charge current. Here we construct the charge density $\hat A_j$ and its current $\hat U_j$ in Eq.~(16) and show that both are quasilocal.

In Subsection~\hyperref[guide:s6-A]{A}, we derive local insertions for $\hat A_j$ and $\hat U_j$.
We choose the term left undetermined by the continuity equation so that the current insertion is traceless.
In Subsection~\hyperref[guide:s6-B]{B}, we use these insertions to establish quasilocality.
Finally, in Subsection~\hyperref[guide:s6-C]{C}, we compute the mean charge density $\mu$, which sets the coefficient of the total spin current in Eq.~(17).

\subsection{Local insertions and the choice of current}\label{guide:s6-A}

We start from the transfer matrix $\hat T_S(u)$ in Eq.~(7), with an admissible auxiliary spin $S$ chosen independently of the spins used in the map average.
We take $u$ real and use $a\partial_u=\tfrac12\partial_\lambda$ at isotropy.
Since $[\hat H,\hat T_S(u)]=0$ for every $u$, the derivative $\partial_u\hat T_S(u)$ also commutes with $\hat H$.
Writing $\hat T=\hat T_S(u_1,\ldots,u_L)$ and $\partial_j=\partial_{u_j}$, the product rule gives
\[
 \partial_u\hat T_S(u)
 =\left.\sum_j\partial_j\hat T\right|_{u_1=\cdots=u_L=u}.
\]
Multiplying on the left by $\ii a\hat T_S^\dagger(u)$ and taking the Hermitian part, we obtain a conserved charge with the densities in Eq.~(16),
\[
 \frac12\left(\ii a\hat T_S^\dagger(u)\partial_u\hat T_S(u)
 +\mathrm{h.c.}\right)=\sum_j\hat A_j(u).
\]
Each term on the right involves the derivative of a single gate.
We express this derivative as a local operator insertion in the auxiliary row so that we can apply the estimates in Sec.~\ref{sec:s3}.A.

By cyclicity of the auxiliary trace, choose the cut so that $j-1\ge L/3$ and $j<L$.
Split the row just before site $j$ as $\hat W=\hat W_+\hat W_-$, with
\[
 \hat W_-=\hat W_{[1,j-1]},\qquad
 \hat W_+=\hat W_{[j,L]}.
\]
By unitarity of $\hat L_j$, the derivative defining the charge density takes the form
\[
 \begin{aligned}
 \ii a\partial_j\hat T
 &=\operatorname{Tr}_{\rm A}(\hat W_+\hat Z_j\hat W_-),\\
 \hat Z_j&=\ii a\hat L_j^\dagger\partial_u\hat L_j.
 \end{aligned}
\]

As shown in the End Matter, the continuity equation determines the charge current up to a term $\hat C$ common to all bonds,
\[
 \hat U_j=\frac a2(\hat T^\dagger\hat Y_j+\mathrm{h.c.})+\hat C,
\]
where
\[
 \hat Y_j=[\hat h_j,\partial_j\hat T]
 +\ii a(\partial_{j+1}-\partial_j)\partial_j\hat T.
\]
To use the same insertion $\hat Z_j$ for the current, we write
\[
 \begin{aligned}
 a\hat Y_j
 ={}&-\ii[\hat h_j,\ii a\partial_j\hat T]\\
 &+a(\partial_{j+1}-\partial_j)(\ii a\partial_j\hat T).
 \end{aligned}
\]
Since $\hat W_-$ contains neither $\hat L_j$ nor $\hat L_{j+1}$, it commutes with $\hat h_j$ and is independent of $u_j,u_{j+1}$.
At the uniform point, Eq.~(9) gives
\[
 [\hat h_j,\hat W_+]
 =\ii a(\partial_j-\partial_{j+1})\hat W_+.
\]
Thus the terms involving derivatives of $\hat W_+$ cancel, leaving only the commutator and derivative acting on $\hat Z_j$.
We obtain
\[
 \begin{aligned}
 a\hat Y_j
 &=\operatorname{Tr}_{\rm A}(\hat W_+\hat U_j^{\rm loc}\hat W_-),\\
 \hat U_j^{\rm loc}
 &=-\ii[\hat h_j,\hat Z_j]-a\partial_u\hat Z_j.
 \end{aligned}
\]

Since any identity component of the insertion would survive spatial averaging, we choose $\hat C$ so that the current insertion is traceless.
The commutator has zero trace, so $\tr_{{\rm A},j}\hat Z_j=\mu$ gives
\[
 \tr_{{\rm A},j,j+1}\hat U_j^{\rm loc}=-a\partial_u\mu.
\]
We therefore add $a(\partial_u\mu)\id$ to the insertion.
Since $\cC_{\hat W}[\id]=\hat T^\dagger\hat T$, closing the row gives
\[
 \hat C=a(\partial_u\mu)\hat T^\dagger\hat T.
\]

\subsection{Quasilocality of the density and current}\label{guide:s6-B}

For the density, we subtract $\mu\id$ from $\hat Z_j$.
Conjugating the two traceless insertions by $\hat W_{[b,j-1]}$, as in Sec.~\ref{sec:s3}.A, gives the following operators on an open row starting at site $b$.
\begin{equation}\label{eq:s2-AU}
 \begin{aligned}
 \hat A_j^{[b]}&=\VV_j^{[b]}(\hat Z_j-\mu\id),\\
 \hat U_j^{[b]}&=\VV_j^{[b]}(\hat U_j^{\rm loc}+a(\partial_u\mu)\id).
 \end{aligned}
\end{equation}
To recover the operators on the ring, we set $b=1$ and close the auxiliary row.
The identity component added to the current insertion gives precisely $\hat C$.
For the density, closing the row maps the subtraction $-\mu\id$ to $-\mu\hat T^\dagger\hat T$, whereas Eq.~(17) uses $\delta\hat A_j=\hat A_j-\mu\id$.
Thus on the finite ring,
\[
 \begin{aligned}
 \delta\hat A_j
 &=\operatorname{Herm}\cC_{\hat W}[\hat A_j^{[1]}]
 +\mu(\hat T^\dagger\hat T-\id),\\
 \hat U_j
 &=\operatorname{Herm}\cC_{\hat W}[\hat U_j^{[1]}].
 \end{aligned}
\]

Differentiating $\hat L_j^\dagger\hat L_j=\id$ shows that $\hat Z_j$ is Hermitian, so both operators in Eq.~\eqref{eq:s2-AU} are Hermitian.
As in Sec.~\ref{sec:s3}.A, we retain only the $p$ gates preceding the insertion and take the normalized auxiliary trace.
The resulting operators are supported on $[j-p,j]$ for the density and $[j-p,j+1]$ for the current.
Using Eq.~\eqref{eq:s3-unit} for the additional term in the density, we obtain, for fixed parameters and $0\le p\le j-1$,
\[
 \begin{aligned}
 &\norm{\delta\hat A_j-\tr_{\rm A}\hat A_j^{[j-p]}}\\
 &\quad+\norm{\hat U_j-\tr_{\rm A}\hat U_j^{[j-p]}}
 \le C_*e^{-c_*p}.
 \end{aligned}
\]
This proves exponential localization of both fields in the normalized Hilbert--Schmidt norm.

Both local approximations are traceless, since unitary conjugation and normalized partial traces preserve the normalized trace.
Taking $p=j-1\ge L/3$ and using $|\av{\hat O}|\le\norm{\hat O}$ gives
\[
 |\av{\hat A_j}-\mu|+|\av{\hat U_j}|\le C_*e^{-c_*L}.
\]
For the norm estimates on the ring, we center each field by subtracting its exact finite-ring mean, which is independent of $j$ by translation invariance.
For a field averaged over maps, we subtract its mean after averaging.

As in Sec.~\ref{sec:s3}.A, simultaneous reversal of the physical and auxiliary spins preserves each gate.
It also preserves its spectral derivative.
Thus both $\hat A_j$ and $\hat U_j$ are even under physical spin reversal.

\subsection{Mean charge density}\label{guide:s6-C}

To compute $\mu$, let $z=\tr_j\hat Z_j$, a diagonal auxiliary operator by magnetization conservation.
Set $n=2S+1$ and $c=f'$.
In block $r$ of Eq.~(28), the first diagonal entry of $\hat Z^{(r)}$ is
\[
 \frac{a}{\rho^2}f(v_r+\ii u)c(v_r-\ii u)
 -\ii a\partial_u\log\rho .
\]
This entry is real by Hermiticity.
Taking the real part and using the addition formula gives
\[
 \Lambda_r=\frac{a f(2v_r)}{2\rho^2}.
\]
The second entry is $-\Lambda_r$.
At $r=0$ and $r=n$ only the second and first entries, respectively, are present.
For auxiliary state $l$, the two spin states belong to blocks $l+1$ and $l$.
Averaging their entries and then summing over $l$ gives
\begin{equation}\label{eq:s3-z}
 \begin{aligned}
 z_l&=\frac{\Lambda_{l+1}-\Lambda_l}{2}
 =\frac{f(\theta)^2 c(2(l-S)\theta)}{4\rho^2},\\
 \mu&=\frac{\Lambda_n-\Lambda_0}{2n}
 =\frac{f(\theta)f(n\theta)}{4n\rho^2}.
 \end{aligned}
\end{equation}
At isotropy these formulas are understood by continuity, with $z_l=\mu=1/(n^2+4\lambda^2)$.
In the easy-axis regime at $u=0$ we have $\mu=(a/n)\coth(n\theta/2)\ge a/n$, as used after Eq.~(17).

When omitting hats below, we write $A_j=\delta\hat A_j=\hat A_j-\mu\id$, so $A_j+\mu\id$ is the density in Eq.~(16).
We write $A'_j=(\delta\hat A_j)'$ for the map average of $\delta\hat A_j$ with its exact trace subtracted after averaging.

\section{Cancellation at the jump in Eq.~(17)}\label{sec:s7}

The jump of $v_R$ in Eq.~(30) leaves a term $\mathcal C_0$ independent of $R$.
Increasing the averaging length therefore cannot reduce it.
To prove Eq.~(31), we will absorb most of $\mathcal C_0$ into a time derivative and bound the remaining sum by $Ca\sqrt L/\rho$ in the limit.
We take $\Delta=\cosh\theta>1$, $u=0$, $n$ even, and $n\theta\ge4$.
Here $\rho=\sinh(n\theta/2)$, and $C$ may depend on an upper bound for $\theta$.
In this section and the next we omit hats.
We take $L\to\infty$ at fixed parameters and fixed $R$.

In Subsection~\hyperref[guide:s7-A]{A}, we add two corrections to the endpoint term.
We justify taking the thermodynamic limit of their time derivatives in Subsection~\hyperref[guide:s7-B]{B} and evaluate the derivatives at zero rapidity in Subsection~\hyperref[guide:s7-C]{C}.
In Subsection~\hyperref[guide:s7-D]{D}, we use the cancellation in the central block to bound the residual term in Eq.~(31).

\subsection{Two corrections to the endpoint term}\label{guide:s7-A}

For an auxiliary operator $Y$, let $Y_j^{\rm out}=\VV_{j+1}(Y)$ denote its value just after gate $j$.
On the ring we use its reduction to $[j-\lfloor L/10\rfloor,j]$, obtained by taking the normalized trace over all other sites.
We choose
\[
 F=|S_{\rm A}^z|,\qquad G=\tfrac14\sgn(S_{\rm A}^z)
\]
and set
\[
 B_0=a\sum_j\big(\symprod{F_j^{\rm out}}{S^z_{j+1}}+G_j^{\rm out}\big).
\]
The slopes of $F$ on either side of zero will cancel the large off-diagonal entries in the density insertion.
The change of slope leaves a contribution near zero auxiliary magnetization, which the term with $G$ cancels.

To see how $F$ modifies both terms in $\mathcal C_0$, recall that $\dot S^z_{j+1}=j_j-j_{j+1}$.
Summation by parts gives
\[
 \sum_j\{F_j^{\rm out},\dot S^z_{j+1}\}
 =\sum_j\{F_j^{\rm out}-F_{j-1}^{\rm out},j_j\}.
\]
Keeping the mean in the density $A_j+\mu$ at the jump, define
\[
 \begin{aligned}
 K_j&=A_j+\mu+a(F_j^{\rm out}-F_{j-1}^{\rm out}),\\
 V_j&=U_j-a\dot F_j^{\rm out},\\
 E_{j,L}&=\symprod{K_j}{j_j}-\symprod{V_j}{S^z_{j+1}}
             +a\dot G_j^{\rm out}.
 \end{aligned}
\]
Then $\mathcal C_0=-\dot B_0+\sum_j E_{j,L}$ holds exactly on the ring.

\subsection{Time derivatives in the thermodynamic limit}\label{guide:s7-B}

We will calculate the limit $E_j$ of $E_{j,L}$ using the open rows of Sec.~\ref{sec:s3}.A.
We first justify passing to this limit in the time derivatives and then returning to the sum over the ring.
The following estimates apply at any fixed admissible parameters.

Write $O_{j,h}$ for the reduction of a limiting insertion to $[j-h,j]$, shifting the right endpoint when needed.
Tracing out the auxiliary spins and the discarded sites removes the gates on those sites by unitarity.
The local approximation of Sec.~\ref{sec:s3}.A gives
\begin{equation}\label{eq:s7-shell}
 \begin{aligned}
 \norm{O_{j,h'}-O_{j,h}}&\le C_*e^{-c_*h}
                  \quad(h'\ge h),\\
 \nl{O_{j,h}}&\le C_* .
 \end{aligned}
\end{equation}
Indeed, reduction is an orthogonal projection in the normalized Hilbert--Schmidt norm and contracts the operator norm.
For a fixed number of rows, divide the left margin among the rows as in the proof of Eq.~\eqref{eq:row-inner}.
This also covers insertions on two auxiliary spins, by expanding the insertion in products of matrix units on the two spins.

At $h=\lfloor L/10\rfloor$ the periodic fields $A,U,S^z,j$ and their images differ from these representatives by exponentially small errors in norm.
To extend this comparison to products, we also need operator norm bounds on the ring.
For a row of auxiliary dimension $n$, the closing map of Sec.~\ref{sec:s3}.A satisfies
\[
 \nl{\cC_W[Y]}\le n^2\nl Y,
\]
since $\nl T\le n$ and the unnormalized auxiliary trace contributes at most another factor $n$.
Each subsequent map $\Phi_s$ obeys the same bound with $n=2s+1$.
For any fixed sequence of rows these factors are independent of $L$, and centering increases the operator norm by at most a factor of two.
We can therefore replace one factor at a time in any fixed product using $\norm{XY}\le\nl X\norm Y$ and the analogous bound for right multiplication.

A centered field $D$ supported on $l$ consecutive sites overlaps at most $2l-1$ translates.
Only $l+1$ bonds can contribute to $\dot D$, each commutator has norm at most $2\nl{h_0}\norm D$, and $\dot D$ has width at most $l+2$.
The covariance bound in Sec.~\ref{sec:s3}.B therefore gives
\begin{equation}\label{eq:s1-domain}
 \ns D\le\sqrt{2l}\norm D,\qquad
 \ns{\dot D}\le C(l+2)^{3/2}\norm D.
\end{equation}
Applied to successive differences of centered reductions, both bounds are summable by Eq.~\eqref{eq:s7-shell}.
This defines the limiting derivative and gives exponentially accurate local approximations to it.
For the final comparison on the ring, the factor $2\nl H=O(L)$ in the commutator bound and the sum over $L$ translates still leave an exponentially small error.
Thus the argument includes the closing bond of the periodic Hamiltonian and applies in particular to Eq.~(16).

If two centered fields agree in this limit, the limiting covariances of their difference vanish.
Equation~\eqref{eq:s1-full} then bounds the norm of the difference of their ring sums by $o(\sqrt L)$.
By unitarity, integrating the error from $0$ to fixed $t$ costs at most a factor $|t|$.

\subsection{Local identities at zero rapidity}\label{guide:s7-C}

In the following block calculations $L$ denotes the gate.
Put $c_r=\cosh(v_r)/\rho$ and $d_r=\sinh(v_r)/\rho$ in block $r$ of Eq.~(28), and recall $g_r=b_r^2/\rho^2$ from Sec.~\ref{sec:s3}.C.
At $u=0$,
\[
 \begin{aligned}
 L&=d_r\sigma_z+\sqrt{g_r}\,\sigma_x,\\
 \partial_u L&=-\ii c_r\id,\qquad
 \partial_u^2L=-d_r\sigma_z-\rho^{-2}L .
 \end{aligned}
\]
Here the Pauli matrices act in the ordered two-state block, with only the surviving entry retained at $r=0,n$.
In $\partial_u Z=\ii a[(\partial_u L)^\dagger\partial_u L+L^\dagger\partial_u^2L]$ the identity component cancels since $c_r^2-d_r^2=\rho^{-2}$.
Hence
\begin{equation}\label{eq:zero-block}
 \begin{aligned}
 Z&=ac_rL,\qquad \partial_u Z=-ad_r\sqrt{g_r}\,\sigma_y,\\
 \tr_j\partial_u Z&=0,\qquad \partial_u\mu=0 .
 \end{aligned}
\end{equation}
Indeed, $\partial_u Z$ is off-diagonal in the two-state blocks and vanishes in the scalar blocks.
Thus $\nl Z\le a\coth(n\theta/2)$ and $\nl{a\partial_u Z}\le a^2$.

For $Y=F,G$ we claim that
\begin{equation}\label{eq:s3-half}
 \dot Y_j^{\rm out}
 =\ii[h_j,Y_j^{\rm out}]+\VV_j(\ii[Y,Z]).
\end{equation}
To verify the sign, put $W=W_{[b,j]}$ and $Y^{[b]}=W^\dagger YW$.
Commuting Eq.~\eqref{eq:s2-endpoints} with $Y^{[b]}$ and including the two exterior bonds gives
\[
 \begin{aligned}
 \dot Y^{[b]}={}&\ii[h_j,Y^{[b]}]
 +\ii W^\dagger[Z_j^R,Y]W\\
 &+\ii[h_{b-1}-Z_b,Y^{[b]}].
 \end{aligned}
\]
At $u=0$, $Z^R=Z$ and $L[Z,Y]L=[Y,Z]$ by Eq.~\eqref{eq:zero-block} and $L^2=\id$.
This gives the second term of Eq.~\eqref{eq:s3-half} upon passing through gate $j$.
For the left boundary, decompose $\VV_{j+1}^{[b+1]}(Y)$ into its auxiliary identity component and the residual.
The first acts only on $[b+1,j]$, so it commutes with gate $b$ and both left boundary operators.
The residual tends to zero in norm by Sec.~\ref{sec:s2}.
Taking the normalized auxiliary trace and sending $b\to-\infty$ now gives Eq.~\eqref{eq:s3-half} by Eqs.~\eqref{eq:s7-shell} and \eqref{eq:s1-domain}.

\subsection{Cancellation in the central block}\label{guide:s7-D}

Set $\epsilon_r=\sgn(v_r)$, with $\sgn(0)=0$.
The total magnetization in block $r$ is $r-n/2$.
Since $n$ is even, $F=|r-n/2-S_j^z|$ is a constant minus $\epsilon_r S_j^z$ in each block, including the central block where $F=\id/2$.
Using $S_j^z+LS_j^zL=d_rL$, we find that the insertion for $K_j$ is
\[
 \begin{aligned}
 Z+a(LFL-F)
 &=ac_rL-a\epsilon_r(LS_j^zL-S_j^z)\\
 &=\underbrace{2a\epsilon_r S_j^z}_{K_{\rm c}}
   +\underbrace{a(c_r-\epsilon_r d_r)L}_{K_{\rm rem}} .
 \end{aligned}
\]
Thus $K_j=\VV_j(K_{\rm c}+K_{\rm rem})$ in the limit.
Since $F_{j-1}^{\rm out}$ acts only up to $j-1$, Eqs.~\eqref{eq:s2-AU} and \eqref{eq:s3-half} similarly give
\[
 \begin{aligned}
 V_j&=-\ii[h_j,K_j]-a\VV_j(T_0),\\
 T_0&=\partial_u Z+\ii[F,Z]\\
 &=a\sqrt{g_r}(\epsilon_r c_r-d_r)\sigma_y.
 \end{aligned}
\]
The choice of slope $\epsilon_r$ leaves both $\nl{K_{\rm rem}}$ and $\nl{T_0}$ at most $a/\rho$, since $\cosh v-|\sinh v|=e^{-|v|}$.

In $\symprod{\ii[h_j,K_j]}{S^z_{j+1}}$ the transverse part of $h_j$ drops out because $K_j$ acts trivially on $j+1$ and the transverse spin components anticommute with $S^z_{j+1}$.
The longitudinal part gives $\ii\Delta[S^z_j,K_j]/4$, to which $K_{\rm c}$ contributes zero.
It remains to cancel $\symprod{K_{\rm c}}{j_j}$.

Fix the incoming auxiliary magnetization $h$.
Since $j_j$ flips spin $j$, symmetrization averages the two entries of $K_{\rm c}$ in the blocks of magnetization $h\pm1/2$.
For half-integer $h$ the average is
\[
 \frac a2\big[\sgn(h+\tfrac12)-\sgn(h-\tfrac12)\big]
 =\frac a2\id_{\{|h|=1/2\}} .
\]
Writing $P_*=\id_{\{|S_{\rm A}^z|=1/2\}}$, we thus have
$\symprod{K_{\rm c}}{j_j}=\tfrac a2 P_*j_j$.

This is where the sign in $G$ enters.
Only the central block can exchange opposite signs of the auxiliary magnetization, and there $d_r=0$, $g_r=1$, so $L$ interchanges its two states.
For $h=1/2$ only the spin-down state lies in this block, and for $h=-1/2$ only the spin-up state does.
In either case the diagonal entries of $LGL$ are $1/4$ for spin up and $-1/4$ for spin down.
Consequently
\[
 LGL=P_*S^z_j/2+(\id-P_*)G .
\]
Since $j_j=-\ii[h_j,S^z_j]$, the first term of $a\dot G_j^{\rm out}$ in Eq.~\eqref{eq:s3-half} inserts
$\ii a[h_j,LGL]=-\tfrac a2 P_*j_j$.
This cancels the entire contribution from $K_{\rm c}$.

The remaining insertion is
\begin{equation}\label{eq:s7-contact}
 \begin{aligned}
 E_j=\VV_j\big(&\symprod{K_{\rm rem}}{j_j}+aT_0S^z_{j+1}\\
 &+\tfrac{\ii\Delta}{4}[S^z_j,K_{\rm rem}]+\ii a[G,Z]\big).
 \end{aligned}
\end{equation}
The last commutator is confined to the central block, where $\nl Z=a/\rho$.
All four terms are therefore bounded by $Ca/\rho$ in operator norm.
The first two have zero partial trace over site $j+1$.
The last two end at $j$ and have zero trace there, since $\tr_j Z$ and $G$ are diagonal on the auxiliary spin.
Within each pair, distinct translates are orthogonal by tracing over the rightmost site.

For $E$ in Eq.~(31), sum the reductions of $E_j$ to $[j-\lfloor L/10\rfloor,j+1]$.
Applying Eq.~\eqref{eq:s1-full} to each pair and adding the two norm bounds gives $\limsup_{L\to\infty}\norm E/\sqrt L\le Ca/\rho$.
Both $E_{j,L}$ and the reduction of $E_j$ are odd under physical spin reversal, hence centered.
Their difference vanishes in the limit, so the same equation gives $\norm{\sum_j E_{j,L}-E}=o(\sqrt L)$.
This proves Eq.~(31) and, together with Eq.~(30), the decomposition in Eq.~(17).

\section{Endpoint and remainder bounds before map averaging in Eq.~(17)}\label{sec:s8}

We keep the easy-axis parameters of Sec.~\ref{sec:s7}.
For $R\ge n^2$ we now bound the norms of $B_R$ and $\mathcal D_R$ in Eq.~(17), divided by $\sqrt L$ in the thermodynamic limit, by $Ca\sqrt R$ and $Ca/\sqrt R$, respectively.
The two powers of $R$ come from summing a density over an interval and averaging it over an interval of comparable length.
We first express both operators in terms of these sums.

For $d>0$, $v_R(d)$ is the fraction of integers $R\le r<2R$ for which $d\le r$.
Fix the spin position at $j+1$ and write $\bar O_j=R^{-1}\sum_{r=R}^{2R-1}O_{j-r}$.
For $L>4R$, $B_R$ and $\mathcal D_R$ are the ring sums of $B^{\rm ord}_j$ and $\mathcal T_j(A,S^z)$, respectively, where
\begin{equation}\label{eq:s7-ordered}
 \begin{aligned}
 B^{\rm ord}_j&=\symprod{\Sigma_j+aF_j^{\rm out}}{S^z_{j+1}}+aG_j^{\rm out},\\
 \Sigma_j&=\frac1R\sum_{r=R}^{2R-1}\sum_{d=1}^r A_{j+1-d},\\
 \mathcal T_j(A,S^z)&=\symprod{\bar A_j}{j_j}-\symprod{\bar U_j}{S^z_{j+1}}.
 \end{aligned}
\end{equation}
Here $A_j$ is the density with $\mu$ subtracted, and the terms with $F$ and $G$ give $B_0$ from Sec.~\ref{sec:s7}.
When either density in $\mathcal T_j$ changes, we use its corresponding current.
In the estimates below we work on the infinite chain, taking $L\to\infty$ at fixed $R$ and fixed auxiliary parameters.

We call the auxiliary spin $S$ in Eq.~(16) the source.
In Subsection~\hyperref[guide:s8-A]{A}, we specify the source parameters for the easy-axis upper bound (Type~I) and the lower bound (Type~II).
For both choices, we add a spatial difference to the charge density so that distinct translates become orthogonal.
In Subsection~\hyperref[guide:s8-B]{B}, we bound this correction and obtain estimates for the interval sums.
In Subsection~\hyperref[guide:s8-C]{C}, we apply the Type~I estimates to $B_R$ and $\mathcal D_R$.

\subsection{Source parameters and density correction}\label{guide:s8-A}

We use Type~I for Eqs.~(17) and (18) and Type~II for Eq.~(24),
\begin{equation}\label{eq:source-choices}
 \begin{aligned}
 \text{Type I}\quad &\Delta>1,\quad n\text{ even},\quad n\theta\ge4,\quad u=0,\\
 \text{Type II}\quad &n=\lfloor c_0m\rfloor,\quad m\theta\le1,\quad \lambda=n/2 .
 \end{aligned}
\end{equation}
For Type~I, constants may depend on an upper bound for $\theta$.
We set $m=1/\theta$ only when averaging over maps.
For Type~II we fix $c_0>0$ sufficiently small and take $m$ sufficiently large.
The Type~II estimates apply in both the easy-plane and easy-axis regimes and at isotropy.

For Type~I and any finite interval $I$ we will prove
\begin{equation}\label{eq:s7-interval}
 \norm{\sum_{j\in I}O_j}\le Ca(\sqrt{|I|}+n),
 \qquad O\in\{A,A'\}.
\end{equation}
If $A_j$ had zero partial trace over its rightmost site $j$, distinct translates would be orthogonal, giving the square root in this bound.
We enforce this condition by adding a spatial difference.
Restoring the original density then costs only two endpoint terms.

Write $A_{n,j}(\lambda)$ when specifying the source, and let $L$ denote the local gate in the next calculation.
For a centered diagonal auxiliary matrix $w$, write $w[j]=\VV_{j+1}(w)$ as in Eq.~\eqref{eq:s3-cov} and set
\begin{equation}\label{eq:s5-b}
 \begin{aligned}
 \mathcal Y_n&=n(Z-\mu+L^\dagger wL-w),\\
 b_{n,j}&=\VV_j(\mathcal Y_{n,j})\\
 &=n(A_{n,j}+w[j]-w[j-1]).
 \end{aligned}
\end{equation}
The corrected density is $b_{n,j}/n$.
The factor $n$ simplifies the overlap calculation in Sec.~\ref{sec:s12}.
Since $\VV_j$ acts trivially on site $j$, it suffices to impose
\[
 \frac1n\tr_j\mathcal Y_{n,j}
 =z-\mu+P_{\rm d}w-w=0 .
\]
This is the Poisson equation $(1-P_{\rm d})w=z-\mu$, whose right-hand side has zero auxiliary mean by Eq.~\eqref{eq:s3-z}.
The first line of Eq.~\eqref{eq:s3-gap} and $g_r>0$ for $1\le r<n$ give a unique centered solution at any admissible parameters.
Reflection $l\mapsto n-1-l$ preserves $P_{\rm d}$ and $z$, so $w$ is even under auxiliary spin reversal.

To solve for the differences $\delta_r w=w_r-w_{r-1}$, put $D_0=\Lambda_0$, $D_n=\Lambda_n$, and
\[
 D_r=\Lambda_r+g_r\delta_r w\qquad(1\le r<n).
\]
In each two-state block, the diagonal entries of $L^\dagger wL-w$ are $g_r\delta_r w$ and $-g_r\delta_r w$, since $g_r$ is the exchange probability.
For auxiliary state $l$ the spin-up and spin-down entries of $\mathcal Y_n/n$ are therefore $D_{l+1}-\mu$ and $-D_l-\mu$.
Their sum vanishes precisely when $D_{l+1}-D_l=2\mu$.
Since $\Lambda_n=-\Lambda_0=n\mu$, this gives $D_r=(2r-n)\mu$, or
\begin{equation}\label{eq:s5-poisson}
 g_r\delta_r w=-(\Lambda_r-\Lambda_0)+2r\mu
 \quad(1\le r<n).
\end{equation}
In Sec.~\ref{sec:s12} we use the difference of the same two entries to evaluate the spin trace in Eq.~\eqref{eq:s5-F}.

\subsection{Bounds on interval sums}\label{guide:s8-B}

The factor $g_r$ can be small near the ends of the auxiliary spectrum.
To cancel it explicitly, set $x=r\theta$, $y=(n-r)\theta$.
The addition formula for $f$ gives
\[
 \begin{aligned}
 \Lambda_n-\Lambda_r&=a f(y)f'(x)/\rho^2,\\
 \Lambda_r-\Lambda_0&=a f(x)f'(y)/\rho^2 .
 \end{aligned}
\]
Multiplying the first difference by $r/n$ and subtracting $(n-r)/n$ times the second gives the right-hand side of Eq.~\eqref{eq:s5-poisson}.
Dividing by $g_r=f(x)f(y)/\rho^2$ yields
\[
 \delta_r w=\frac a{n\theta}
 \left[x\frac{f'(x)}{f(x)}-y\frac{f'(y)}{f(y)}\right].
\]
For Type~I, $1\le x\coth x\le1+x$ for $x>0$, and similarly for $y$.
Thus $|\delta_r w|\le a$.
For Type~II, $xf'(x)/f(x)=1+O(x^2)$ uniformly for $0\le x\le c_0$ with the value at zero defined by continuity.
The constant terms cancel, giving $|\delta_r w|\le C(n\theta)^2/n\le C/m$.
At isotropy $w=0$.

Put $h=a$ for Type~I and $h=1/m$ for Type~II.
Since $|\delta_r w|\le Ch$, centering gives $\nl w\le Cnh$.
Within block $r$ the scalar part $w_{r-1}\id$ cancels in $L^\dagger wL-w$, leaving $\delta_r w$ times a difference of two projections.
The scalar end blocks contribute zero.
Also $\nl Z\le Ch$ by Eqs.~\eqref{eq:zero-block} and \eqref{eq:gate-derivatives} for Types~I and II, respectively.
We conclude that
\begin{equation}\label{eq:corrected-bounds}
 \tr_j b_{n,j}=0,\qquad
 \nl{b_{n,j}/n}\le Ch,\qquad \nl w\le Cnh .
\end{equation}
Distinct translates of $b_{n,j}$ are orthogonal by tracing over the rightmost site.
For $I=[k,l]$, Eq.~\eqref{eq:s5-b} now gives
\[
 \begin{aligned}
 \norm{\sum_{j\in I}A_{n,j}}
 &\le\frac{\sqrt{|I|}}n\norm{b_{n,0}}
       +\norm{w[k-1]-w[l]}\\
 &\le Ch(\sqrt{|I|}+n).
 \end{aligned}
\]
For Type~I this proves Eq.~\eqref{eq:s7-interval} for $A$.
Each sequence of reduced rows contracts the norm of the entire interval sum.
Averaging over sequences and centering are also contractions, so Eq.~\eqref{eq:row-inner} gives the same bound for $A'$.

\subsection{Endpoint and remainder bounds}\label{guide:s8-C}

Return to Type~I.
Averaging Eq.~\eqref{eq:s7-interval} over lengths $R\le r<2R$ gives $\norm{\Sigma_j}\le Ca(\sqrt R+n)$.
Since $\nl F\le n/2$, the same bound holds for $\Sigma_j+aF_j^{\rm out}$.
This factor ends at $j$, so its products with $S^z_{j+1}$ are orthogonal across $j$.
Also $\tr_{\rm A}G=0$ and $\nl G\le1/4$, so Eq.~\eqref{eq:s3-cov} gives $\ns{G^{\rm out}}\le Cn$.
In particular the contribution of $B_0$ to the norm per $\sqrt L$ is at most $Can$.

For $R\ge n^2$, dividing the interval bound by $R$ gives $\norm{\bar A_j}\le Ca/\sqrt R$ and likewise for $\bar A'_j$.
To estimate $\bar U_j$, use $\partial_u\mu=0$ in Eq.~\eqref{eq:s2-AU} to write
\[
 \begin{aligned}
 U_j&=U_j^{(1)}+U_j^{(2)},\\
 U_j^{(1)}&=-\ii[h_j,A_j],\\
 U_j^{(2)}&=-a\VV_j(\partial_u Z).
 \end{aligned}
\]
$U_j^{(1)}$ has norm at most $Ca$ by Eq.~\eqref{eq:zero-block} and is traceless on site $j+1$ since $A_j$ ends at $j$ and $\tr_{j+1}h_j=0$.
By the same equation, $U_j^{(2)}$ has norm at most $a^2$ and is traceless on site $j$.
Within each group, distinct translates are orthogonal even on a finite open row.
The $R$ weights $1/R$ thus give $\norm{\bar U_j}\le (Ca+a^2)/\sqrt R$.

Both averaged fields in $\mathcal T_j(A,S^z)$ end before $j+1$.
As $j_j$ and $S^z_{j+1}$ are traceless on this site, distinct translates of $\mathcal T_j(A,S^z)$ are again orthogonal.
Together with the endpoint estimate this gives, for any finitely supported $c$,
\begin{equation}\label{eq:s7-bcost}
 \begin{aligned}
 \norm{\sum_j c_j U_j^{(2)}}&\le a^2\norm c_{\ell^2},\\
 \nq{B^{\rm ord}}&\le Ca(\sqrt R+n),\\
 \nq{\mathcal T(A,S^z)}&\le Ca/\sqrt R \qquad (R\ge n^2).
 \end{aligned}
\end{equation}
Equation~\eqref{eq:s1-full} transfers the last two bounds to the ring sums divided by $\sqrt L$.
For $R\ge n^2$ this proves the two estimates after Eq.~(17).
We use the first line in Sec.~\ref{sec:s9} to control the spectral derivative term under map averaging.

\section{Weighted sums of both currents for Eqs.~(18) and (24c)}\label{sec:s9}

In Sec.~\ref{sec:s5}, we showed that the map average in Eq.~(29) suppresses weighted sums of the spin current,
\[
 \|\hat j'\|_{\sup}\le \frac{C_\sigma}{m^{1-\sigma}}.
\]
For Eqs.~(18) and (24c), we also need to suppress the charge current. We show that the same average gives
\[
 \|\hat U'\|_{\sup}\le \frac{C_\sigma}{m^{2-\sigma}}
\]
for either source in Eq.~\eqref{eq:source-choices}.
Here we fix $0<\sigma<1/4$ and take $m$ sufficiently large, with $m=1/\theta$ for Type~I.

In Subsection \hyperref[guide:s9-A]{A}, we express $mU_j$ as a linear combination of the three bond operators $I_j^\alpha$ studied in Sec.~\ref{sec:s4}, plus a spectral derivative term.
The coefficients are themselves operators, so moving them outside the average introduces an error. In Subsection \hyperref[guide:s9-B]{B}, we bound this error for a single averaging row. In Subsection \hyperref[guide:s9-C]{C}, we control the accumulated error and use the results of Sec.~\ref{sec:s4} to bound the averaged first term on a single bond. Finally, in Subsection \hyperref[guide:s9-D]{D}, we estimate the spectral derivative term and then apply the weighted sum bound of Sec.~\ref{sec:s5} to the first term.

\subsection{Decomposition of the charge current}\label{guide:s9-A}

We first isolate the part of the charge current that acts on site $j+1$. We work with the open auxiliary row in Eq.~\eqref{eq:s2-AU}, retaining the source spin, and omit the superscript $[1]$ on $U_j$.
Recall that
\[
 U_j=\VV_j^{[1]}\!\left(
 -\ii[h_j,Z_j]-a\partial_u(Z_j-\mu\id)
 \right).
\]
Expanding $Z_j$ in the spin operators at site $j$,
\[
 Z_j=z\otimes\id+
 \sum_{\alpha=x,y,z}Z^\alpha S_j^\alpha,
\]
and using $I_j^\alpha=-\ii[h_j,S_j^\alpha]$, we obtain
\begin{equation}\label{eq:s4-split}
\begin{aligned}
mU_j&=\sum_\alpha g_j^\alpha I_j^\alpha
+mU_j^{(2)},\\
g_j^\alpha&=m\VV_j^{[1]}(Z^\alpha),\\
U_j^{(2)}&=-a\VV_j^{[1]}
\bigl(\partial_u(Z_j-\mu\id)\bigr).
\end{aligned}
\end{equation}
The coefficients $g_j^\alpha$ act only on the source spin and sites to the left of $j$, while $U_j^{(2)}$ acts trivially on site $j+1$.

Write $F_j=mU_j^{(1)}=\sum_\alpha g_j^\alpha I_j^\alpha$ for the first term in Eq.~\eqref{eq:s4-split}.
Since the coefficients have the support required in Sec.~\ref{sec:s5}, we can apply the weighted sum bound~\eqref{eq:weighted-parts} once we establish the single-bond bound~\eqref{eq:weighted-input} for $F_j$.

For each component, set $g=g_j^\alpha$ and $I=I_j^\alpha$.
For $\mathcal A=\mathcal A_k\cdots\mathcal A_r$ with $1\le k\le r$, the triangle inequality gives
\[
\begin{aligned}
\|\mathcal A[gI]\|
&\le \|g\|_{\rm op}\|\mathcal A[I]\|\\
&\quad+\|\mathcal A[gI]-g\mathcal A[I]\|.
\end{aligned}
\]
Equation~\eqref{eq:s4-group} already bounds $\|\mathcal A[I]\|$. We therefore need a uniform bound on $\|g\|_{\rm op}$ and an estimate of the error in moving $g$ outside the average.

Although $g$ commutes with $I$, it need not commute with the product of gates in an averaging row, since these gates also act on sites to the left of $j$. In Subsection B, we show that $\|g\|_{\rm op}\le C$ and that, for a single reduced row $R_s$ and any input $Y$,
\begin{equation}\label{eq:s4-move}
\|R_s[gY]-gR_s[Y]\|
 \le \frac{Cs}{m}\|Y\|+o(1)\|Y\|_{\rm op}.
\end{equation}
Each row uses a fresh auxiliary spin of size $s$. As in Sec.~\ref{sec:s4}, $o(1)$ vanishes as both ends of the row recede from the bond at fixed parameters.
The factor $\|Y\|$ in the first term allows us to exploit the reduction in Hilbert--Schmidt norm achieved by the preceding averages.

\subsection{Effect of exchanging the auxiliary spins}\label{guide:s9-B}

\textit{Moving the coefficient outside the average.}---To prove Eq.~\eqref{eq:s4-move}, we first examine how the coefficient $g$ changes under conjugation by a single averaging row.
Let $\mathrm{A1}$ denote the source spin of size $S$ and $\mathrm{A2}$ the new auxiliary spin of size $s=s_i$.
For either source in Eq.~\eqref{eq:source-choices}, $S\ge cm$ for sufficiently large $m$.
Since $s_r/m\to0$ by Eq.~\eqref{eq:s4-params}, we have $s\le S$.
In the easy-plane regime, we also have $n\theta\le c_0$.
Thus we can use the exchange relation~\eqref{eq:s3-exchange}.

Let $V$ be the full product of gates in the averaging row.
Since $g$ and the input $Y$ act trivially on the new auxiliary spin $\mathrm{A2}$, we have
\[
\begin{aligned}
&R_s[gY]-gR_s[Y]\\
&\quad=\tr_{\mathrm{A2}}
 \big[(V^\dagger gV-g)V^\dagger YV\big].
\end{aligned}
\]
Thus we need to estimate $V^\dagger gV-g$.

Let $W_S$ and $W_s$ denote the products of gates in the source and averaging rows, respectively, on the interval $[1,j-1]$.
Setting $Z_*=mZ^\alpha$, we have $g=W_S^\dagger Z_*W_S$.
The gates at and to the right of $j$ in the averaging row commute with $g$, while $W_s$ commutes with $Z_*$ since $Z_*$ acts only on $\mathrm{A1}$. Hence
\[
\begin{aligned}
V^\dagger gV&=(W_SW_s)^\dagger Z_*(W_SW_s),\\
g&=(W_sW_S)^\dagger Z_*(W_sW_S).
\end{aligned}
\]
The two expressions differ only in the order of the rows.

By Eq.~\eqref{eq:s3-exchange}, the unitary exchange matrix $G=G(-\ii u)$, or $G(-\ii\lambda)$ at isotropy, satisfies
\[
 GW_SW_s=W_sW_SG.
\]
Writing $P=W_SW_s$, we therefore obtain
\[
 P^\dagger G^\dagger Z_*GP=G^\dagger gG.
\]
With $\delta_G X=G^\dagger XG-X$, this gives
\[
 V^\dagger gV-g=\delta_G g-P^\dagger(\delta_G Z_*)P.
\]

We estimate the two terms separately. For the first, let
\[
 g_{\rm phys}=\id_{\mathrm{A1}}\otimes\tr_{\mathrm{A1}}g.
\]
The local approximation in Sec.~\ref{sec:s3}.A with $p=j-1$ gives
\[
 \norm{g-g_{\rm phys}}\le C_*e^{-c_*(j-1)}\norm{Z_*}.
\]
Since $G$ acts only on the auxiliary spins, it commutes with $g_{\rm phys}$. Hence
\[
 \norm{\delta_G g}\le 2\norm{g-g_{\rm phys}}=o(1)
\]
as the left end of the row recedes at fixed parameters.
The rate of convergence may depend on $n$.

For the second term, we prove below the uniform local bounds
\begin{equation}\label{eq:s4-local}
 \nl{mZ_j}\le C,\qquad
 \nl{\delta_G(mZ_j)}\le\frac{Cs}{m}.
\end{equation}
Since $Z^\alpha=4\tr_j(Z_jS_j^\alpha)$ and $G$ acts trivially on site $j$, Eq.~\eqref{eq:s4-local} gives
\[
 \nl g=\nl{Z_*}\le C,\qquad
 \nl{\delta_G Z_*}\le\frac{Cs}{m}.
\]
Using the contraction of the normalized partial trace in Hilbert--Schmidt norm and the unitarity of $P$ and $V$, we obtain
\[
\begin{aligned}
\norm{R_s[gY]-gR_s[Y]}
&\le\nl{\delta_G Z_*}\norm Y\\
&\quad+\norm{\delta_G g}\nl Y,
\end{aligned}
\]
which proves Eq.~\eqref{eq:s4-move} given Eq.~\eqref{eq:s4-local}.

\textit{Local exchange estimate.}---We now prove Eq.~\eqref{eq:s4-local}.
Recall from Sec.~\ref{sec:s6} that $Z_j=\ii aL^\dagger\partial_u L$, where $L$ is the source gate at site $j$.
We therefore need to control the changes in both the gate and its spectral derivative under conjugation by $G$.

The exchange relation~\eqref{eq:s3-exchange} holds for any value of the spectral variable $z$ at fixed $\zeta=-\ii u$.
We can thus vary the spectral arguments of both gates by the same amount while keeping $G$ fixed.
If the numerator of the smaller gate were a nonzero scalar multiple of the identity, Eq.~\eqref{eq:s3-exchange} would imply that $G$ commutes with the source gate at the corresponding spectral argument.
This suggests estimating the deviation of the smaller gate numerator from a scalar operator.

For $\theta>0$, both the shifts of the arguments in the diagonal entries of $\mathsf L_s(z)$ and the off-diagonal entries are $O(s\theta)$.
To obtain the factor $s/m$ in Eq.~\eqref{eq:s4-local}, we divide this numerator by
\[
 \tau=m\theta\le1
\]
and use the same scale for the common spectral shift, setting $z=\tau x$. Write
\[
\begin{aligned}
 X(x)&=\frac{\mathsf L_S(\tau x-\ii u)}{\rho},\\
 \frac{\mathsf L_s(\tau x)}{\tau}
 &=\phi(x)\id+E(x),\\
 \phi(x)&=\frac{f(\tau x)}{\tau}.
\end{aligned}
\]
Here $\rho$ is the normalization of the source gate in Eq.~(28) and is held fixed as $x$ varies.
Thus $X(0)=L$. In this calculation, primes denote differentiation with respect to $x$. Since
\[
 \partial_u L=-\frac{\ii}{\tau}X'(0)-(\partial_u\log\rho)L,
\]
we have
\[
 mZ_j=\frac{a}{\theta}X(0)^\dagger X'(0)
 -\ii ma(\partial_u\log\rho)\id.
\]
The last term is invariant under conjugation by $G$.

Substituting the expressions for the two gate numerators into Eq.~\eqref{eq:s3-exchange}, we find
\[
\begin{aligned}
 \phi(x)\delta_G X(x)
 &=X(x)E(x)-G^\dagger E(x)X(x)G\\
 &\equiv D(x).
\end{aligned}
\]
Since $\phi(0)=0$, we cannot divide by $\phi(x)$ at $x=0$.
Instead, using $\phi'(0)=1$ and $\phi''(0)=0$, we differentiate once and twice at $x=0$ to obtain
\begin{equation}\label{eq:s3-lower}
\begin{aligned}
 \delta_G X(0)&=D'(0),\\
 \delta_G X'(0)&=\tfrac12 D''(0).
\end{aligned}
\end{equation}
To bound these changes, it suffices to show that, for $k=0,1,2$,
\[
 \nl{E^{(k)}(0)}\le\frac{Cs}{m},\qquad
 \nl{X^{(k)}(0)}\le C.
\]

For the smaller spin, the diagonal entries of $E(x)$ are
\[
 \frac{f(\tau x+t_\pm)-f(\tau x)}{\tau},
 \qquad t_\pm=\theta\big(\tfrac12\pm S_{\mathrm{A2}}^z\big).
\]
Since $\nl{t_\pm}\le(s+1/2)\theta$ and $s\theta\le s_r/m\to0$, their $k$th derivatives at $x=0$ satisfy
\[
\begin{aligned}
 &\tau^{k-1}\nl{f^{(k)}(t_\pm)-f^{(k)}(0)\id}\\
 &\qquad\le C\tau^{k-1}s\theta\le\frac{Cs}{m}.
\end{aligned}
\]
The off-diagonal entries of $E(x)$ are independent of $x$ and have norm at most $Cs\theta/\tau=Cs/m$ by Eq.~(28).
This proves the bounds on $E$.

For the source, $X(0)$ is unitary, and only the diagonal entries of $X(x)$ depend on $x$.
For Type~I, $\tau=1$, $u=0$, and
\[
 \rho=\sinh(n\theta/2),\qquad \partial_u\rho=0.
\]
The first two derivatives of the numerator at $x=0$ have norms at most $\cosh(n\theta/2)$.
Since $n\theta\ge4$,
\[
 \frac{\cosh(n\theta/2)}{\rho}\le\coth 2.
\]

For Type~II, $n=\lfloor c_0m\rfloor$, $n\theta\le c_0$, and $u=n\theta/2$, so
\[
 c\tau\le\rho\le C\tau,\qquad
 |\partial_u\rho|\le C.
\]
The first two derivatives of the numerator of $X(x)$ at $x=0$ have norms at most $C\tau$ and $C\tau^2$, respectively.
Dividing by $\rho$ gives the desired bounds.
Thus the bounds on $X$ are uniform in $n$ for both sources.

By the product rule, every term in $D'(0)$ and $D''(0)$ contains one factor $E^{(k)}(0)$.
Equation~\eqref{eq:s3-lower} therefore gives
\[
 \nl{\delta_G X(0)}+\nl{\delta_G X'(0)}
 \le\frac{Cs}{m}.
\]
For the product in $mZ_j$, unitarity of $G$ gives, at $x=0$,
\[
 \nl{\delta_G(X^\dagger X')}
 \le \nl{\delta_G X}\nl{X'}+\nl X\nl{\delta_G X'}.
\]
Since $a/\theta$ and $ma\,\partial_u\log\rho$ are bounded, the expression for $mZ_j$ now gives Eq.~\eqref{eq:s4-local}.
The isotropic case follows by taking $\theta\to0$ at fixed $m,n,s$ and $\lambda=u/\theta$, as in Sec.~\ref{sec:s4}.F.

\subsection{Average on a single bond}\label{guide:s9-C}

We now verify Eq.~\eqref{eq:weighted-input} for $F_j=mU_j^{(1)}$.
As in Sec.~\ref{sec:s5}, set $F_{r+1,j}=F_j$ and
\[
 F_{k,j}=\mathcal A_k\cdots\mathcal A_r[F_j]
 \qquad (1\le k\le r).
\]
For $k=r+1$ the bound follows from $\nl{g_j^\alpha}\le C$ in Subsection B and the bounded norms of the three $I_j^\alpha$.

Fix $k\le r$. The error factor $s/m$ in Eq.~\eqref{eq:s4-move} grows with $s$.
We therefore apply the averages in increasing order of spin size, so that the input norm multiplying this factor is already small when we reach the larger spins.
This gives the same $F_{k,j}$ since the reduced maps commute, as shown in Sec.~\ref{sec:s4}.B. They still commute when extended by the identity on the source spin.

For each $g=g_j^\alpha$ and $I=I_j^\alpha$, let
\[
 Y_k=I,\qquad Y_{i+1}=\mathcal A_i[Y_i]
 \quad(k\le i\le r).
\]
For $k<i\le r+1$, the bound for the consecutive averages from $k$ to $i-1$ in Eq.~\eqref{eq:s4-group} gives
\[
 \norm{Y_i}\le C_\sigma q^{-(i-k)}+o(1).
\]
This also holds for $i=k$ since $Y_k=I$.

To move $g$ past one average $\mathcal A_i$, first consider $v=db_i$ applications of $R=R_{s_i}$.
Telescoping gives
\[
\begin{aligned}
 &R^v[gY_i]-gR^v[Y_i]\\
 &\quad=\sum_{h=0}^{v-1}R^{v-1-h}
 \big[R[gR^h[Y_i]]-gR^{h+1}[Y_i]\big].
\end{aligned}
\]
Apply Eq.~\eqref{eq:s4-move} to the input $R^h[Y_i]$.
Each row contracts both norms, so this input has Hilbert--Schmidt norm at most $\norm{Y_i}$ and operator norm at most $\nl I$.
Averaging over $v=0,d,\ldots,d(N-1)$ gives, with $B_i=dNs_i/m$,
\[
 \norm{\mathcal A_i[gY_i]-gY_{i+1}}
 \le CB_i\norm{Y_i}+o(1).
\]
The $o(1)$ term still vanishes because $dN$ is fixed when the row ends recede.

Let $\ep_i$ be the norm of the error in moving $g$ outside the averages already applied, so $\ep_k=0$ and
\[
 \ep_{i+1}=\norm{\mathcal A_i\cdots\mathcal A_k[gI]-gY_{i+1}}.
\]
By contraction, the earlier error contributes at most $\ep_i$.
Thus
\[
 \ep_{i+1}\le\ep_i+C_\sigma B_i q^{-(i-k)}+o(1).
\]
Using $\norm{gY_{r+1}}\le\nl g\norm{Y_{r+1}}$, adding $\ep_{r+1}$, and summing over the three components, we obtain
\begin{equation}\label{eq:s4-single}
\begin{aligned}
 \norm{F_{k,j}}
 &\le C_\sigma\left(q^{-(r-k+1)}
 +\sum_{i=k}^r B_i q^{-(i-k)}\right)\\
 &\quad+o(1)\\
 &\le C'_\sigma q^{-(r-k+1)}+o(1).
\end{aligned}
\end{equation}
Indeed, $N\le q^2$, $s_i\le 2q^{i+3+i/r}$ and $m=q^{r+8}$ by Eq.~\eqref{eq:s4-params}, so
\[
 \frac{B_i q^{-(i-k)}}{q^{-(r-k+1)}}
 \le 2d q^{-2+i/r}\le 2d/q.
\]
Since $r$ is fixed by $\sigma$, the accumulated error relative to the scale $q^{-(r-k+1)}$ is $O_\sigma(d/q)$ after the row ends recede.
This tends to zero as $m\to\infty$.

\subsection{Weighted sums over bonds}\label{guide:s9-D}

\textit{Spectral derivative term.}---We first bound the spectral derivative term in Eq.~\eqref{eq:s4-split} before averaging.
For either source and any finitely supported $c$, we show that
\begin{equation}\label{eq:s4-remainder}
 \norm{\sum_j c_j U_j^{(2)}}\le\frac{C}{m^2}\norm c_{\ell^2}.
\end{equation}
Here we take the limit as both ends of the rows recede from the support of $c$ at fixed parameters. In this limit $\VV_j^{[1]}$ becomes $\VV_j$ as in Sec.~\ref{sec:s3}.A.
For Type~I, $\partial_u\mu=0$ at $u=0$, so the first line of Eq.~\eqref{eq:s7-bcost} applies and $a^2\le C/m^2$.

For Type~II, we also need a bound on weighted sums of the density $A_j$ for Eq.~(24c).
We treat the two insertions in Eqs.~\eqref{eq:s2-AU} and \eqref{eq:s4-split} together.
Let $B$ be either $Z_j-\mu\id$ or $-a\partial_u(Z_j-\mu\id)$.
The derivative acts only on the insertion.
Writing $D=\tr_j B$, we split
\[
 \VV_j(B)=\VV_j(B-D\otimes\id)+D[j-1],
\]
where $D[j-1]=\VV_j(D)$ as in Sec.~\ref{sec:s3}.C.
The first term ends at site $j$ and has zero trace there because the gates in $\VV_j$ act only to its left and on the auxiliary spin.
Its translates are therefore orthogonal.
The second term comes from a centered diagonal auxiliary operator. Since $n\theta\le c_0$ and $\lambda=n/2$ for Type~II, we can use Eq.~\eqref{eq:s3-cov}.
Together these facts give
\[
\begin{aligned}
 &\norm{\sum_j c_j\VV_j(B)}\\
 &\quad\le\big(\norm{B-D\otimes\id}+Cn\norm D\big)
 \norm c_{\ell^2}.
\end{aligned}
\]

Since $n=\lfloor c_0m\rfloor$, Eq.~\eqref{eq:gate-derivatives} bounds the first norm on the right by $C/m$ for the density and $C/m^2$ for the derivative term.
To compensate for the factor $n$ in the second term, we need an extra power of $1/m$ in each bound on $D$.

For the density, $D=z-\mu\id$ with $z=\tr_j Z_j$, and $\nl{z-\mu\id}\le C/m^2$ by Eq.~\eqref{eq:s3-z}.
For the derivative term, only the factor $\rho^{-2}$ in that equation depends on $u$ when $\theta>0$. Thus
\[
\begin{aligned}
 D&=-a\partial_u(z-\mu\id)\\
  &=2a(\partial_u\log\rho)(z-\mu\id).
\end{aligned}
\]
The estimates on $\rho$ and $\partial_u\rho$ in Subsection B give $a|\partial_u\log\rho|\le C/m$, so $\nl D\le C/m^3$.
At isotropy $z=\mu\id$ for all $\lambda$, and both diagonal contributions vanish.
This proves Eq.~\eqref{eq:s4-remainder} for Type~II and gives, for this source,
\begin{equation}\label{eq:s8-density}
 \norm{\sum_j c_j A_j}\le\frac C m\norm c_{\ell^2}.
\end{equation}
Both bounds are preserved by averaging, since the same reduced maps act on the entire sum.

\textit{Combining the two terms.}---We write a prime for the full average of reduced maps on the open rows and take upper limits as the row ends recede.
On a single bond, the sum in Eq.~\eqref{eq:s4-single} with $k=1$ bounds the error in moving the coefficients outside the average.
Adding the derivative term using Eq.~\eqref{eq:s4-remainder} gives the estimate used in the End Matter,
\[
\begin{aligned}
 &\limsup\Big\|mU'_j-\sum_\alpha g_j^\alpha (I_j^\alpha)'\Big\|\\
 &\quad\le C_\sigma\big[(d/q)q^{-r}+m^{-1}\big]
 =o(M^{-1/2}),
\end{aligned}
\]
since $M^{-1/2}\sim q^{-r}$, $d/q\to0$, and $m^{-1}=q^{-r-8}$.

For a general weighted sum, adding the single-bond errors would give a bound proportional to $\sum_j|c_j|$.
Instead, Eq.~\eqref{eq:s4-single} for $1\le k\le r$ and the bound for $k=r+1$ at the start of Subsection~C together verify Eq.~\eqref{eq:weighted-input} for $F_j=mU_j^{(1)}$.
We can therefore apply Eq.~\eqref{eq:weighted-parts} directly to this term.
As in Sec.~\ref{sec:s5}, we group contributions by the step at which they first act trivially on site $j+1$ and use the same averages in decreasing order of spin size.
The factor $1/s_i$ in Eq.~\eqref{eq:s4-loss} is then smallest at the first step, when the input norm is largest.

The part of $F_{1,j}$ traceless at site $j+1$ contributes at most $C_\sigma q^{-r}\norm c_{\ell^2}$ to the norm of the weighted sum by the first line of Eq.~\eqref{eq:weighted-parts}.
The derivative term acts trivially on $j+1$ throughout, so it contributes only to the $Q_j$ part.
The second line of Eq.~\eqref{eq:weighted-parts} and Eq.~\eqref{eq:s4-remainder} thus give
\[
\begin{aligned}
 &\limsup\Big\|\sum_j c_j Q_j[mU'_j]\Big\|\\
 &\quad\le C_\sigma\big[(d/q)q^{-r}+m^{-1}\big]\norm c_{\ell^2}\\
 &\quad=o(M^{-1/2})\norm c_{\ell^2}.
\end{aligned}
\]

For each fixed $c$, we apply Eq.~\eqref{eq:row-inner} to the finitely many inner products in the squared norm of the full sum.
This transfers the bound to the periodic fields in the thermodynamic limit.
Subtracting the exact trace after averaging is an orthogonal projection and cannot increase the norm.
We now take the supremum over finitely supported $c$ with $\norm c_{\ell^2}=1$.
Combining the result with the spin current bound of Sec.~\ref{sec:s5} and using $q^{-r}\le m^{-1+\sigma}$, we obtain
\begin{equation}\label{eq:s4-mix}
 \max\{\ns{\hat j'},m\ns{\hat U'}\}\le C_\sigma m^{-1+\sigma}.
\end{equation}
Thus the same average gives the powers $m^{-1+\sigma}$ for the spin current and $m^{-2+\sigma}$ for the charge current, uniformly in the source dimension $n$ allowed by Eq.~\eqref{eq:source-choices}.

\section{Effect of map averaging on the easy-axis bound [Eq.~(18)]}\label{sec:s10}

To use the bounds on both currents in Eq.~\eqref{eq:s4-mix}, we apply the same map average separately to each density and current in $\hat{\mathcal D}_R$ [Eq.~(17)].
The averaged spin density and spin current can extend arbitrarily far to the left. To keep them separated from the charge operators, we use the same local approximation to the stored magnetization in both.
We show that the resulting change in $\hat{\mathcal D}_R$ is a time derivative up to an error of norm $o(\sqrt L)$. We can then absorb this derivative into $-\dot{\hat B}_R$.

We first note that averaging and centering preserve both continuity equations.
On the finite ring, each map commutes with time evolution, and translation invariance ensures that the centering constants cancel in spatial differences.
Thus, for either source in Eq.~\eqref{eq:source-choices},
\begin{equation}\label{eq:averaged-continuity}
 \dot O'_j=X'_{j-1}-X'_j,\qquad
 (O,X)=(\delta\hat A,\hat U),(\hat S^z,\hat j).
\end{equation}

For Eq.~(18) we take the Type~I source, with $m=1/\theta$ sufficiently large and $t\ge m^3$.
Since $a=\tfrac12\sinh\theta\asymp1/m$ and $R\ge n^2$, Eq.~\eqref{eq:s7-bcost} gives bounds of order $\sqrt R/m$ and $1/(m\sqrt R)$ for the endpoint term and the remainder, respectively, after division by $\sqrt L$ in the thermodynamic limit.
Each of the two products in $\hat{\mathcal D}_R$ contains one current, so Eq.~\eqref{eq:s4-mix} suggests a gain of $m^{1-\sigma}$ in both.
We show that this gain can be achieved while retaining the order of the endpoint bound.
For $0<\sigma<1/4$ and $R$ as specified before Eq.~(18), we prove
\[
\begin{aligned}
\limsup_{L\to\infty}
\frac{\|\widetilde B_R\|}{\sqrt L}
&\le\frac{C_\sigma\sqrt R}{m},\\
\limsup_{L\to\infty}
\frac{\|\widetilde{\mathcal D}_R\|}{\sqrt L}
&\le\frac{C_\sigma}{m^{2-\sigma}\sqrt R}.
\end{aligned}
\]

To find the correction to $\hat B_R$, we first examine how map averaging changes the two densities.
In the thermodynamic limit of Eq.~\eqref{eq:row-inner} at fixed parameters, we will show that
\begin{equation}\label{eq:s3-pair}
 \begin{aligned}
 \hat A'_\ell&=\delta\hat A_\ell+\hat C_\ell-\hat C_{\ell-1},
 &\hat U'_\ell&=\hat U_\ell-\dot{\hat C}_\ell,\\
 (\hat S_\ell^z)'&=\hat S_\ell^z+\hat m_{\ell-1}-\hat m_\ell,
 &\hat j'_\ell&=\hat j_\ell+\dot{\hat m}_\ell.
 \end{aligned}
\end{equation}
Here $\hat A'_\ell=(\delta\hat A_\ell)'$.
The corrections $\hat C_\ell$ and $\hat m_\ell$ are centered, act only on sites at or to the left of $\ell$, and have exponentially decaying left tails at fixed parameters.
For example, the change in the charge on $[x,y]$ is just $\hat C_y-\hat C_{x-1}$.

In Subsection~\hyperref[guide:s10-A]{A}, we deduce the current identities in Eq.~\eqref{eq:s3-pair} from the density identities, then truncate the stored magnetization and derive the correction to $\hat B_R$.
We prove the density identities and the localization of the corrections for spin in Subsection~\hyperref[guide:s10-B]{B} and for charge in Subsection~\hyperref[guide:s10-C]{C}.
We bound the truncation error in Subsection~\hyperref[guide:s10-D]{D}. In Subsection~\hyperref[guide:s10-E]{E}, we estimate products of separated factors and obtain Eq.~(18).

\subsection{Current identities and the change in the remainder}\label{guide:s10-A}

Given the density identities and this localization, both current identities follow from the continuity equations.
For either pair in Eq.~\eqref{eq:averaged-continuity}, write
\[
 O'_\ell-O_\ell=P_{\ell-1}-P_\ell
\]
with $P_\ell=-\hat C_\ell$ for charge and $P_\ell=\hat m_\ell$ for spin.
Equations~\eqref{eq:s7-shell} and~\eqref{eq:s1-domain} allow us to pass to the limit in the continuity equations and to differentiate the density identities.
Subtracting the original continuity equation from the averaged one gives
\[
 \dot P_{\ell-1}-\dot P_\ell
 = (X'_{\ell-1}-X_{\ell-1})-(X'_\ell-X_\ell).
\]
Thus $Y_\ell=X'_\ell-X_\ell-\dot P_\ell$ is independent of $\ell$.
It is centered because both currents are centered in the limit and a commutator has zero trace.
The polynomial cost of differentiation in Eq.~\eqref{eq:s1-domain} preserves the exponential decay of the tails.
As in Sec.~\ref{sec:s3}.B, the inner product of distant translates tends to zero. Hence
\[
 \norm{Y_\ell}^2=(Y_\ell,Y_{\ell+r})\longrightarrow 0
 \qquad(r\to\infty),
\]
which gives $X'_\ell-X_\ell=\dot P_\ell$.

Below we omit hats and write $A_j=\delta\hat A_j$.

With $\bar O_j=R^{-1}\sum_{r=R}^{2R-1}O_{j-r}$, the remainder in Eq.~\eqref{eq:s7-ordered} is the sum of
\[
 \mathcal T_j(A,S^z)=
 \symprod{\bar A_j}{j_j}-\symprod{\bar U_j}{S^z_{j+1}}.
\]

The spatial average places the charge factors to the left of the spin factors.
After map averaging, however, the spin factors can extend arbitrarily far to the left.
To keep the factors apart, set
\[
 w_*=\lceil C_\sigma m^2\log^4(2t)\rceil
\]
and choose the constant in the lower bound on $R$ before Eq.~(18) large enough that $R\ge10w_*+n^2$.

In Eq.~\eqref{eq:s3-pair} we replace only $m_j$ by its normalized partial trace $p_j$ onto $[j-w_*,j]$.
We use this local operator also on sufficiently large rings.
Using the same $p_j$ in
\[
 \widetilde S^z_j=S^z_j+p_{j-1}-p_j,\qquad
 \widetilde j_j=j_j+\dot p_j
\]
preserves $\dot{\widetilde S}{}^z_j=\widetilde j_{j-1}-\widetilde j_j$ exactly.
This identity holds for any $p_j$. We need the accuracy of the truncation only for the norm bounds.

We change one density and its current at a time.
In the limit of Eq.~\eqref{eq:row-inner}, the left factors end at or before $j-R+1$, since the charge density at $k$ ends by $k$ and its current by $k+1$.
The right factors in $\mathcal T_j$ lie in $[j-w_*-1,j+1]$, even after differentiating $p_j$.
The two factors in each product therefore commute.
Using $\dot S^z_{j+1}=j_j-j_{j+1}$ for the first change and $\dot{\bar A}'_j=\bar U'_{j-1}-\bar U'_j$ for the second, we obtain at time $v=0$
\begin{align*}
 &\mathcal T_j(A',S^z)-\mathcal T_j(A,S^z)\\
 &\quad=(\bar C_j-\bar C_{j-1})j_j+\dot{\bar C}_j S^z_{j+1}\\
 &\quad=\partial_v(\bar C_j S^z_{j+1})+\bar C_j j_{j+1}-\bar C_{j-1}j_j,\\
 &\mathcal T_j(A',\widetilde S^z)-\mathcal T_j(A',S^z)\\
 &\quad=\bar A'_j\dot p_j-\bar U'_j(p_j-p_{j+1})\\
 &\quad=\partial_v(\bar A'_j p_j)-\bar U'_{j-1}p_j+\bar U'_j p_{j+1}.
\end{align*}

In each difference the two terms following the time derivative are translates with opposite signs.
On the ring we restore the symmetrized products and represent $C_j$ by its reduction to $[j-\lfloor L/10\rfloor,j]$ as in Sec.~\ref{sec:s7}.
The spatial differences cancel in the sum over $j$.
The separated products have zero trace in the limit because the right factors are centered.
For fixed parameters their traces on the ring are exponentially small by Eq.~\eqref{eq:s7-shell}.
The comparison in Sec.~\ref{sec:s7} also applies to the time derivatives.
Thus, writing $\widetilde{\mathcal D}_R=\sum_j\mathcal T_j(A',\widetilde S^z)$, we obtain from Eq.~\eqref{eq:s1-full}
\begin{equation}\label{eq:s7-changed}
 \begin{aligned}
 \widetilde{\mathcal D}_R-\mathcal D_R&=\dot X_R+o(\sqrt L),\\
 X_R&=\frac12\sum_j\bigl(\{\bar C_j,S^z_{j+1}\}
                    +\{\bar A'_j,p_j\}\bigr).
 \end{aligned}
\end{equation}

Since $\mathcal D_R$ enters Eq.~(17) with a minus sign,
\[
 -\dot B_R-\mathcal D_R
 =-\partial_v(B_R-X_R)-\widetilde{\mathcal D}_R+o(\sqrt L).
\]
We therefore set $\widetilde B_R=B_R-X_R$.

\subsection{Change in the spin density}\label{guide:s10-B}

Consider one averaging row of spin $s$ at zero rapidity.
By Eq.~(8), the change in the magnetization at site $j$ equals the incoming auxiliary magnetization minus the outgoing one,
\[
 L_j^\dagger S_j^z L_j-S_j^z
 =S_{\rm A}^z-L_j^\dagger S_{\rm A}^z L_j .
\]
Conjugate by the preceding gates and trace out the auxiliary spin.
The incoming and outgoing terms now give the stored magnetizations through sites $j-1$ and $j$, respectively.
Writing $R_s$ for the limiting reduced map of Sec.~\ref{sec:s3}, we obtain
\begin{equation}\label{eq:s3-X}
 R_s[S_j^z]=S_j^z+m^{(s)}_{j-1}-m^{(s)}_j .
\end{equation}

Each subsequent row acts on both terms of the difference.
Thus iteration followed by averaging gives the spin density in Eq.~\eqref{eq:s3-pair} with the recursion after Eq.~(12).
The auxiliary insertion $S_{\rm A}^z$ has zero trace, and each reduced row preserves the trace and cannot extend the support to the right.
By Eq.~\eqref{eq:s7-shell}, $m_j$ has an exponentially decaying left tail at fixed parameters.
The spin current identity also follows directly by taking $L\to\infty$ in Eq.~\eqref{eq:iterated-error}.

\subsection{Change in the charge density}\label{guide:s10-C}

The charge density comes from differentiating the source row.
When we exchange this row with an averaging row, the derivative also acts on the exchange matrices at the two ends of the interval.
We need a bound on these contributions independent of the source dimension $n$.
We obtain it by expressing the gauge transformation in terms of the smaller auxiliary spin.

Let $\mathrm{A1}$ carry spin $S$ and $\mathrm{A2}$ spin $s$.
Put $\delta=S-s$.
Since $n=2S+1$, $n\theta\ge4$ and $s\le s_r=o(m)$ by Eq.~\eqref{eq:s4-params}, we have $\delta\theta\ge1$ for sufficiently large $m$.
Write $\mathsf R=R^{s,S}$ for the ungauged matrix used to construct $G$ in Eq.~\eqref{eq:s3-exchange}.
With $q_{\rm def}=e^{-\theta}$, Eqs.~\href{https://arxiv.org/pdf/hep-th/0312012\#page=3}{(8) and (9)} of Ref.~\cite{BD} give
\begin{equation}\label{eq:s3-spectral}
 \mathsf R(\ii\zeta/\theta)\mathsf R(0)^{-1}
 =\sum_{J=\delta}^{S+s}P_J\prod_{k=\delta+1}^J
 \frac{\sinh(k\theta+\zeta)}{\sinh(k\theta-\zeta)} .
\end{equation}

For real $q_{\rm def}$, the projections $P_J$ onto total $q_{\rm def}$-spin $J$ are orthogonal (Ref.~\cite{BD}, Appendix~A, before \href{https://arxiv.org/pdf/hep-th/0312012\#page=25}{Eq.~(161)}).
At $\zeta=0$ each product has derivative
\[
 2\sum_{k=\delta+1}^{J}\coth(k\theta)\le 4s\coth 1 .
\]

Since $\mathsf R(0)$ is unitary, this also bounds the operator norm of the derivative of $\mathsf R(\ii\zeta/\theta)$ at zero.
By magnetization conservation, conjugation by $e^{-\zeta S_{\mathrm{A1}}^z}$ in their \href{https://arxiv.org/pdf/hep-th/0312012\#page=4}{Eq.~(22)} is equivalent to conjugation by $e^{\zeta S_{\mathrm{A2}}^z}$.
The resulting commutator has operator norm at most $2s$.
Thus the exchange matrix $G$ in Eq.~\eqref{eq:s3-exchange} satisfies
\begin{equation}\label{eq:s3-deriv}
 \nl{a\partial_\zeta G(0)}\le C a s .
\end{equation}

On $[b,\ell]$ let $W_S$ and $W_s$ be the source and averaging rows at spectral parameters $u$ and zero, respectively.
Write $G=G(-\ii u)$ and set
\[
 \mathcal F_\ell=\ii a W_S^\dagger\partial_u W_S,\qquad
 K_u=\ii a G\partial_u G^\dagger .
\]

In the exchange relation $W_SW_s=G^\dagger W_sW_SG$ we vary the source parameter $u$ alone, so the argument $-\ii u$ of the exchange matrix varies as well.
Differentiate with respect to real $u$ and multiply on the left by $\ii a(W_SW_s)^\dagger$.
Since $W_s$ is independent of $u$, we obtain
\begin{align*}
 W_s^\dagger\mathcal F_\ell W_s
 &=G^\dagger(\mathcal F_\ell+C_\ell^{[b]})G
   +\ii a G^\dagger\partial_u G,\\
 C_\ell^{[b]}&=W_S^\dagger W_s^\dagger K_u W_sW_S .
\end{align*}

Set $u=0$ and subtract the identity for $[b,\ell-1]$, extending it by the identity on site $\ell$.
The term $\ii a G^\dagger\partial_u G$ is the same for both intervals and cancels.
The final spin-$s$ gate commutes with $\mathcal F_{\ell-1}$.
In $\mathcal F_\ell-\mathcal F_{\ell-1}$ only the derivative of the final source gate survives, giving $D_\ell=\VV_\ell^{[b]}(Z_\ell)$.
Thus
\[
 W_s^\dagger D_\ell W_s
 =G^\dagger(D_\ell+C_\ell^{[b]}-C_{\ell-1}^{[b]})G .
\]

Let $\tr_1$ and $\tr_{12}$ denote normalized partial traces over $\mathrm{A1}$ and over both auxiliary spins, respectively.
Taking $\tr_{12}$ removes the outer conjugation by $G$ on the right.
On the left, $W_s$ does not act on $\mathrm{A1}$, so we can trace out $\mathrm{A1}$ first.
Define
\begin{align*}
 A_{\ell,b}&=\tr_1 D_\ell-\mu\id,\\
 C_{\ell,b}&=\tr_{12} C_\ell^{[b]}-(\tr_{12}K_0)\id .
\end{align*}

These fields are centered by unitarity of the rows and $\tr_{\mathrm{A1},\ell}Z_\ell=\mu$.
In particular, $A_{\ell,b}$ is the normalized auxiliary trace of the insertion in Eq.~\eqref{eq:s2-AU}.
Since $R_{s,[b,\ell]}$ preserves the identity, we have on the finite interval
\[
 R_{s,[b,\ell]}[A_{\ell,b}]-A_{\ell,b}
 =C_{\ell,b}-C_{\ell-1,b}.
\]

To pass to the limit $b\to-\infty$, we still need locality at fixed parameters.
For $C_{\ell,b}$, expand $K_0$ in products $X\otimes Y$ with $X$ acting on $\mathrm{A1}$ and $Y$ on $\mathrm{A2}$.
The corresponding term in $C_\ell^{[b]}$ is
\[
 W_S^\dagger\big[X(W_s^\dagger YW_s)\big]W_S .
\]
As in Sec.~\ref{sec:s7}.B, split the retained interval ending at $\ell$ into two halves.
First approximate $W_s^\dagger YW_s$ by a physical operator $Y_{\rm loc}$ on the right half.
The spin-$S$ row then conjugates $XY_{\rm loc}$ by its gates on that same half.
We use the left half to approximate the resulting insertion by a physical operator as in Sec.~\ref{sec:s3}.A.
At fixed auxiliary dimensions the expansion has finitely many terms, so Eq.~\eqref{eq:s7-shell} gives an exponentially localized limit $C_\ell^{(s)}$ supported through $\ell$.

On the left-hand side of the finite-interval identity, replace $A_{\ell,b}$ in both terms by $X_w=A_{\ell,\ell-w}$ for $b\le\ell-w$.
By contractivity of the reduced map and Eq.~\eqref{eq:s7-shell}, this changes the difference by at most $2C_*e^{-c_*w}$ in norm.
For fixed $w$, the local approximation in Sec.~\ref{sec:s3}.A gives $R_{s,[b,\ell]}[X_w]\to R_s[X_w]$ in norm as $b\to-\infty$.
Since $X_w\to A_\ell$ and $R_s$ is a contraction, sending $w\to\infty$ next gives
\[
 R_s[A_\ell]-A_\ell=C_\ell^{(s)}-C_{\ell-1}^{(s)} .
\]

Since $\nl{K_0}=\nl{a\partial_\zeta G(0)}$, contraction of the normalized trace and Eq.~\eqref{eq:s3-deriv} give
\[
 \nl{C_\ell^{(s)}}\le2\nl{K_0}\le Cs/m .
\]
As for the spin density, apply the subsequent reduced rows to each correction, sum within each sequence, and average.
This gives $C_\ell$ in Eq.~\eqref{eq:s3-pair}.
It is centered, supported through $\ell$, and exponentially localized at fixed parameters by Eq.~\eqref{eq:s7-shell}.
Contraction in operator norm and $\sum_k s^{[k]}\le m$ give $\nl{C_\ell}\le C$ uniformly in $n$ and $m$.
This verifies the hypotheses used to derive both current identities.

\subsection{Truncation of the stored magnetization}\label{guide:s10-D}

We now need a truncation error uniform in $m$ for $m_j$ and its time derivative.
Only averaging rows enter $m_j$.
The Type~I source enters the left factors in Subsection~A, where we used Eq.~\eqref{eq:s7-shell} at fixed parameters.
We do not need to truncate this source uniformly in $n$.

To cover the fields used in Secs.~\ref{sec:s13}--\ref{sec:s15}, we give the estimate for $m\theta\le1$ and sufficiently large $m$, allowing a Type~II source before the averaging rows.
Each of these rows satisfies the hypotheses of Eq.~\eqref{eq:s3-absorb}.

Start with an insertion whose physical support lies in $[e-1,e]$ and whose operator norm grows at most polynomially in $m$.
It may also act on the first auxiliary spin.
For instance, for $m_j^{(s)}$ we take $e=j$ and start with $L_j^\dagger S_{\rm A}^z L_j$ on site $j$ and the auxiliary spin.
The preceding gates then extend the support to the left.
Write $O_{j,w}$ for the normalized partial trace of the limiting field $O_j$ onto $[e-w,e]$, $w\ge1$.
With no rows the insertion is already local.

Otherwise, write $n_i$ for the auxiliary dimension at step $i$, counting repetitions separately.
Since $2s+1\le3s$ for each averaging spin and $n=\lfloor c_0m\rfloor$ for Type~II, Eq.~\eqref{eq:s4-cost} gives
\[
 D_2=\sum_i n_i^2
 \le c_0^2m^2+9\Big(\sum_k s^{[k]}\Big)^2
 \le Cm^2,
\]
where the first term allows for the optional source.
Since the decay length in Eq.~\eqref{eq:row-truncation} scales as $n_i^2$, allocate $\ell_i=\lfloor(w-1)n_i^2/D_2\rfloor$ sites to the left at step $i$.
Then
\[
 \sum_i\ell_i\le w-1,\qquad
 \frac{\ell_i}{n_i^2}\ge\frac{w-1}{D_2}-1 .
\]

Thus the extended interval in Eq.~\eqref{eq:row-truncation} fits in $[e-w,e]$.
Apply Eq.~\eqref{eq:row-truncation}, including its extension to an initial auxiliary insertion, with $\sum_i\sqrt{n_i}\le D_2$.
Together with contraction in operator norm this gives
\begin{equation}\label{eq:s3-uniform}
 \begin{aligned}
 \norm{O_j-O_{j,w}}&\le C_\sigma m^{p_0}e^{-c_\sigma w/m^2},\\
 \nl{O_{j,w}}&\le C_\sigma m^{p_0}.
 \end{aligned}
\end{equation}

Here $p_0$ is a fixed exponent.
The bounds extend to convex averages and sums of polynomially many terms, increasing $p_0$ if needed.
In particular, $\nl{m_j}\le m$ by contraction and $\sum_k s^{[k]}\le m$.

For a centered family of translates satisfying Eq.~\eqref{eq:s3-uniform}, put $D_j=O_j-O_{j,w_*}$.
If $m\le t^{1/3}$, then for every fixed $N>0$,
\begin{equation}\label{eq:s6-tail}
 \ns D+\ns{\dot D}\le C_{\sigma,N}t^{-N}.
\end{equation}

Indeed, write $D_j$ as a sum of differences $O_{j,b}-O_{j,b-1}$ over $b>w_*$.
By Eq.~\eqref{eq:s3-uniform} each difference has norm at most $C_\sigma m^{p_0}e^{-c_\sigma b/m^2}$.
By Eq.~\eqref{eq:s1-domain}, passing to the weighted sum introduces a factor $O(\sqrt{b+1})$, or $O((b+1)^{3/2})$ after differentiation.
After decreasing $c_\sigma$, the sum is bounded by a polynomial in $m$ times $e^{-c_\sigma w_*/m^2}$. Since $w_*/m^2\ge C_\sigma\log^4(2t)$, this gives Eq.~\eqref{eq:s6-tail}.

For $D_j=m_j-p_j$, Eq.~\eqref{eq:s3-pair} gives
\[
 \widetilde S^z_j-(S_j^z)'=D_j-D_{j-1},\qquad
 \widetilde j_j-j'_j=-\dot D_j.
\]
Thus Eq.~\eqref{eq:s6-tail} with $N=10$ bounds both changes by $O_\sigma(t^{-10})$ in $\ns{\cdot}$.
Orthogonality of the $S_j^z$ and contraction of the reduced maps on each weighted sum give $\ns{(S^z)'}\le1/2$.
Together with Eqs.~\eqref{eq:stored-bound} and~\eqref{eq:s4-mix}, this gives
\begin{equation}\label{eq:s7-tail}
 \ns p\le C_\sigma m^2,\quad
 \ns{\widetilde S^z}\le C,\quad
 \ns{\widetilde j}\le C_\sigma m^{-1+\sigma}.
\end{equation}

\subsection{Separated products and the bounds in Eq.~(18)}\label{guide:s10-E}

We need a bound on products that is independent of the width of the left factor.
Let $V_i$ be centered translates supported on $[i-w,i]$, and let $H_i$ be translates supported on sites at or to the left of $i-2w-2$.
Then
\begin{equation}\label{eq:s6-separated}
 \ns{HV}\le\norm{H_0}\ns V .
\end{equation}

For $|i-j|\le w$, the union of the supports of $H_i,H_j$ is disjoint from that of $V_i,V_j$.
For $|i-j|>w$, the rightmost copy of $V$ is disjoint from all other factors and has zero trace.
In either case the normalized trace gives
\[
 (H_iV_i,H_jV_j)=(H_i,H_j)(V_i,V_j).
\]

For finitely supported $c$, expand the corresponding $H_i$ in an orthonormal basis of their span as $H_i=\sum_\alpha h_{\alpha i}E_\alpha$.
The factorization above gives
\[
 \begin{aligned}
 \Big\|\sum_i c_i H_iV_i\Big\|^2
 &=\sum_\alpha\Big\|\sum_i c_i h_{\alpha i} V_i\Big\|^2\\
 &\le\ns V^2\sum_i |c_i|^2\sum_\alpha|h_{\alpha i}|^2\\
 &=\ns V^2\norm{H_0}^2\norm c_{\ell^2}^2.
 \end{aligned}
\]

This proves Eq.~\eqref{eq:s6-separated}.
For infinite left tails we can first approximate the $H_i$ by translates on finite intervals with the same right endpoints and then take the limit in norm for each finitely supported $c$.

For $X_R$ and $\widetilde{\mathcal D}_R$, the supports in Subsection~A allow us to take $i=j+1$ and $w=w_*+2$ in Eq.~\eqref{eq:s6-separated}.
Indeed, the left factors end by $i-R\le i-2w-2$.
For $\bar A'_j$ we use the interval bound \eqref{eq:s7-interval} with $n\le\sqrt R$ and $a\le C/m$.
For $\bar U'_j$ we use Eq.~\eqref{eq:s4-mix} with $R$ weights $1/R$, of $\ell^2$ norm $1/\sqrt R$.
This gives
\[
 \begin{aligned}
 \norm{\bar A'_j}
 &\le\frac{Ca(\sqrt R+n)}{R}
 \le\frac{C'}{m\sqrt R},\\
 \norm{\bar U'_j}
 &\le\frac{\ns{U'}}{\sqrt R}
 \le\frac{C_\sigma}{m^{2-\sigma}\sqrt R}.
 \end{aligned}
\]

Each product in the remainder now gains the factor $m^{-1+\sigma}$ from its current.
Using $\nq{\cdot}\le\ns{\cdot}$ together with Eqs.~\eqref{eq:s7-tail} and~\eqref{eq:s6-separated}, we obtain
\[
 \begin{aligned}
 \nq{\mathcal T(A',\widetilde S^z)}
 &\le\norm{\bar A'_j}\ns{\widetilde j}
    +\norm{\bar U'_j}\ns{\widetilde S^z}\\
 &\le\frac{C_\sigma}{m^{2-\sigma}\sqrt R}.
 \end{aligned}
\]
By Eq.~\eqref{eq:s1-full} this proves the bound on $\widetilde{\mathcal D}_R$ in Eq.~(18).

For the endpoint correction in Eq.~\eqref{eq:s7-changed}, we have $\norm{\bar C_j}\le C$ by the operator norm bound in Subsection~C.
Using $\ns{S^z}=1/2$ and $\ns p\le C_\sigma m^2$ gives
\[
 \begin{aligned}
 \nq{\bar C_j S^z_{j+1}}+\nq{\bar A'_j p_j}
 &\le \tfrac12\norm{\bar C_j}+\norm{\bar A'_j}\ns p\\
 &\le C_\sigma(1+m/\sqrt R).
 \end{aligned}
\]
Since $\sqrt R\ge n\ge4m$, Eqs.~\eqref{eq:s1-full} and~\eqref{eq:s7-bcost} now give
\[
 \begin{aligned}
 \limsup_{L\to\infty}\frac{\norm{\widetilde B_R}}{\sqrt L}
 &\le Ca(\sqrt R+n)+C_\sigma(1+m/\sqrt R)\\
 &\le C'_\sigma\sqrt R/m .
 \end{aligned}
\]
This completes the proof of Eq.~(18).

In Sec.~\ref{sec:s15} we will apply Eq.~\eqref{eq:s6-separated} to the two slopes of the trial weight in Eq.~\eqref{eq:s6-diff}.
There the factor farther to the right depends on the slope, and Eq.~\eqref{eq:s3-uniform} with a Type~II source allows both factors to be truncated.

\section{Ballistic lower bound in the easy-plane regime [Eq.~(21)]}\label{sec:s11}

To apply the projection bound preceding Eq.~(21), we calculate the current overlap and the norm of a conserved charge. We first consider $\Delta=\cos\theta$ with $\theta/\pi=p/q\in(0,1)$ in lowest terms.
For these anisotropies, Prosen constructed a conserved charge on the periodic chain using a $q$-dimensional auxiliary space~\cite{Prosen}. We take $Y_L=Y_L(\pi/2)$ in \href{https://arxiv.org/pdf/1406.2258\#page=9}{Eqs.~(46) and (47)} of Ref.~\cite{Prosen}, with $(l,m)=(p,q)$.

Let $P$ denote spin reversal.
Since $P\hat JP=-\hat J$, taking the odd part $Y^-=(Y_L-PY_LP)/2$ preserves the overlap with $\hat J$ and cannot increase the norm.
The odd part is also conserved because $[\hat H,P]=0$. At fixed $q$, we show that
\begin{equation}\label{eq:s8-periodic}
 \lim_{L\to\infty}\frac{|\langle\hat JY^-\rangle|}{L}
 =\frac18,\quad
 \lim_{L\to\infty}\frac{\|Y^-\|^2}{L}
 =\frac{q-1}{4q\sin^2\theta}.
\end{equation}

In Subsection~\hyperref[guide:s11-A]{A}, we expand $Y_L$ in densities supported on intervals of the ring, up to an exponentially small remainder.
In Subsection~\hyperref[guide:s11-B]{B}, we use the operators at the endpoints of each interval to evaluate both limits.
We then extend Eq.~(21) by continuity to all $0<\theta<\pi$.

\subsection{Expansion in local densities}\label{guide:s11-A}

The periodic Hamiltonian in \href{https://arxiv.org/pdf/1406.2258\#page=3}{Eqs.~(1)--(3)} of Prosen's paper is $4\hat H$, so the conservation law applies directly.
Let $\LL_j(s)$ be Prosen's Lax operator at $\eta=\theta$ and $\varphi=\pi/2$, where $s$ is the continuous parameter of the auxiliary representation.
At this value of $\varphi$ the magnetization term vanishes, so
\href{https://arxiv.org/pdf/1406.2258\#page=9}{Eqs.~(42) and (46)} of the same reference give
\[
 Y_L=\left.\frac{\partial_s\operatorname{Tr}_{\rm A}
 [\LL_1(s)\cdots\LL_L(s)]}{2\theta\sin\theta}\right|_{s=0}.
\]
Here the auxiliary trace is unnormalized.
Each term in the derivative contains one differentiated Lax operator.
Inserting auxiliary basis states between successive operators expresses the trace as a sum over closed paths on $0,\ldots,q-1$.
Since the factors act on distinct physical sites, we can cycle them under the auxiliary trace.
We read each path from right to left, starting with the differentiated operator.

Write $\sigma^\pm=\hat S^x\pm\ii\hat S^y$ and $\LL_j'(0)=\left.\partial_s\LL_j(s)\right|_{s=0}$.
The physical operators for each step follow from
\href{https://arxiv.org/pdf/1406.2258\#page=12}{Eq.~(55)} of that reference,
\[
 \begin{array}{c|cc}
 &\LL_j(0)&\LL_j'(0)\\
 \hline
 k\to k&\cos(k\theta)\id&\theta\sin(k\theta)\id\\
 k\to k+1&-\sin(k\theta)\sigma^+&2\theta\cos(k\theta)\sigma^+\\
 k\to k-1&\sin(k\theta)\sigma^-&0
 \end{array}
\]
where we omit steps outside the auxiliary space.

Consider first a path starting at $0$.
The differentiated step takes it to $1$.
After the first return to $0$, all remaining steps give the identity.
If the first return occurs at step $r$, the path thus contributes on $r$ consecutive sites.
The first and last steps of this interval give $2\theta\,\sigma^+$ and $\sin\theta\,\sigma^-$, respectively, so their scalar factors cancel the prefactor in $Y_L$.
For a fixed position of the derivative, let $q_r$ be the sum over paths with this first return time.
In site order, $q_r$ has $\sigma^-$ at its left endpoint and $\sigma^+$ at its right endpoint.
In particular, $q_2=\sigma^-\otimes\sigma^+$.

At a fixed starting index and derivative position, the string of $\id,\sigma^+,\sigma^-$ determines the path uniquely.
Since these three operators are orthogonal, we can sum the squared norms of the path contributions.
Using $\norm{\sigma^\pm}^2=1/2$, we collect the squared weights of ordinary steps between interior states $1,\ldots,q-1$ in a matrix $W$ with entries
\[
 W_{kk}=\cos^2(k\theta),\qquad
 W_{k\pm1,k}=\tfrac12\sin^2(k\theta)
\]
and all other entries zero.
The $r-2$ intermediate steps start and end at $1$ without leaving the interior.
Including the two endpoint factors gives
\[
 \norm{q_r}^2=\tfrac14(W^{r-2})_{11}.
\]

These weights describe a random walk stopped at $0$ or $q$.
The state $q$ accounts for the missing upward step from $q-1$.
Coprimality of $p$ and $q$ gives $\sin(k\theta)\ne0$ at every interior state, so from each of them the walk can reach $0$ within $q-1$ steps with positive probability.
Every column sum of $W^{q-1}$ is therefore less than one.
At fixed $q$ this gives
\[
 \max_{k,k'}(W^d)_{k'k}\le C_q e^{-c_qd}.
\]

A closed path starting at $k>0$ cannot visit $0$, since ordinary steps cannot leave $0$.
For fixed $k$ and derivative position, the squared norm of the sum of these paths is bounded by $C_q$ times the largest entry of $W^{L-1}$, from the $L-1$ ordinary steps.
To compare pairs of intervals on the ring, we also discard the terms with $r>L/2$.
Let $Y^-_{\rm short}$ be the odd part of the sum of all $L$ translates of $q_r$ for $2\le r\le L/2$.
Summing the bounds on the omitted terms by the triangle inequality and taking the odd part gives
\[
 \norm{Y^--Y^-_{\rm short}}\le C_q L e^{-c_qL}.
\]

\subsection{Current overlap and norm}\label{guide:s11-B}

Any two retained intervals contain at most $L-2$ internal bonds in total.
We can therefore cut the ring at a bond internal to neither interval and regard both as intervals on a line.
If the intervals are distinct, an endpoint of one lies outside the other.
The corresponding $\sigma^\pm$ is paired with the identity, so the inner product vanishes.

On the same interval, spin reversal interchanges $\sigma^+$ and $\sigma^-$ at each endpoint, making $q_r$ and $Pq_rP$ orthogonal.
The odd part $q_r^-=(q_r-Pq_rP)/2$ thus satisfies
\[
 \norm{q_r^-}^2=\tfrac12\norm{q_r}^2
 =\tfrac18(W^{r-2})_{11}.
\]
Only $q_2^-$ contributes to the current overlap.
On bond $j$ we have
\[
 q_2^-=\frac{\sigma_j^-\sigma_{j+1}^+
 -\sigma_j^+\sigma_{j+1}^-}{2}=\ii\hat j_j .
\]
Since $\norm{\hat j_j}^2=1/8$, summing over translates gives
\[
 \frac{\av{\hat JY^-_{\rm short}}}{L}=\frac{\ii}{8},
 \qquad
 \frac{\norm{Y^-_{\rm short}}^2}{L}
 =\sum_{2\le r\le L/2}\norm{q_r^-}^2.
\]
The truncation error divided by $\sqrt L$ tends to zero.
Since $\norm{\hat J}^2=L/8$, both limits are unchanged upon restoring the omitted terms.
This proves the first equality in Eq.~\eqref{eq:s8-periodic} and gives
\[
 \lim_{L\to\infty}\frac{\norm{Y^-}^2}{L}
 =\sum_{r=2}^\infty\norm{q_r^-}^2.
\]

To evaluate the sum, start the walk at $1$.
The probabilities of jumping to either neighbor are equal, so the mean position remains $1$ at every step.
The position is bounded and the walk stops with probability one by the decay of $W^d$.
The mean position at absorption is therefore $1$, giving probabilities $1/q$ and $(q-1)/q$ of absorption at $q$ and $0$, respectively.
Absorption at $0$ occurs through the step $1\to0$ with probability $\sin^2\theta/2$ per visit to $1$.
Summing over the possible times of this step gives
\[
 \begin{aligned}
 \frac{q-1}{q}
 &=\frac{\sin^2\theta}{2}\sum_{r=2}^\infty(W^{r-2})_{11}\\
 &=4\sin^2\theta\sum_{r=2}^\infty\norm{q_r^-}^2.
 \end{aligned}
\]
This proves the second equality in Eq.~\eqref{eq:s8-periodic}.

For sufficiently large $L$, Eq.~\eqref{eq:s8-periodic} ensures $\norm{Y^-}>0$.
On the finite ring we project onto the full conserved charge $Y^-$, for which $\av{\hat Q(t)Y^-}=t\av{\hat JY^-}$.
Taking $L\to\infty$ at fixed $q$ and $t$, we obtain from Eq.~(6) and Eq.~\eqref{eq:s8-periodic}
\begin{equation}\label{eq:s8-plane}
 \begin{aligned}
 M_\infty(t)&\ge t^2\lim_{L\to\infty}
 \frac{|\av{\hat JY^-}/L|^2}{\norm{Y^-}^2/L}\\
 &=\frac{q}{q-1}\frac{t^2\sin^2\theta}{16}.
 \end{aligned}
\end{equation}
Dropping the factor $q/(q-1)\ge1$ gives Eq.~(21) for rational $\theta/\pi$.
At fixed $t$, $M_\infty(t)$ is continuous in $\Delta$ by Sec.~\ref{sec:s1}.
The density of the rationals therefore extends Eq.~(21) to all $0<\theta<\pi$.

\section{Projection in Eq.~(22) and the uniform sum before Eq.~(23)}\label{sec:s12}

We first extend the projection bound to an operator $B$ that need not be conserved. We then show why projecting onto the uniform sum over all pairs of charge and spin densities gives only the trivial lower bound $M_\infty(t)\ge0$.
We keep all parameters of $B$ fixed during the evolution on the ring.
Here and in Secs.~\ref{sec:s13}--\ref{sec:s16} we generally omit hats on operators.
Since $\partial_v Q(v)=J(v)$ and $\av{J(v)B(v)}=\av{JB}$, integrating by parts with $Q(0)=0$ gives
\begin{equation}\label{eq:s6-parts}
 t\av{JB}=\av{Q(t)B(t)}
 -\int_0^t\av{Q(v)\dot B(v)}\,\dd v .
\end{equation}
Cauchy--Schwarz and the invariance of $\norm{B(v)}$ and $\norm{\dot B(v)}$ under time evolution give Eq.~(22).

We now consider the conserved product of the total charge and the total magnetization in Eq.~(32).
The charge is even under spin reversal (Sec.~\ref{sec:s6}), so the product is odd, as is $J$.
We show that for the Type~II parameters in Eq.~\eqref{eq:source-choices}, the uniform sum over all pairs of densities has a positive current overlap per site, but its norm grows linearly with $L$.

In Subsection~\hyperref[guide:s12-A]{A}, we use the corrected charge density in Eq.~\eqref{eq:s5-b} to reduce the sum for the overlap to two families of pairs.
We evaluate the spin and current traces in Subsection~\hyperref[guide:s12-B]{B} and sum the two contributions in Subsection~\hyperref[guide:s12-C]{C}.
In Subsection~\hyperref[guide:s12-D]{D}, we estimate the norm of the uniform sum and show that the resulting lower bound on $\norm{Q(t)}/\sqrt L$ vanishes at fixed $t$ as $L\to\infty$.

\subsection{Sum over charge positions}\label{guide:s12-A}

Fix $n=2S+1\ge2$ and a real rapidity $\lambda$, with $n\theta<\pi$ in the easy-plane regime.
At isotropy we take the limit at fixed $\lambda$.
Center each density on the ring by subtracting its exact mean as in Eq.~(32).
A scalar shift of the charge density has no effect on the overlap since $\av{JS_k^z}=0$.
By translation invariance we can fix the current on bond $(0,1)$.
Writing $A_{n,j}(\lambda)$ for the centered density in the infinite chain, we obtain
\begin{equation}\label{eq:s5-total}
 \Gamma_n(\lambda)=\frac12\sum_{j,k\in\mathbb Z}
 \av{j_0\{A_{n,j}(\lambda),S^z_k\}} .
\end{equation}

To justify the limit, let $D$ be the larger of the distances of $j$ and $k$ from $0$ on the ring.
Approximate each of the two centered densities within $b=\lfloor D/6\rfloor$ sites of its position, preserving its zero trace.
For both supports to be connected to the bond by a chain of overlaps, we need $D\le1+3b$.
Thus for large $D$ one factor is isolated and the approximating trace vanishes.
By Eq.~\eqref{eq:s7-shell} and the operator norm bounds there, the original summand is at most $C_*e^{-c_*D}$ in absolute value.
There are $O(D+1)$ pairs at distance $D$.
Hence the sum converges absolutely and we can take the limit at each fixed pair using Eq.~\eqref{eq:row-inner}.
The argument also applies to the two separately averaged and centered densities in Sec.~\ref{sec:s13}.

We now use the correction in Sec.~\ref{sec:s8} to perform the sum over $j$ at each fixed spin position $k$.
Let $P=P_{\rm d}$ and take the centered solution $w$ of $(I-P)w=z-\mu\id$ from that section.
By Eq.~\eqref{eq:s5-b},
\[
 \frac{b_{n,j}}n=A_{n,j}+w[j]-w[j-1],
 \qquad \tr_j b_{n,j}=0 .
\]
The same absolute convergence argument applies to the insertions $w[j]$ and $b_{n,j}$.
The spatial difference therefore telescopes, giving
\[
 \begin{aligned}
 &\frac12\sum_j\av{j_0\{A_{n,j},S_k^z\}}\\
 &\qquad=\frac1{2n}\sum_j\av{j_0\{b_{n,j},S_k^z\}} .
 \end{aligned}
\]
This equality uses the sum over all charge positions with equal weights.

The corrected density ends at site $j$.
If $j\le0$, the trace on site $1$ vanishes because $j_0$ is off-diagonal there and $S_k^z$ is diagonal.
If $j>1$, the zero trace on site $j$ requires $k=j$.
For $j=1$, a spin at $k>1$ is isolated.
Finally, $k=0,1$ give zero by cyclicity and $\{j_0,S_k^z\}=0$.
Thus only two families of pairs remain,
\[
 (j,k)=(1+r,1+r),\quad (1,-r),\qquad r\ge1 .
\]
In both cases $S_k^z$ commutes with $j_0$, so the two orderings have equal traces.

\subsection{Spin and current traces}\label{guide:s12-B}

We evaluate each pair from right to left using the open row in Eq.~\eqref{eq:row-inner}.
The rightmost site carries the spin in the pair $(1+r,1+r)$ and belongs to the current bond in the pair $(1,-r)$.
As in the End Matter, we write $\nu=a f_\perp(2u)/\rho^2$.
The two contributions will agree because the local current trace equals $\nu$ times the corresponding spin trace for the insertions that occur here.

In the local traces below, $L$ denotes the gate in Eq.~(28).
For a diagonal auxiliary operator $G$, set
\[
 \mathsf T(G)=\tr_{\rm site}(S^z L^\dagger G L),
 \qquad F=\tr_{\rm site}(S^z\mathcal Y_n).
\]
At fixed auxiliary index $l$, the spin-up and spin-down diagonal entries of $L^\dagger G L$ are
\[
 G_l+g_{l+1}\delta_{l+1}G,\qquad G_l-g_l\delta_lG ,
\]
respectively, where $\delta_rG=G_r-G_{r-1}$.
We omit terms multiplied by $g_0=g_n=0$.
For $\mathcal Y_n/n$ the two entries are $D_{l+1}-\mu$ and $-D_l-\mu$ with $D_r=(2r-n)\mu$ as derived in Sec.~\ref{sec:s8} at Eq.~\eqref{eq:s5-poisson}.
The normalized spin trace with $S^z$ is one quarter of the difference of the two entries. Thus
\begin{equation}\label{eq:s5-F}
 \begin{aligned}
 4\mathsf T(G)_l&=g_l\delta_lG+g_{l+1}\delta_{l+1}G,\\
 F_l&=\tfrac n4(\Lambda_{l+1}+\Lambda_l+4\mathsf T(w)_l)\\
 &=\tfrac n4(D_{l+1}+D_l)=n\mu(l-S).
 \end{aligned}
\end{equation}
Thus $F=n\mu S_{\rm A}^z$.
Since $\delta_r S_{\rm A}^z=1$, summing the first line and using the first identity in Eq.~\eqref{eq:s3-gap} gives
\[
 \begin{aligned}
 \tr_{\rm A}\mathsf T(G)
 &=\frac1{2n}\sum_{r=1}^{n-1}g_r\delta_rG\\
 &=(S_{\rm A}^z,(I-P)G)_{\rm aux}.
 \end{aligned}
\]

For an insertion $O_1$ on the auxiliary spin and site $1$ commuting with $S_{\rm A}^z+S_1^z$, set
\[
 \mathsf J(O)=\tr_{01}(j_0 L_0^\dagger O_1 L_0).
\]
This normalized trace is diagonal by conservation of total magnetization.
Take $O$ Hermitian and write $d_r=f(v_r-\ii u)/\rho$.
In the block basis of Eq.~(28), let $o_r=(O^{(r)})_{21}$ for $1\le r<n$ and set $o_0=o_n=0$ since the two end blocks are one-dimensional.
In the basis $\ket{\uparrow\downarrow},\ket{\downarrow\uparrow}$ the upper and lower off-diagonal entries of $j_0$ are $\ii/2$ and $-\ii/2$.
Thus $4\mathsf J(O)_l$ is the imaginary part of the upper off-diagonal entry of $L_0^\dagger O_1 L_0$ in this sector at auxiliary index $l$.
Since $O_1$ leaves spin $0$ unchanged, only components with the same spin at site $0$ on both sides of $O_1$ contribute.
For spin up the two gate factors are $\bar d_{l+1}$ and $\sqrt{g_l}$, while for spin down they are $\sqrt{g_{l+1}}$ and $-\bar d_l$.
The corresponding blocks of $O_1$ are $l$ and $l+1$, respectively, giving
\[
 4\mathsf J(O)_l=\Im\big(
 \sqrt{g_l}\,\bar d_{l+1}o_l-\sqrt{g_{l+1}}\,\bar d_l o_{l+1}\big).
\]
For real diagonal $G$ and $1\le r<n$, direct multiplication gives
\[
 o_r=
 \begin{cases}
 -\sqrt{g_r}d_r\delta_rG & (O=L^\dagger G L),\\
 a\sqrt{g_r}f'(v_r-\ii u)/\rho & (O=Z).
 \end{cases}
\]
In the second line the derivative of the normalization contributes only to the diagonal by unitarity.
The addition formulas give
\[
 \begin{aligned}
 \Im(d_r\bar d_{r+1})&=-\nu,\\
 \Im[a f'(v_r-\ii u)\bar d_{r\pm1}/\rho]&=\Delta\nu/2,\\
 \Delta(g_l-g_{l+1})&=2(\Lambda_l+\Lambda_{l+1}).
 \end{aligned}
\]
Substitution and linearity in $G$ yield
\begin{equation}\label{eq:s5-two}
 \begin{aligned}
 \mathsf J(L^\dagger G L)&=\nu\mathsf T(G),\\
 \mathsf J(Z)_l&=\Delta\nu(g_l-g_{l+1})/8\\
 &=\nu(\Lambda_l+\Lambda_{l+1})/4 .
 \end{aligned}
\end{equation}
The last line equals $\nu$ times the spin trace $\tr_{\rm site}(S^z Z)$, since the spin-up and spin-down diagonal entries of $Z$ are $\Lambda_{l+1}$ and $-\Lambda_l$ (Sec.~\ref{sec:s6}).
The terms $-w$ and $-\mu\id$ in $\mathcal Y_n/n$ act trivially on site $1$, so their current traces vanish by $\tr_1 j_0=0$.
Using Eqs.~\eqref{eq:s5-F} and \eqref{eq:s5-two} we obtain
\[
 \begin{aligned}
 \mathsf J(\mathcal Y_n)
 &=n[\mathsf J(Z)+\mathsf J(L^\dagger wL)]\\
 &=n\nu[\tr_{\rm site}(S^z Z)+\mathsf T(w)]\\
 &=\nu F .
 \end{aligned}
\]

\subsection{Current overlap of the uniform sum}\label{guide:s12-C}

For $(j,k)=(1+r,1+r)$, tracing out site $1+r$ first gives $F$.
For $(1,-r)$, tracing out sites $0,1$ first gives $\nu F$.
In each case the $r-1$ intermediate sites apply $P$ successively.
Write $G=P^{r-1}F$.
The remaining gates to the left of both insertions cancel under the trace by unitarity.
Thus the two contributions, before division by $n$, are
\[
 \tr_{\rm A}\mathsf J(L^\dagger G L),\qquad
 \tr_{\rm A}\mathsf T(\nu G),
\]
respectively.
By Eq.~\eqref{eq:s5-two} both equal
$\nu(S_{\rm A}^z,(I-P)P^{r-1}F)_{\rm aux}$.

For $G=S_{\rm A}^z$, the first line of Eq.~\eqref{eq:s3-cov} identifies the covariance in the End Matter as $C_r=(S_{\rm A}^z,P^rS_{\rm A}^z)_{\rm aux}$.
Equation~\eqref{eq:s5-F} now gives
\[
 \begin{aligned}
 \frac12\sum_j\av{j_0\{A_{n,j},S_k^z\}}
 &=\mu\nu(C_{r-1}-C_r)\\
 &\quad (k=-r,1+r).
 \end{aligned}
\]
For each of these spin positions the single pair with $b_n/n$ thus accounts for the sum over all charge positions with $A_n$.
Since $g_r>0$ for $1\le r<n$, the walk with transition matrix $P$ is irreducible. It can stay at an endpoint, so it is also aperiodic.
Hence $P^rS_{\rm A}^z\to0$ at fixed parameters, since the auxiliary magnetization is centered.
The sum over $r\ge1$ telescopes on each side of the bond.
Using $C_0=S(S+1)/3$ in Eq.~\eqref{eq:s5-total} gives Eq.~(33),
\[
 \Gamma_n(\lambda)=2\mu\nu C_0=\frac{n^2-1}{6}\mu\nu .
\]

At $\lambda=0$ we have $\nu=0$, so the overlap per site vanishes, in particular for the Type~I source used in the easy-axis upper bound.
At $\lambda=n/2$, put $x=n\theta$.
In both the easy-plane and easy-axis regimes, $2\rho^2=\cosh x-\cos x=x^2+O(x^6)$.
Since $a=f(\theta)/2$ and $2u=x$, replacing $f(\theta)$, $f(x)$ and $f_\perp(x)$ by their linear terms in $\mu$ and $\nu$ gives
\[
 2n^2\mu=1+O(x^2),\qquad n\nu=1+O(x^2).
\]
The errors are uniform in $n\ge2$, with the ratios at $x=0$ defined by continuity.
Consequently
\[
 n\Gamma_n(n/2)=\frac{1-n^{-2}}{12}+O(x^2),
\]
as in Eq.~(34).
The leading term is at least $1/16$, so the Type~II choice in Eq.~\eqref{eq:source-choices} gives $c/m\le\Gamma_n(n/2)\le C/m$ for sufficiently small $c_0$ and sufficiently large $m$.

\subsection{Norm of the uniform sum}\label{guide:s12-D}

Fix these Type~II parameters.
On the ring the two totals $X=A_{\rm tot}$ and $S^z_{\rm tot}$ of Eq.~(32) commute by Eq.~(8).
Their product is the uniform sum before Eq.~(23) up to an exponentially small centering error (Sec.~\ref{sec:s6}).
We show that
\[
 \frac{\norm{X S^z_{\rm tot}}^2}{L^2}
 =\frac{\norm X^2}{4L}+O_*(L^{-1})
 \longrightarrow\frac{\norm{b_{n,0}}^2}{4n^2}>0.
\]

In $\av{X^2(S^z_{\rm tot})^2}$, equal spin positions contribute $L\norm X^2/4$ since $(S_k^z)^2=\id/4$.
For distinct spin positions let $D$ be the diameter of the four positions in a summand.
Reduce both charge densities to within $\lfloor D/10\rfloor$ sites of their centers, preserving their zero trace and spin reversal symmetry.
For large $D$ the supports split into disjoint groups, since a connected group of four would require $D\le6\lfloor D/10\rfloor$.
The trace factors over the groups.
A singleton has zero trace, a charge paired with a spin gives zero by spin reversal, and the two distinct spins are orthogonal.
Thus every such reduced trace vanishes.
The error $O_*(e^{-c_*D})$ from Eq.~\eqref{eq:s7-shell} is summable over the three relative positions.
Including bounded $D$, the distinct spin positions therefore contribute only $O_*(L)$.

By Eq.~\eqref{eq:s1-full}, the limit of $\norm X^2/L$ is the sum of the infinite-chain charge covariances.
The same limit holds for $\|\sum_{j\in I} A_{n,j}\|^2/|I|$ on growing intervals $I$, since the weight of each fixed separation tends to one and the covariances are absolutely summable.
For $I=[i_1,i_2]$, Eq.~\eqref{eq:s5-b} gives
\[
 \sum_{j\in I}A_{n,j}
 =\frac1n\sum_{j\in I}b_{n,j}+w[i_1-1]-w[i_2].
\]
The two endpoint terms have bounded norm at fixed parameters.
The $b_{n,j}$ are mutually orthogonal by the zero site trace in Eq.~\eqref{eq:corrected-bounds}.
This gives the limit $\norm X^2/L\to\norm{b_{n,0}}^2/n^2$.
If $\norm{b_{n,0}}=0$, the sum over charge positions in Eq.~\eqref{eq:s5-total} would vanish for every spin position, contradicting Eq.~(34).

The uniform sum thus has norm of order $L$ and current overlap of order $L$.
At fixed $t$ the resulting projection bound on $\norm{Q(t)}/\sqrt L$ is only $O_*(t/\sqrt L)$.
In Sec.~\ref{sec:s13} we show that the overlap per site remains at least $c/m$ after restricting the pairs with $w_R$ and averaging the two densities separately.

\section{Current overlap of the trial operator [Eqs.~(23) and (24a)]}\label{sec:s13}

We show that the overlap per site with $J$ remains at least $c/m$ when we weight the pairs by $w_R$ and average the two densities [Eq.~(24a)].

In Subsection~\hyperref[guide:s13-A]{A}, we write the trial operator $B$ in terms of the averaged densities and derive the expression for $\dot B$ used in Secs.~\ref{sec:s14} and~\ref{sec:s15}.
In Subsection~\hyperref[guide:s13-B]{B}, we show that when all pairs have equal weight, averaging the two densities leaves the limiting overlap per site unchanged.
In Subsection~\hyperref[guide:s13-C]{C}, we bound the change when we restore $w_R$.

\subsection{Trial operator and its time derivative}\label{guide:s13-A}

Take the Type~II source in Eq.~\eqref{eq:source-choices} with $m\le t^{1/3}$. As described after Eq.~(23), we apply $\overline\Phi$ [Eq.~(29)] to the two densities separately and then subtract the mean of each averaged density.
Writing $A'_k=(\delta\hat A_k)'$ and $S'_k=(\hat S_k^z)'$, we obtain for $L>10R$
\begin{equation}\label{eq:s6-B}
 B=\frac12\sum_{k,d}w_R(d)\{A'_k,S'_{k+d}\},
\end{equation}
where $-L/2<d\le L/2$ and $w_R$ is given in Fig.~3(b).
On the ring we extend $w_R$ from this interval with period $L$.

If all pairs have weight one, Eq.~\eqref{eq:s6-B} reduces to the symmetrized product of two conserved quantities,
\[
 B_{\rm unif}
 =\frac12\left\{\sum_j A'_j,\sum_k S'_k\right\}.
\]
Indeed, summing each of the continuity equations in Eq.~\eqref{eq:averaged-continuity} over the ring gives zero.

To see how the window affects conservation, we set $\ell=k+d$ in Eq.~\eqref{eq:s6-B} and sum independently over the two sites $k$ and $\ell$.
Differentiating at fixed $R$ and using Eq.~\eqref{eq:averaged-continuity}, we obtain
\[
 \begin{aligned}
 \dot B=\frac12\sum_{k,\ell}w_R(\ell-k)\big(
 &\{A'_k,j'_{\ell-1}-j'_\ell\}\\
 &+\{U'_{k-1}-U'_k,S'_\ell\}\big).
 \end{aligned}
\]

We shift $\ell$ by one in the term containing $j'_{\ell-1}$ and $k$ by one in the term containing $U'_{k-1}$.
Periodicity ensures that no boundary terms arise. With
\[
 \beta_d=w_R(d+1)-w_R(d),
\]
the weight of $\tfrac12\{A'_k,j'_\ell\}$ becomes
\[
 w_R(\ell-k+1)-w_R(\ell-k)=\beta_{\ell-k},
\]
while that of $\tfrac12\{U'_k,S'_\ell\}$ becomes
\[
 w_R(\ell-k-1)-w_R(\ell-k)=-\beta_{\ell-k-1}.
\]
Setting $d=\ell-k$ in the first sum and $d=\ell-k-1$ in the second gives
\begin{equation}\label{eq:s6-diff}
 \begin{aligned}
 \dot B=\frac12\sum_{k,d}\beta_d\big(
 &\{A'_k,j'_{k+d}\}\\
 &-\{U'_k,S'_{k+d+1}\}\big).
 \end{aligned}
\end{equation}

Since $w_R$ is constant for $|d|\le R$, only the two slopes contribute to $\dot B$. Explicitly,
\[
 \beta_d=
 \begin{cases}
  1/R & -2R\le d\le -R-1,\\
  -1/R & R\le d\le 2R-1,\\
  0 & \text{otherwise}.
 \end{cases}
\]
Thus each slope contributes $R$ terms with weights of magnitude $1/R$.
We use this property to bound $\norm{\dot B}$ in Sec.~\ref{sec:s15}.

\subsection{Effect of map averaging}\label{guide:s13-B}

To prove Eq.~(24a), we first show that the overlap per site of $B_{\rm unif}$ with $J$ tends to $\Gamma_n(n/2)$.
We compare the two sums in $B_{\rm unif}$ with the corresponding totals in Eq.~(32).
We show that, at fixed parameters, both differences decay exponentially in norm as $L\to\infty$.

As in Sec.~\ref{sec:s3}, fix $0<\sigma<1/4$ and take $m$ sufficiently large.
Consider a single map $\Phi_s[X]=V^\dagger X V$, where
\[
 V=\hat T_s(0),\qquad T=\hat T_S(u),\qquad T_u=a\partial_u T.
\]
Summing the derivatives in Eq.~(16) over the sites differentiates $T$ with respect to the common spectral parameter. Thus
\[
 D_A\equiv\sum_j\delta\hat A_j
 =\operatorname{Herm}(\ii T^\dagger T_u)-L\mu\id,
\]
where $\operatorname{Herm}(X)=(X+X^\dagger)/2$.
Subtracting the exact finite-ring mean of $D_A$ gives $A_{\rm tot}$ in Eq.~(32).
At isotropy we use the rescaled variables of Sec.~\ref{sec:s4} and $T_u=\tfrac12\partial_\lambda T$.

To estimate the change in $D_A$, we commute $V$ through $T_u$.
By Eqs.~\eqref{eq:s4-params} and \eqref{eq:source-choices}, the largest averaging spin is $o(m)$, so $s\le S$ for sufficiently large $m$.
We can therefore apply Eq.~\eqref{eq:s3-exchange} at $z=0$ and $\zeta=-\ii u$ ($-\ii\lambda$ at isotropy).
Multiplying along the ring exchanges the two rows by conjugation on the auxiliary spins.
Taking the unnormalized traces over both auxiliary spins removes this conjugation, giving $[T,V]=0$.
Differentiation gives $[T_u,V]=0$, and taking the adjoint of $[T,V]=0$ gives $[T^\dagger,V^\dagger]=0$.
Hence, with $E_s=V^\dagger V-\id$,
\[
 \begin{aligned}
 V^\dagger T^\dagger T_u V-T^\dagger T_u
 &=T^\dagger V^\dagger V T_u-T^\dagger T_u\\
 &=T^\dagger E_s T_u .
 \end{aligned}
\]
Since $\Phi_s[\id]=\id+E_s$, we obtain
\[
 \Phi_s[D_A]-D_A
 =\operatorname{Herm}(\ii T^\dagger E_s T_u)-L\mu E_s .
\]
For the magnetization, Eq.~(8) gives $[V,S^z_{\rm tot}]=0$, so
\[
 \Phi_s[S^z_{\rm tot}]-S^z_{\rm tot}=E_s S^z_{\rm tot}.
\]

We have $\nl T\le n$ by unitarity of the gates and $\nl{T_u}\le C_*L$ by the product rule.
Together with $\nl{S^z_{\rm tot}}\le L/2$, these bounds give, for $D_{\rm tot}=D_A$ or $S^z_{\rm tot}$,
\[
 \begin{aligned}
 \norm{\Phi_s[D_{\rm tot}]-D_{\rm tot}}
 &\le C_*L\norm{E_s}\\
 &\le C'_*Le^{-c_*L}
 \end{aligned}
\]
by Eq.~\eqref{eq:s3-unit}.
For each fixed sequence in Eq.~(29), we sum these differences after applying the remaining maps to each one.
Since $\norm{\Phi_s[X]}\le (2s+1)^2\norm X$, composition and averaging give
\begin{equation}\label{eq:s3-totals}
 \norm{\overline\Phi[D_{\rm tot}]-D_{\rm tot}}
 \le C_*L e^{-c_*L}.
\end{equation}

The centering map $\PP(X)=X-\av X\id$ is an orthogonal projection.
For the charge we have $\PP(D_A)=A_{\rm tot}$ and
\[
 \sum_j A'_j-A_{\rm tot}=\PP(\overline\Phi[D_A]-D_A).
\]
For the spin sum we similarly have
\[
 \sum_j S'_j-S^z_{\rm tot}
 =\PP(\overline\Phi[S^z_{\rm tot}]-S^z_{\rm tot}).
\]
Thus Eq.~\eqref{eq:s3-totals} bounds both differences after centering.

All four sums have operator norm $O_*(L)$.
Replacing one sum at a time in $B_{\rm unif}$ therefore changes the symmetrized product by $O_*(L^2e^{-c_*L})$ in norm.
The bond currents are orthogonal, so $\norm J=O(\sqrt L)$.
By Cauchy--Schwarz the overlap per site changes by $O_*(L^{3/2}e^{-c_*L})$.
By Eq.~(32),
\[
 \lim_{L\to\infty}\frac{\av{JB_{\rm unif}}}{L}=\Gamma_n(n/2).
\]

\subsection{Effect of the window}\label{guide:s13-C}

We now restore $w_R$. Only pairs separated by more than $R$ can change the overlap.
To bound their contribution we take $w_*=\lceil C_\sigma m^2\log^4(2t)\rceil$ as in Sec.~\ref{sec:s10} and an integer $R$ satisfying
\begin{equation}\label{eq:s6-window}
 10(w_*+2)\le R\le t^3 .
\end{equation}
This holds for a sufficiently large constant in the lower bound on $R$ before Eq.~(24).

We first take $L\to\infty$ at fixed $t,m,R$, anisotropy, and auxiliary parameters.
By translation invariance we can fix the current on bond $(0,1)$.
For the limiting fields put $g_{jk}=\tfrac12\av{j_0\{A'_j,S'_k\}}$.
The summable bound used in Eq.~\eqref{eq:s5-total} applies to the primed densities by Eq.~\eqref{eq:s7-shell}.
The periodic weight lies between zero and one and tends to $w_R(k-j)$ at fixed $j,k$.
Taking the limit under the sum gives
\[
 \begin{aligned}
 &\lim_{L\to\infty}\frac{\av{JB}}{L}-\Gamma_n(n/2)\\
 &\qquad=\sum_{j,k\in\mathbb Z}[w_R(k-j)-1]g_{jk}.
 \end{aligned}
\]

We next bound this sum uniformly in the Type~II parameters.
By Eq.~\eqref{eq:gate-derivatives}, the insertions in Eq.~\eqref{eq:s2-AU} are bounded in operator norm and have physical supports in $\{j\}$ for the density and $[j,j+1]$ for the current.
Thus Eq.~\eqref{eq:s3-uniform} applies to $A',U'$ as well as $S',j'$.

For $|k-j|>R$ we have $D=\max(|j|,|k|)>R/2$.
As in Sec.~\ref{sec:s12}, truncating each density at distance $\lfloor D/6\rfloor$ isolates at least one of the three centered factors, so the truncated trace vanishes.
Equation~\eqref{eq:s3-uniform} then gives $|g_{jk}|\le C_\sigma m^p e^{-c_\sigma D/m^2}$ for some fixed $p$.
Counting the $O(D+1)$ pairs at each $D$, we obtain
\[
 \begin{aligned}
 &\left|\lim_{L\to\infty}\frac{\av{JB}}L-\Gamma_n(n/2)\right|\\
 &\quad\le C_\sigma m^p\sum_{D>R/2}(D+1)e^{-c_\sigma D/m^2}\\
 &\quad\le C'_\sigma m^{p+4}e^{-c'_\sigma R/m^2}.
 \end{aligned}
\]
By Eq.~\eqref{eq:s6-window} and $m\le t^{1/3}$, this is $O_\sigma(t^{-10})=o(1/m)$.
Together with the lower bound on $\Gamma_n(n/2)$ following Eq.~(34), this proves Eq.~(24a).

\section{Norm of the trial operator \texorpdfstring{$\hat B$}{B} [Eq.~(24b)]}\label{sec:s14}

To bound $\norm B/\sqrt L$ in Eq.~(24b), we write $B$ as a sum of translates of a single operator.
In Subsection~\hyperref[guide:s14-A]{A}, we use fourth moments to bound the norm of each translate by $C/m$ in the thermodynamic limit.
In Subsection~\hyperref[guide:s14-B]{B}, we control the error from truncating the densities and use the fact that each truncated translate overlaps only $O(R)$ others.

We keep the Type~II parameters and the range of $R$ in Eq.~\eqref{eq:s6-window}.

For each separation $d$, exactly $Rw_R(d)$ integers $0\le x<R$ satisfy $-R\le x+d<2R$.
Thus on the ring Eq.~\eqref{eq:s6-B} gives $B=\sum_\ell B_{R,\ell}$ with
\[
 B_{R,\ell}=\frac1{2R}
 \left\{\sum_{x=0}^{R-1} A'_{\ell+x},
        \sum_{y=-R}^{2R-1} S'_{\ell+y}\right\}.
\]
As in Sec.~\ref{sec:s13}, we take the thermodynamic limit at fixed parameters.

\subsection{Fourth moments of the interval sums}\label{guide:s14-A}

To estimate the product of the sums by H\"older's inequality, we use the normalized Schatten norm $\norm X_{L^4}=\av{|X|^4}^{1/4}$.
For any finite interval $I$ of the infinite chain, we show that
\begin{equation}\label{eq:s5-interval}
 \begin{aligned}
 \norm{\sum_{j\in I}A'_j}_{L^4}&\le \frac C m(\sqrt{|I|}+n),\\
 \norm{\sum_{j\in I}S'_j}_{L^4}&\le C\sqrt{|I|}.
 \end{aligned}
\end{equation}

Before averaging, we use the corrected charge density $b_{n,j}/n$ of Eq.~\eqref{eq:s5-b}.
Like $S^z_j$, it is supported through site $j$ and has zero trace over that site.
Write $V_j$ for either Hermitian field and $\kappa$ for a bound on $\nl{V_j}$.
We can take $\kappa=C/m$ for the charge by Eq.~\eqref{eq:corrected-bounds} and $\kappa=1/2$ for the spin.

Translate $I$ to $[1,N]$ and set $D_k=\sum_{j=1}^k V_j$, with $D_0=0$.
Distinct $V_j$ are orthogonal by tracing over the rightmost site, so $\norm{D_k}^2\le k\kappa^2$.
To use the same orthogonality for the fourth moment, expand the square as
\[
 D_N^2=\sum_{j=1}^N V_j^2+\sum_{j=1}^N\{D_{j-1},V_j\}.
\]
Since $D_{j-1}$ acts trivially on site $j$, the anticommutator has zero trace over $j$.
Thus the terms in the second sum are mutually orthogonal.
Using $\norm{\{D_{j-1},V_j\}}\le 2\kappa\norm{D_{j-1}}$ gives
\[
 \begin{aligned}
 \norm{D_N}_{L^4}^2
 &=\norm{D_N^2}\\
 &\le N\kappa^2+
 \left(4\kappa^2\sum_{j=1}^N\norm{D_{j-1}}^2\right)^{1/2}\\
 &\le (1+\sqrt 2)N\kappa^2 .
 \end{aligned}
\]
For the charge, restoring the two endpoint terms in Eq.~\eqref{eq:s5-b} costs at most $2\nl w\le Cn/m$ in $L^4$.

On a finite interval containing $I$, each reduced map acts on the entire sum over $I$.
Unitary conjugation preserves the normalized $L^4$ norm, and the normalized partial trace contracts it since it averages unitary conjugations on the discarded factors.
The reduced rows also preserve the trace.
At fixed $I$ and fixed auxiliary parameters, the local approximations used to prove Eq.~\eqref{eq:row-inner} converge in the Hilbert--Schmidt norm.
They are uniformly bounded in operator norm by Eq.~\eqref{eq:s7-shell}.
For the difference $D$ of two approximations,
\[
 \norm D_{L^4}^4\le\nl D^2\norm D^2,
\]
so they also converge in $L^4$.
Thus composition and convex averaging preserve the bounds in the limit, giving Eq.~\eqref{eq:s5-interval}.
The fourth moments on the ring converge to these limiting moments by the product comparison following Eq.~\eqref{eq:s7-shell}.

Since $n\le C\sqrt R$ by Eqs.~\eqref{eq:source-choices} and \eqref{eq:s6-window}, H\"older's inequality gives, for the limiting summand,
\[
 \norm{B_{R,\ell}}
 \le \frac{C}{mR}(\sqrt R+n)\sqrt{3R}
 \le \frac{C'}m .
\]

\subsection{Truncation and the sum over translates}\label{guide:s14-B}

We control the truncation error in the norm $\ns{\cdot}$ of Sec.~\ref{sec:s3} so that the bound also applies after summing over the ring.
We treat the density pairs in Eq.~\eqref{eq:s6-B} and both products in Eq.~\eqref{eq:s6-diff} together.
For the limiting fields let
\[
 \begin{aligned}
 P_{k,d}&=\tfrac12\{X_k,Y_{k+d}\},\\
 (X,Y)&=(A',S'),\ (A',j'),\ (U',S').
 \end{aligned}
\]
In $P_{k,d}^{[b]}$ we reduce each factor separately to $[e-b,e]$ as in Eq.~\eqref{eq:s3-uniform}.
Here $e=i$ for a density at $i$ and $e=i+1$ for a current on bond $i$.
For any fixed $N>0$ we claim
\begin{equation}\label{eq:pair-truncation}
 \max_{|d|\le2R}\ns{P_{\cdot,d}-P_{\cdot,d}^{[w_*]}}
 \le C_{\sigma,N}t^{-N}.
\end{equation}

Increase both radii from $b-1$ to $b$, changing one factor at a time.
By Eq.~\eqref{eq:s3-uniform}, the change in that factor has norm at most $C_\sigma m^p e^{-c_\sigma b/m^2}$, and the other factor has operator norm at most $C_\sigma m^p$ for some fixed $p$.
The charge density and current are even under spin reversal, whereas the spin density and current are odd.
Averaging and truncation preserve these parities.
Thus each product difference is centered and has width at most $b+2R+2$.
By Eq.~\eqref{eq:s1-domain},
\[
 \begin{aligned}
 &\ns{P_{\cdot,d}^{[b]}-P_{\cdot,d}^{[b-1]}}\\
 &\qquad\le C'_\sigma\sqrt{b+2R+2}\,m^{2p}e^{-c_\sigma b/m^2}.
 \end{aligned}
\]
Summing over $b>w_*$ gives Eq.~\eqref{eq:pair-truncation} since $w_*/m^2\ge C_\sigma\log^4(2t)$, $m\le t^{1/3}$, and $R\le t^3$.

Let $B_{R,\ell}^{[w_*]}$ denote the summand with both densities truncated.
Each of its $3R^2$ pairs is a translate of a truncated $P_{k,d}$ with $|d|\le 2R$ and has coefficient $1/R$.
Increasing $N$ in Eq.~\eqref{eq:pair-truncation} absorbs this polynomial cost, giving
\[
 \ns{B_{R,\cdot}-B_{R,\cdot}^{[w_*]}}
 \le C_{\sigma,N}t^{-N}.
\]
This also bounds the error for a single translate.
In particular, $\norm{B_{R,\ell}^{[w_*]}}\le C_\sigma/m$.
The truncated summand is centered and supported on $[\ell-R-w_*,\ell+2R-1]$, of width $3R+w_*\le4R$.
Using Eq.~\eqref{eq:s1-full} for the original summands and Eq.~\eqref{eq:s1-domain} for the truncated ones, we obtain
\[
 \begin{aligned}
 \lim_{L\to\infty}\frac{\norm B}{\sqrt L}
 &=\nq{B_{R,\cdot}}\le\ns{B_{R,\cdot}}\\
 &\le\sqrt{8R}\,\norm{B_{R,0}^{[w_*]}}+O_\sigma(t^{-4})\\
 &\le C'_\sigma\frac{\sqrt R}{m}.
 \end{aligned}
\]
This proves Eq.~(24b).

\section{Norm of the time derivative \texorpdfstring{$\dot{\hat B}$}{dB/dt} [Eq.~(24c)]}\label{sec:s15}

We prove Eq.~(24c) by estimating the contributions of the two slopes in Eq.~\eqref{eq:s6-diff} separately. On each slope, the $R$ coefficients have $\ell^2$ norm $1/\sqrt R$.
To retain this factor in the bound on $\norm{\dot B}/\sqrt L$, we fix the field farther to the right and sum over the positions of the field to its left.
Spatial separation then allows us to use Eq.~\eqref{eq:s6-separated}.

As in Sec.~\ref{sec:s14}, we work with the limiting fields at fixed parameters.
Truncate both factors at $w_*$ by Eq.~\eqref{eq:pair-truncation}, which applies since $|d|,|d+1|\le2R$ on both slopes.
The right endpoints of $A'_k$ and $j'_{k+d}$ are $k$ and $k+d+1$, while those of $U'_k$ and $S'_{k+d+1}$ are $k+1$ and $k+d+1$.
The respective separations $|d+1|$ and $|d|$ are at least $R$.

Let $i$ be the rightmost endpoint, $V_i$ the factor ending there, and $H_i$ the weighted sum of the left factors.
The factors commute after truncation, so each symmetrized product reduces to an ordinary product.
Reindexing the sum over $k$ by $i$ for each $d$ gives the following four contributions $H_i V_i$.
We omit the truncation indices and sum over $R\le d\le2R-1$ for $d>0$ and $-2R\le d\le-R-1$ for $d<0$.
\[
 \begin{array}{c c c c}
  &\text{pair}& R H_i & V_i\\ \hline
 d>0&A'j'&-\sum_d A'_{i-1-d}& j'_{i-1}\\
 d>0&U'S'& \sum_d U'_{i-1-d}& S'_i\\
 d<0&A'j'& \sum_d j'_{i+d}& A'_i\\
 d<0&U'S'&-\sum_d S'_{i+d}& U'_{i-1}
 \end{array}
\]

In every row $V_i$ is centered and supported on $[i-w_*,i]$, and $H_i$ ends by $i-R\le i-2w_*-2$ by Eq.~\eqref{eq:s6-window}.
Writing $X$ for the truncated field summed in $H_i$, we have $\norm{H_i}\le\ns X/\sqrt R$ by the definition of $\ns{\cdot}$.
Equation~\eqref{eq:s6-separated} thus gives
\[
 \ns{HV}\le\norm{H_0}\ns V
 \le\frac{\ns X\ns V}{\sqrt R}.
\]

By Eq.~\eqref{eq:s6-tail} we can use the original fields in the last bound up to $O_{\sigma,N}(t^{-N})$ for any fixed $N>0$.
For fixed $d$, replacing $k$ by $i$ only translates the weights in the definition of $\ns{\cdot}$ and preserves their $\ell^2$ norm.
Equation~\eqref{eq:pair-truncation} therefore controls the error in each sum of products since the absolute weights sum to one on each slope.
The reindexing is exact on the ring.
Applying Eq.~\eqref{eq:s1-full} to the original centered products grouped as above and adding the bounds for both slopes gives
\begin{equation}\label{eq:s5-static}
 \begin{aligned}
 \limsup_{L\to\infty}\frac{\norm{\dot B}}{\sqrt L}
 &\le\frac{2}{\sqrt R}\big(\ns{U'}\ns{S'}+\ns{A'}\ns{j'}\big)\\
 &\quad+O_{\sigma,N}(t^{-N}).
 \end{aligned}
\end{equation}

Orthogonality of the $S^z_j$ gives $\ns{S^z}=1/2$.
Contraction of the reduced rows on every finite weighted sum gives $\ns{S'}\le1/2$ and, by Eq.~\eqref{eq:s8-density}, $\ns{A'}\le C/m$.
Equation~\eqref{eq:s4-mix} gives $\ns{U'}\le C_\sigma m^{-2+\sigma}$ and $\ns{j'}\le C_\sigma m^{-1+\sigma}$.
Thus both products in parentheses are bounded by $C'_\sigma m^{-2+\sigma}$.
Since $m^{2-\sigma}\sqrt R\le t^{13/6}$, we can absorb the error with $N=4$.
This proves Eq.~(24c).

On each finite ring we keep the trial operator's parameters fixed during time evolution.
By unitarity, $\norm{B(v)}=\norm B$ and $\norm{\dot B(v)}=\norm{\dot B}$ for every $v$.
The bounds in Eqs.~(24b) and (24c) therefore apply uniformly throughout the integration in Eq.~\eqref{eq:s6-parts}.

\section{Bound on \texorpdfstring{$Y_t$}{Yₜ} and choice of \texorpdfstring{$R$}{R} in Eqs.~(25) and (26)}\label{sec:s16}

To obtain a lower bound at the observation time $t$, we must control the correction in Eq.~(22) over the entire interval $0\le v\le t$.
We consider the two cases with $F_\Delta(t)=tm$, namely $t\theta^3\le1$ in either regime (including isotropy) and $t\theta^3>1$ in the easy-axis regime.
Fix $0<\sigma<1/4$ and take $m$ sufficiently large.

In Subsection~\hyperref[guide:s16-A]{A}, we estimate the correction in terms of $Y_t=\sup_{0\le v\le t}\sqrt{M_\infty(v)}$.
In Subsection~\hyperref[guide:s16-B]{B}, we bound $Y_t$ using the parameters chosen for the final time $t$ and obtain Eq.~(25).
In Subsection~\hyperref[guide:s16-C]{C}, we choose $R$ to make the correction small and prove Eq.~(26).

\subsection{The correction to the projection bound}\label{guide:s16-A}

Choose the Type~II parameters and an integer $R$ satisfying Eq.~\eqref{eq:s6-window}.
Move the integral term in Eq.~(22) to the left and divide by $L$ to obtain
\[
 \begin{aligned}
 &\frac{\norm{Q(t)}}{\sqrt L}\frac{\norm B}{\sqrt L}
 +\frac{\norm{\dot B}}{\sqrt L}
  \int_0^t\frac{\norm{Q(v)}}{\sqrt L}\,\dd v\\
 &\qquad\ge\frac{t|\av{JB}|}{L}.
 \end{aligned}
\]

By the uniform convergence in Eq.~(6) proved in Sec.~\ref{sec:s1},
\[
 \lim_{L\to\infty}\int_0^t\frac{\norm{Q(v)}}{\sqrt L}\,\dd v
 =\int_0^t\sqrt{M_\infty(v)}\,\dd v\le tY_t .
\]
Both coefficients of the trial operator norms are nonnegative.
Taking the limit superior in the inequality obtained from Eq.~(22) and using Eqs.~(24a)--(24c) gives
\[
 C_\sigma\frac{\sqrt R}{m}\sqrt{M_\infty(t)}
 +\frac{C_\sigma tY_t}{m^{2-\sigma}\sqrt R}
 \ge\frac{ct}{m}.
\]
Solving for the value at the observation time, we obtain
\[
 \sqrt{M_\infty(t)}\ge\frac{t}{\sqrt R}
 \left(c_\sigma-\frac{C_\sigma Y_t}{m^{1-\sigma}\sqrt R}\right).
\]

\subsection{Upper bound at intermediate times}\label{guide:s16-B}

To bound $Y_t$, we choose all parameters in the upper bounds for the final time $t$ and stop the integrations at $v\le t$.
By unitarity each endpoint difference still costs at most twice the norm of the corresponding operator.
Each remaining integral is bounded in norm by $v$ times the norm of its integrand at time zero.
This argument requires no monotonicity of $M_\infty$.

For $t\theta^3\le1$ take $m=t^{1/3}$.
The derivation of Eq.~(14) gives
\[
 \sqrt{M_\infty(v)}
 \le C_\sigma\left(m^2+\frac{v}{m^{1-\sigma}}\right).
\]
Using $v\le t=m^3$ and squaring yields $Y_t^2\le C'_\sigma tm\,t^{2\sigma/3}$.

For $t\theta^3>1$ in the easy-axis regime, take $m=1/\theta$ and use the Type~I source of Eq.~\eqref{eq:source-choices}.
We distinguish the auxiliary dimension and width used for this upper bound from those of the trial operator by writing
\[
 n_{\rm u}=2\lceil m\log(3t)\rceil,\qquad
 R_{\rm u}=\lceil t/m^{1-\sigma}\rceil .
\]
Then $\rho_{\rm u}=\sinh(n_{\rm u}\theta/2)\ge t$.
Since $m^3<t$,
\[
 \frac{R_{\rm u}}{m^2}\ge\frac{t}{m^{3-\sigma}}\ge t^{\sigma/3},
\]
so $R_{\rm u}\ge n_{\rm u}^2+10w_*$ for large $t$.
Thus Eq.~(18) applies with the truncation length $w_*$ chosen for $t$.
Integrating as in Eq.~(19) gives
\[
 \begin{aligned}
 \sqrt{M_\infty(v)}
 &\le C_\sigma n_{\rm u}\left(\sqrt{R_{\rm u}}
 +\frac{v}{m^{1-\sigma}\sqrt{R_{\rm u}}}
 +\frac v{\rho_{\rm u}}\right)\\
 &\le C'_\sigma n_{\rm u}\sqrt{R_{\rm u}}.
 \end{aligned}
\]
This holds even when $v\theta^3\le1$.
It follows that $Y_t^2\le C_\sigma tm\,m^\sigma\log^2(3t)$.

Since $m\le t^{1/3}$ and $\log^2(3t)\le t^{2\sigma/3}$ for sufficiently large $t$, both cases give
\[
 Y_t^2\le C_\sigma t^{1+\sigma}m .
\]
Inserting this bound into the correction gives Eq.~(25),
\[
 \sqrt{M_\infty(t)}\ge\frac{t}{\sqrt R}
 \left(c_\sigma-C_\sigma m^\sigma
 \sqrt{\frac{t^{1+\sigma}}{mR}}\right).
\]

\subsection{Choice of the trial width}\label{guide:s16-C}

The leading term $t/\sqrt R$ has the desired size $\sqrt{tm}$ at $R=t/m$.
To make the correction uniformly small we enlarge the trial width to
\[
 R=\left\lceil\frac{t^{1+2\sigma}}m\right\rceil ,
\]
independently of $R_{\rm u}$.
Since $m^3\le t$, we have $R/m^2\ge t^{2\sigma}$ and $R\le 2t^{1+2\sigma}/m\le t^3$ for large $t$.
Hence Eq.~\eqref{eq:s6-window} holds.
Moreover,
\[
 m^\sigma\sqrt{\frac{t^{1+\sigma}}{mR}}
 \le \left(\frac m{\sqrt t}\right)^\sigma
 \le t^{-\sigma/6}.
\]
For sufficiently large $t$ the parentheses in Eq.~(25) are therefore bounded below by $c_\sigma/2$ uniformly in the two cases.
Squaring now gives the lower bound at $t$,
\[
 M_\infty(t)\ge\frac{c_\sigma^2 t^2}{4R}
 \ge c'_\sigma t^{1-2\sigma}m,
\]
which proves Eq.~(26).

\section{Bounds at fixed anisotropy [Eq.~(27)]}\label{sec:s17}

We prove the bounds in Eq.~(27) for fixed $\Delta>1$.
We first derive a ballistic upper bound for all $\Delta$ and show that $M_\infty(t)$ is even in $\Delta$ (Subsection~\hyperref[guide:s17-A]{A}).
For the linear lower bound, we restrict the separation between the energy current and the spin density (Subsection~\hyperref[guide:s17-B]{B}).
For the upper bound, we use the spatial average in Eq.~(17) without averaging over maps (Subsection~\hyperref[guide:s17-C]{C}).

\subsection{\texorpdfstring{Ballistic upper bound and the sign of $\Delta$}{Ballistic upper bound and the sign of Δ}}\label{guide:s17-A}

To complement the lower bound in Eq.~(21), we derive a ballistic upper bound valid for all $\Delta$.
The $2L$ distinct Pauli words in $\hat J$ have coefficients $\pm1/4$, so orthogonality gives $\|\hat J\|^2=L/8$.
The triangle inequality and unitarity give $\|\hat Q(t)\|\le t\|\hat J\|$ for $t\ge0$.
Equation~(6) then yields $M_\infty(t)\le t^2/8$.
Together with Eq.~(21), this proves $z=1$ for $|\Delta|<1$.

To cover $|\Delta|\ge1$ in Eq.~(3), it suffices to consider $\Delta\ge1$.
Since $L$ is even, rotating every other spin by $\pi$ about the $z$ axis sends $\hat H_\Delta$ to $-\hat H_{-\Delta}$ and leaves each $\hat S_j^z$ unchanged.
Writing the anisotropy explicitly, we obtain
\[
 C_{L,\Delta}(x,t)=C_{L,-\Delta}(x,-t)=C_{L,-\Delta}(x,t),
\]
where the second equality follows from time-translation invariance and the reflection argument in Sec.~\ref{sec:s1}.
Thus $M_\infty(t)$ is even in $\Delta$.
Equation~(4) gives $z=3/2$ at $\Delta=1$.
It remains to prove the two bounds in Eq.~(27) for fixed $\Delta>1$.

\subsection{Linear lower bound in Eq.~(27)}\label{guide:s17-B}

We first combine the total energy current and the total magnetization to construct a conserved operator with a nonzero overlap with the spin current.
We then reduce its norm by restricting the separation of the two densities and use locality to control the resulting change in the overlap.

On a ring of length $L\ge6$, the bond energies satisfy the continuity equation
\[
 \dot{\hat h}_j=\ii[\hat H,\hat h_j]=\hat b_j-\hat b_{j+1},
 \qquad \hat b_j=\ii[\hat h_{j-1},\hat h_j].
\]
Thus $\hat b_j$ is the energy current from bond $j-1$ to bond $j$.
For $(t_x,t_y,t_z)=(1,1,\Delta)$ and $\hat\sigma^\alpha=2\hat S^\alpha$,
\href{https://arxiv.org/pdf/2302.12804\#page=6}{Eqs.~(39)--(41)} of Ref.~\cite{Bilocal} give $\hat H^{(0)}=4\hat H$ and $\hat b_j=-\hat q^{(0)}_{3,j-1}/4$.
Since $\hat Q_3^{(0)}$ is conserved, the total energy current $\hat J^E=\sum_j\hat b_j=-\hat Q_3^{(0)}/4$ commutes with $\hat H$.
The total magnetization $\hat S_{\rm tot}^z=\sum_j\hat S_j^z$ commutes with each bond Hamiltonian.

Under spin reversal, $\hat J^E$ is even and $\hat J$ is odd, so $\av{\hat J\hat J^E}=0$.
Since $\hat S_{\rm tot}^z$ is also odd, the conserved product
\[
 \hat O_{\rm all}=\symprod{\hat J^E}{\hat S_{\rm tot}^z}
 =\frac12\sum_{p,q}\{\hat b_p,\hat S_q^z\}
\]
has the same parity as $\hat J$.
To compute their overlap, we expand the commutator defining $\hat b_p$ to obtain
\[
 \begin{aligned}
 \hat b_p={}&\Delta(\hat S_{p-1}^z\hat j_p+\hat j_{p-1}\hat S_{p+1}^z)\\
 &-\hat S_p^z(\hat{\boldsymbol S}_{p-1}\times\hat{\boldsymbol S}_{p+1})^z .
 \end{aligned}
\]
For $q$ outside the three-site support of $\hat b_p$, the product $\hat b_p\hat S_q^z$ consists of four-site Pauli words, all orthogonal to $\hat J$.
Within the support, $\symprod{\hat S^z}{\hat S^\alpha}=\delta_{z\alpha}\id/4$ gives
\begin{align*}
 \symprod{\hat b_p}{\hat S_{p-1}^z}&=\frac{\Delta}{4}\hat j_p,\\
 \symprod{\hat b_p}{\hat S_{p+1}^z}&=\frac{\Delta}{4}\hat j_{p-1}.
\end{align*}
For $q=p$, the remaining two-site operator acts on $p-1$ and $p+1$ and is orthogonal to the nearest-neighbor current.
Since $\av{\hat J\hat j_p}=1/8$ and $\hat O_{\rm all}$ is conserved, we obtain
\begin{equation}\label{eq:s8-energy}
 \begin{aligned}
 \frac{\av{\hat J(v)\hat O_{\rm all}}}{L}
 &=\frac{\av{\hat J\hat O_{\rm all}}}{L}\\
 &=2\,\frac{\Delta}{4}\,\frac18=\frac{\Delta}{16}.
 \end{aligned}
\end{equation}

As in Sec.~\ref{sec:s12}, the norm of the conserved product is too large for a direct projection.
Indeed, by Eq.~\eqref{eq:s8-energy}, projecting $\hat Q(t)$ onto $\hat O_{\rm all}$ gives
\[
 \frac{\norm{\hat Q(t)}^2}{L}
 \ge\frac{|\av{\hat Q(t)\hat O_{\rm all}}|^2}{L\norm{\hat O_{\rm all}}^2}
 =\frac{L(\Delta t/16)^2}{\norm{\hat O_{\rm all}}^2}.
\]
To estimate the denominator, we represent $p,q$ and their signed separation $d\equiv q-p\pmod L$ by integers in $(-L/2,L/2]$.
For $|d|\ge3$, each Pauli word in $\hat b_p\hat S_q^z$ acts on three consecutive sites centered at $p$ and an isolated site $q$.
Its support uniquely determines the pair $(p,q)$.
These $L(L-5)$ products are therefore mutually orthogonal and orthogonal to the remaining terms.
Each has the same nonzero norm, independent of $L$, so $\norm{\hat O_{\rm all}}^2\ge c_\Delta L^2$.
The resulting lower bound is at most $C_\Delta t^2/L$ and vanishes at fixed $t$ as $L\to\infty$.

To reduce the norm, we retain only pairs with $|d|\le R$.
For an integer $4<R<L/10$, let
\[
 \hat O_R=\frac12\sum_{p,\,|d|\le R}\{\hat b_p,\hat S_{p+d}^z\}.
\]
For $|d|\ge3$, the same orthogonality argument applies.
For $|d|\le2$, each two- or four-site Pauli word occurs only a bounded number of times, since all its sites lie within distance two of $p$.
Orthogonality of distinct Pauli words therefore gives
\[
 \norm{\hat O_R}^2\le C_\Delta L(2R+1).
\]

Although $\hat O_R$ need not be conserved, it suffices to control its overlap with $\hat J(v)$ throughout $0\le v\le t$.
We show that the change in the overlap per site is small when $R$ covers the light cone.
By translation invariance and the commutativity of $\hat b_p$ and $\hat S_q^z$ for $|d|>R$, the omitted contribution is
\[
 \frac{\av{\hat J(v)(\hat O_{\rm all}-\hat O_R)}}{L}
 =\sum_{p,q:\,|d|>R}\av{\hat j_0(v)\hat b_p\hat S_q^z}.
\]
For each omitted pair, put $D=\max\{|p|,|q|\}$.
The triangle inequality on the ring gives
\[
 R<|d|\le |p|+|q|\le2D .
\]
Choose $x\in\{p,q\}$ with $|x|=D$.
As in Sec.~\ref{sec:s1}, evolve $\hat j_0$ with the Hamiltonian restricted to the $(D-2)$-neighborhood of bond $(0,1)$.
Site $x$ is at least $D-1$ steps from the bond, so $\hat j_0^{(D-2)}(v)$ acts trivially there.
Each Pauli word in $\hat b_p\hat S_q^z$ acts nontrivially on $x$ and hence has zero partial trace over that site.
Thus $\av{\hat j_0^{(D-2)}(v)\hat b_p\hat S_q^z}=0$.
By Eq.~\eqref{eq:s1-LR},
\[
 \begin{aligned}
 &|\av{\hat j_0(v)\hat b_p\hat S_q^z}|\\
 &\quad=\big|\av{[\hat j_0(v)-\hat j_0^{(D-2)}(v)]\hat b_p\hat S_q^z}\big|\\
 &\quad\le C_\Delta e^{v_{\rm LR}t-D}.
 \end{aligned}
\]
For each $D$, one site is at distance $D$ from the origin and the other at distance at most $D$, giving at most $C(D+1)$ pairs.
Summing over the omitted pairs gives
\[
 \begin{aligned}
 &\frac{|\av{\hat J(v)(\hat O_{\rm all}-\hat O_R)}|}{L}\\
 &\quad\le C_\Delta\sum_{D>R/2}(D+1)e^{v_{\rm LR}t-D}\\
 &\quad\le C'_\Delta(R+1)e^{v_{\rm LR}t-R/2}.
 \end{aligned}
\]
Taking $R=\lceil C_*t\rceil$ with $C_*>2v_{\rm LR}$ makes this bound $o(1)$ as $t\to\infty$, uniformly in $0\le v\le t$ and $L>10R$.
For sufficiently large $t$, it is at most $\Delta/32$, so Eq.~\eqref{eq:s8-energy} gives $\av{\hat J(v)\hat O_R}/L\ge\Delta/32$.
Integrating at fixed $R$ yields $\av{\hat Q(t)\hat O_R}/L\ge\Delta t/32$.
Cauchy--Schwarz on the finite ring now gives
\[
 \frac{\norm{\hat Q(t)}^2}{L}
 \ge\frac{|\av{\hat Q(t)\hat O_R}/L|^2}{\norm{\hat O_R}^2/L}
 \ge\frac{(\Delta t/32)^2}{C_\Delta(2R+1)} .
\]
Taking $L\to\infty$ at fixed $t,R$ and using Eq.~(6), we find, for sufficiently large $t$,
\begin{equation}\label{eq:s8-axis}
 M_\infty(t)\ge c'_\Delta\frac{t^2}{R}\ge c_\Delta t .
\end{equation}
Related approaches to diffusion bounds use quadratically extensive operators~\cite{O} and products of conserved densities~\cite{Doyon}.

\subsection{Upper bound in Eq.~(27)}\label{guide:s17-C}

At fixed $\Delta=\cosh\theta>1$, the spatial average in Eq.~(17) suffices.
We use the Type~I source in Eq.~\eqref{eq:source-choices} without averaging over maps.
For even $n$ with $n\theta\ge4$ and $u=0$, Eqs.~(31) and \eqref{eq:s7-bcost} hold with constants that may depend on $\theta$.
For $R\ge n^2$, the estimate after Eq.~(17) gives, on taking $L\to\infty$ at fixed $t,n,R$,
\[
 \sqrt{M_\infty(t)}
 \le C_\theta n\left(\sqrt R+\frac{t}{\sqrt R}+\frac{t}{\rho}\right),
\]
where $\rho=\sinh(n\theta/2)$.
To balance the first two terms, we take $R=\lceil t\rceil$ independently of the choice in the lower bound.
To control the error at the jump, we take $n=2\lceil\theta^{-1}\log(3t)\rceil$, so $\rho\ge\sinh(\log(3t))\ge t$ for $t\ge1$.
For sufficiently large $t$, $n\theta\ge4$ and $R\ge n^2$ hold because $n\theta\ge2\log(3t)$ and $n=O_\theta(\log t)$.
With $t/\rho\le1$, the upper bound in Eq.~(27) follows by squaring
\begin{equation}\label{eq:s7-fixed}
 \sqrt{M_\infty(t)}\le C'_\theta\sqrt t\log(2t).
\end{equation}
